\pdfoutput=1
\documentclass[twocolumn, apjl, numberedappendix]{openjournal}

\usepackage[utf8]{inputenc}
\usepackage{xcolor}
\usepackage{amsmath}
\usepackage{hyperref}
\usepackage{accsupp}
\usepackage{orcidlink}
\usepackage{microtype}
\definecolor{linkcolor}{rgb}{0.0,0.3,0.5}
\hypersetup{
    unicode,
    colorlinks=true,
    linkcolor=linkcolor,
    citecolor=linkcolor,
    filecolor=linkcolor,
    urlcolor=linkcolor,
    pdftitle={Ferrying stars to the black hole: disruptions, plunges and inspirals with Caronte},
    pdfauthor={Luca Broggi, Davide Mancieri, Lukas Arda, Matteo Bonetti, Alberto Sesana, Stanislav Babak},
}
\DeclareGraphicsExtensions{.bmp,.png,.jpg,.pdf}

\newcommand{\R}{\mathcal{R}}
\newcommand{\LC}{\mathrm{LC}}
\newcommand{\GR}{\mathrm{GR}}
\newcommand{\dd}{\mathrm{d}}
\newcommand{\carontelogoinline}{%
    \BeginAccSupp{method=escape,ActualText=Caronte}%
    \raisebox{-0.25ex}{\includegraphics[height=2.0ex, alt={Caronte}]{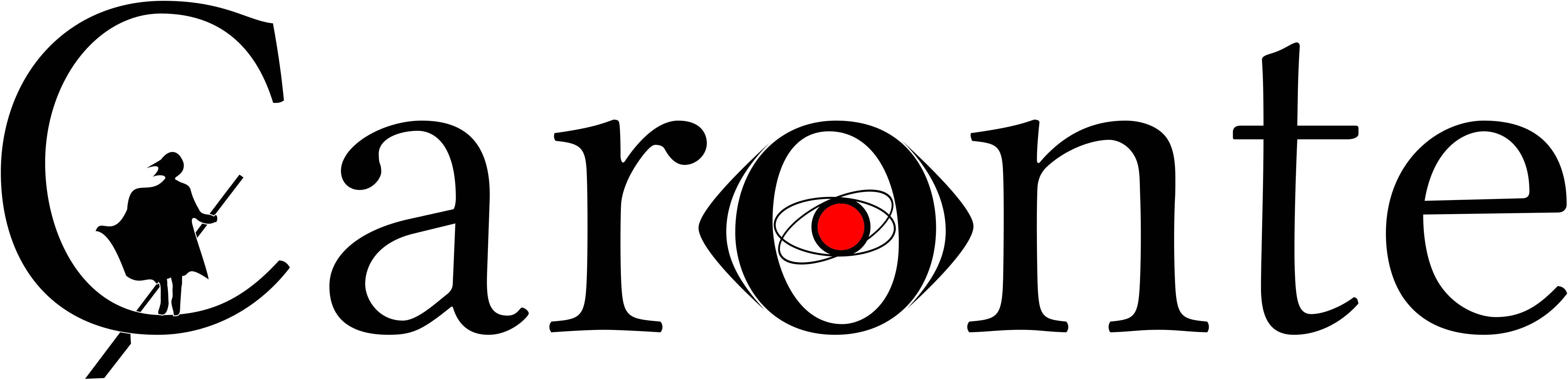}}%
    \EndAccSupp{}%
}

\graphicspath{ {./figs/} }

\makeatletter
\def\frontmatter@title@below{\vspace*{0.08in}}
\def\frontmatter@above@affilgroup{\vspace*{0.05in}}
\makeatother

\begin{document}
\nocite{*}
\title{Ferrying stars to the black hole: disruptions, plunges and inspirals with \carontelogoinline}

\author{Luca Broggi $^{1,2}$\orcidlink{0000-0002-9076-1094}}
\email{luca.broggi@unimib.it}
\author{Davide Mancieri $^3$\orcidlink{0009-0004-5106-9363}}
\author{Lukas Arda $^4$\orcidlink{0009-0002-2328-8089}}
\author{Matteo Bonetti $^{1,2,5}$\orcidlink{0000-0001-7889-6810}}
\author{Alberto Sesana $^{1,2,5}$\orcidlink{0000-0003-4961-1606}}
\author{Stanislav Babak $^4$\orcidlink{0000-0001-7469-4250}}

\affiliation{$^1$ Dipartimento di Fisica “G. Occhialini”, Università degli Studi di Milano-Bicocca, Piazza della Scienza 3, I-20126 Milano, Italy}
\affiliation{$^2$ INFN, Sezione di Milano-Bicocca, Piazza della Scienza 3, I-20126 Milano, Italy}
\affiliation{$^3$ Leiden Observatory, Leiden University, P.O. Box 9513, NL-2300 RA Leiden, the Netherlands}
\affiliation{$^4$Université Paris Cité, CNRS, Astroparticule et Cosmologie, 
F-75013 Paris, France}
\affiliation{$^5$INAF - Osservatorio Astronomico di Brera, via Brera 20, I-20121 Milano, Italy}

\begin{abstract}
    Stars and compact objects in galactic nuclei can reach the central massive black hole (MBH) through two-body relaxation.
    When this occurs, stars are tidally disrupted, while compact objects either plunge directly or spiral in through the emission of gravitational waves (GWs), as extreme mass ratio inspirals (EMRIs), key sources for the Laser Interferometer Space Antenna (LISA).
    We present Caronte, a Fokker--Planck model of spherical nuclei that follows relaxation, the loss cones and GW emission in the same orbit-averaged equation, for several species at once. 
    GW emission enters the evolution equations as a drift term, the orbits close to the MBH are matched to Schwarzschild geodesics, and the loss cones are treated as a sink term, which also separates tidal disruptions from stars swallowed whole.
    We apply it to a six-population model of the nuclear cluster of the Milky Way, which we evolve for $10\,\mathrm{Gyr}$, the time since the last major merger of the Galaxy.
    Over this time, the stellar black holes (BHs) segregate and displace the lighter objects, whose density approaches the observed one.
    Stars are disrupted on relativistic orbits at a rate of $5\times10^{-5}\,\mathrm{yr}^{-1}$, and objects are swallowed whole four times more often, both mostly from the full loss cone.
    EMRIs form at a rate of $2\times10^{-7}\,\mathrm{yr}^{-1}$, $90\%$ of them from BHs, all from the empty loss cone.
    The BH EMRIs plunge with a mean eccentricity of $0.3$, in agreement with Monte Carlo simulations, and over $10\,\mathrm{Gyr}$ the MBH swallows about $30\%$ of its mass.
\end{abstract}


\maketitle

\section{Introduction}
\label{sec:intro}

\begin{figure*}[t]
    \includegraphics[width=\linewidth]{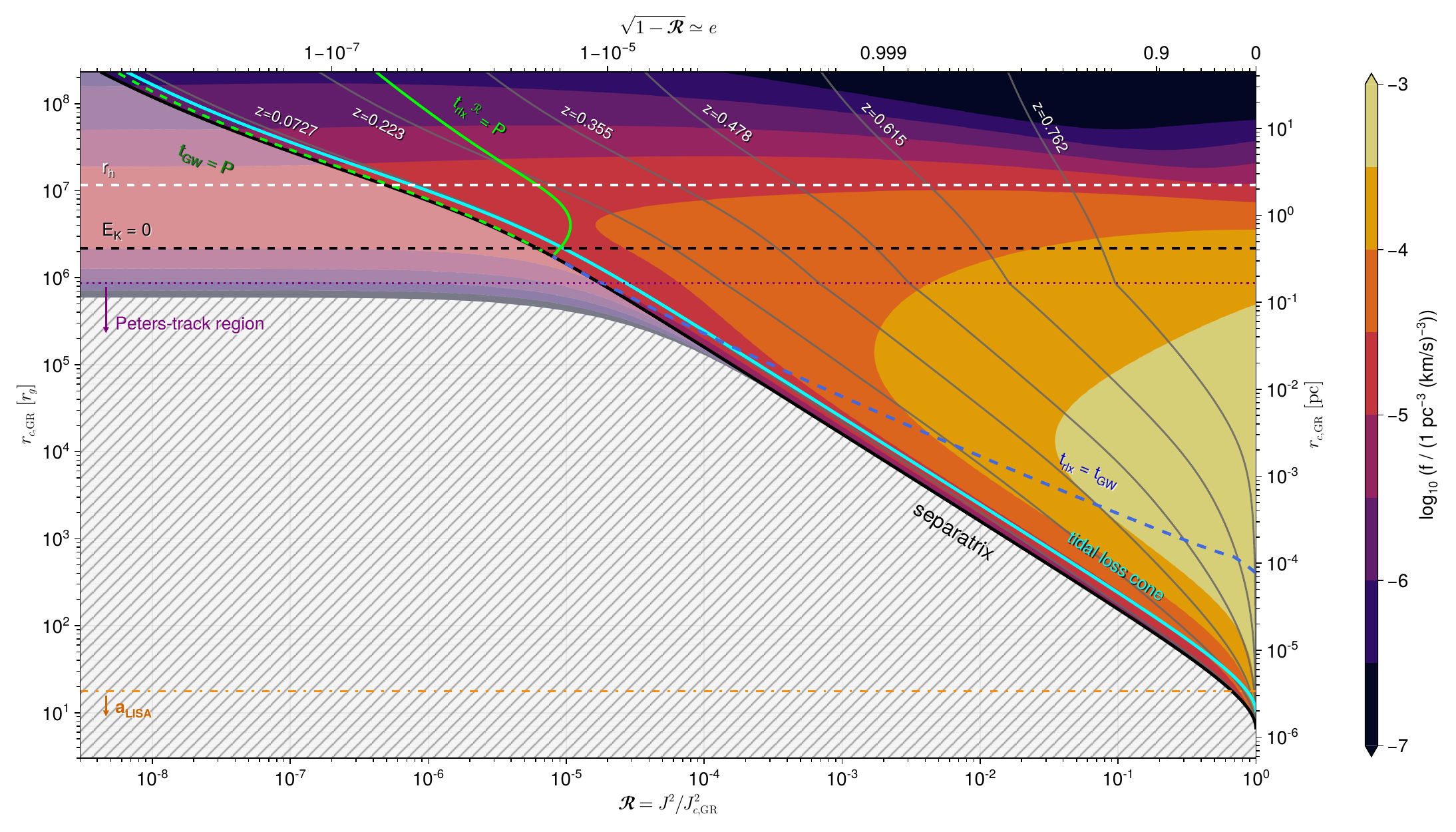}
         
 \caption{The distribution of the stellar black holes (BHs) in phase space around the Milky Way MBH (Sec.~\ref{sec:6pop}).
  Each orbit is placed by its typical size, the radius $r_{c,\GR}$ of the circular orbit with the same energy, and by its squared angular momentum relative to that of the circular orbit, $\R = J^2/J^2_{c,\GR}$ (see Sec.~\ref{sec:geodesic} for definitions):
  circular orbits are at $\R = 1$, nearly radial ones at $\R \to 0$, and the top axis gives the corresponding eccentricity in the Keplerian approximation.
  The colour shows the distribution function of the BHs after  $10\,\mathrm{Gyr}$ of two-body relaxation and GW emission.
  Objects on orbits to the left of the separatrix (solid black) plunge into the MBH at pericentre: the separatrix is the loss cone of the compact objects.
  Stars on orbits between the separatrix and the tidal loss cone (cyan line) are disrupted at pericentre.
  Inside the separatrix, shaded colours show the assumed steady-state distribution (Eq.~\ref{eq:fLC}); hatched regions in the bottom left mark where its value falls below the colour range.
  Inside the influence radius (white dashed line) the MBH dominates the potential; above the black dashed line, the energy relative to the MBH alone is negative, and the Keplerian description of the orbits no longer applies ($E_K=0$, Sec.~\ref{sec:geodesic}).
  Close to the MBH and at low angular momentum, GW emission shrinks the orbits faster than relaxation changes them (below the blue dashed line, Eq.~\eqref{eq:trlx}, $t_\mathrm{rlx}=t_\mathrm{GW}$): this is where EMRIs form. Those inside $a_\mathrm{LISA}$ (orange dash-dotted line) emit in the band of LISA at any eccentricity.
  On very eccentric orbits far from the MBH the orbit average breaks down (Sec.~\ref{sec:validity}):
  diffusion changes the angular momentum by order of itself within one period (left of the solid green line, $t_\mathrm{rlx}^\R=P$), and a single pericentre passage can change the size of a BH orbit by order of itself, the regime of cliffhangers (left of the dashed green line, $t_\mathrm{GW}=P$). 
  Grey lines: the rows of our numerical grid at fixed $z$ (Sec.~\ref{sec:numerics}); close to the MBH (below the dotted purple line, Peters track region) they follow the GW inspiral tracks, further out the edge of the loss cone, which gives them a knee (Appendix~\ref{app:numerics}).}
      \label{fig:zeta}
  \end{figure*}

Massive black holes (MBHs) sit at the centre of most galaxies \citep{2013ARA&A..51..511K}, often surrounded by dense nuclear star clusters \citep{2020A&ARv..28....4N,2021MNRAS.507.3246H}.
Two-body relaxation in these clusters slowly changes the orbits of stars and stellar remnants \citep{SpitzerHart1971,Alexander2017}, and occasionally sends them onto orbits that reach the MBH \citep{FrankRees1976, LightmanShapiro1977}.
A star that passes within the MBH's tidal radius is torn apart in a tidal disruption event (TDE), whose flare can be observed at cosmological distances \citep{Rees1988, Stone2020}.
A compact object, instead, cannot be disrupted: the MBH captures it either in a direct plunge, or on a tight, eccentric orbit from which it spirals in through the emission of gravitational waves (GWs).
The latter is an extreme mass ratio inspiral \citep[EMRI;][]{SigurdssonRees1997}.
Around MBHs of $10^5$--$10^7\,M_\odot$ EMRIs emit in the millihertz band and are among the main targets of the Laser Interferometer Space Antenna \citep[LISA;][]{AmaroSeoane2017LISA, Colpi2024}, since their long signals map the spacetime of the MBH, test general relativity in the strong-field regime and carry information on the nucleus that hosts them \citep{Babak2017, AmaroSeoane2018, 2023LRR....26....2A};
in the Milky Way even the earliest, highly eccentric stages of the inspiral may be detectable as GW bursts \citep{BerryGair2013}.
In this work we present Caronte\footnote{Caronte (Charon) is the ferryman of Dante's \textit{Inferno} (Canto~III), who carries the souls across the river Acheron to their final fate.
In the same way, our code follows the stars and compact objects of the nucleus to their final fate in the MBH, as TDEs, direct plunges or EMRIs.},
a Fokker--Planck model that follows the formation of TDEs, direct plunges and EMRIs consistently in an evolving nucleus, and apply it to the Milky Way.

Predicting the rates of TDEs and EMRIs together matters beyond each class of sources.
For example, quasi-periodic eruptions (QPEs), recurrent soft X-ray bursts from galactic nuclei \citep{Miniutti2019, Arcodia2021}, are often found after a TDE \citep{Miniutti2023, Nicholl2024}, and might be produced by a star or a compact object on a tight orbit that crosses the accretion disc formed by the disruption \citep{Dai2010, Xian2021, LinialMetzger2023, Franchini2023};
their abundance then depends on the rates of both TDEs and EMRIs \citep{Allievi2026}.
At the same time, TDE surveys and LISA will together constrain the mass function of MBHs, with EMRIs also giving precise measurements of their spins and of the eccentricities of the objects that orbit them \citep{Gair2010, Babak2017, Singh2026}.
Yet the rate of EMRI formation is uncertain:
depending on the MBH mass function and on the astrophysical and waveform models assumed, the number of EMRIs that LISA will detect spans three orders of magnitude, two at fixed mass function \citep{Babak2017}.
A large part of this uncertainty comes from the dynamics of the nucleus itself, and in particular from the fraction of the captures that end as EMRIs rather than as direct plunges.
EMRIs may also form through other channels, in the accretion discs of active MBHs or after the tidal break-up of binaries (Sec.~\ref{sec:caveats}); here we focus on captures driven by relaxation.

In the classical picture, based on the theory of loss-cone captures \citep{FrankRees1976, LightmanShapiro1977, ShapiroMarchant1978, cohnStellarDistributionBlack1978, MarchantShapiro1979, MarchantShapiro1980, merrittDynamicsEvolutionGalactic2013}, the fraction of EMRIs and direct plunges is set by the competition between relaxation, which feeds the orbits that reach the MBH, and GW emission, which shrinks them.
The two act on the same timescale at a critical semi-major axis \citep{HopmanAlexander2005, BarOrAlexander2016, Alexander2017, KaurRomSari2025}.
Above it, relaxation is faster than GW emission at all angular momenta, and the captured objects plunge directly into the MBH.
Below it, GW emission is faster than relaxation on orbits with low angular momentum, close to the separatrix, which divides the orbits of a test particle that stay bound from those that plunge into the MBH;
objects brought into this region cannot leave it, and GW emission drives them onto ever tighter orbits until they cross the separatrix as EMRIs.
This picture has recently been refined.
Objects on wide orbits can lose most of their energy in a single pericentre passage and still become EMRIs, the so-called cliffhangers \citep{QunbarStone2024}.
Monte Carlo simulations that follow the trajectories of single objects, with local two-body relaxation and post-Newtonian dynamics, find that cliffhangers are a substantial fraction of the EMRIs for MBHs lighter than $\sim 3\times10^5\,M_\odot$ \citep{Mancieri2025}, and that their eccentricities are on average larger than those of classical EMRIs \citep{Mancieri2026}.

These simulations follow single objects in a fixed nucleus.
The nucleus, however, evolves:
over billions of years the heavier objects sink towards the centre, a process called mass segregation \citep{bahcallStarDistributionBlack1976, BahcallWolf1977, LinialSari2022, RomSari2025}, and the MBH
captures a mass comparable to a sizeable fraction of its own. 
Fokker--Planck models follow this evolution for several species at once, at a small computational cost \citep{Vasiliev2017, PanYang2021, broggiExtremeMassRatio2022, ZhangAmaroSeoane2024}.
They come in three families, each of which simplifies part of the problem:
one-dimensional models in energy, and two-dimensional models in energy and angular momentum, solved either with a Monte Carlo method or on a grid.
One-dimensional models include the loss cone as a sink with the steady-state flux into it, and are fast enough to follow galaxy populations \citep{Vasiliev2017, Pfister2020, Chang2025};
they average, however, over angular momentum, which sets the pericentre distance and hence the GW losses \citep{Peters1964}.
Among the two-dimensional models, \citet{ZhangAmaroSeoane2024, ZhangAmaroSeoane2025, ZhangAmaroSeoane2026} solve the equation with a Monte Carlo method.\footnote{Unlike the Monte Carlo simulations described above, which integrate realistic trajectories of single objects to study the formation of EMRIs, this is a Monte Carlo solution of the Fokker--Planck equation: its particles sample the distribution function, and their trajectories do not need to be realistic, as long as they reproduce the Fokker--Planck flux.}
They model captures and GW emission on Newtonian orbits, with the relativistic capture condition mapped onto an effective pericentre;
EMRIs are identified by comparing the GW and relaxation timescales.
  
Grid-based solvers \citep{cohnStellarDistributionBlack1978, PanYang2021, broggiExtremeMassRatio2022}, finally, usually treat the captures through a boundary condition: the distribution function vanishes at an
effective angular momentum below the edge of the loss cone, chosen to reproduce the analytic steady-state flux \citep{merrittDynamicsEvolutionGalactic2013}.
This gives the rate of captures but removes the loss cone from the domain, while the distribution of the orbits inside it sets the fate of the captured stars: those inside the separatrix are swallowed
whole rather than disrupted.
\citet{broggiBreakingBoundaries2025} extended the orbit-averaged Fokker--Planck equation into the loss cone with a sink term, whose steady-state solution gives both the flux into the loss cone, in all
its regimes, and the distribution of the orbits inside it.
To our knowledge, however, GW emission has entered grid-based solvers of the loss-cone problem only through the critical semi-major axis, used to divide the captures into EMRIs and direct plunges
\citep{PanYang2021, broggiExtremeMassRatio2022, PanLyuYang2022}, and as a drift only in models of EMRI formation in the accretion discs of active MBHs \citep{PanYang2021, PanLyuYang2021, PanLyuYang2022}.

Caronte brings these ingredients together in a single orbit-averaged Fokker--Planck equation for multi-mass spherical nuclei: two-body relaxation, the loss cones treated with a sink term, and GW emission as a drift.
For each species, it evolves the orbits outside the loss cone, resolving the boundary layer at its edge, and removes the objects there with the steady-state sink of \citet{broggiBreakingBoundaries2025};
this gives both the flux into the loss cone and the split of the captured stars into TDEs and stars swallowed whole.
The orbits close to the MBH are described as Schwarzschild geodesics, to include the separatrix exactly.
GW emission enters the equation as a drift, so that no critical semi-major axis is needed: we define EMRIs as the objects that GW emission actually drives into the band of LISA.
We first compare the model with that of \citet{broggiExtremeMassRatio2022}, and then evolve the Milky Way nucleus with six populations of stars and compact objects for $10\,\mathrm{Gyr}$.
We compute the rates of TDEs, direct plunges and EMRIs, the penetration factors of the TDEs, the eccentricities of the EMRIs at the edge of the LISA band and at plunge, and the final density profile, which we compare with the observed one;
Fig.~\ref{fig:zeta} shows the resulting picture for the stellar black holes.
The GW signals of these sources, including EMRI progenitors, direct plunges and extreme mass ratio bursts, and their detectability with LISA are analysed in the companion paper by \citet{Arda2026}.

The paper is organised as follows.
Sec.~\ref{sec:model} presents the model: relaxation and the loss cone, the geodesic limit, and the definition of EMRIs.
Sec.~\ref{sec:simulations} describes the simulations and their results, Sec.~\ref{sec:concl} compares them with other works and discusses the approximations of the model, and Sec.~\ref{sec:conclusions} summarises our conclusions.
The appendices give the derivations (Appendices~\ref{app:coeffs}--\ref{app:laststep}), the numerical implementation (Appendix~\ref{app:numerics}), details on the choice of the six populations and a test with five (Appendix~\ref{app:5pop}) and the convergence tests (Appendix~\ref{app:convergence}).

\section{Relaxation, geodesics and gravitational wave emission}
\label{sec:model}

We evolve the distribution of stars and compact objects around an MBH with the orbit-averaged Fokker--Planck equation, extended to include captures by the MBH and GW emission.
The model has five ingredients, described in turn below:
(i) the phase space of orbits and the distribution function (Sec.~\ref{sec:phasespace});
(ii) the matching between Newtonian orbits far from the MBH and Schwarzschild geodesics close to it, which sets the circular orbits, the separatrix and the orbital elements (Sec.~\ref{sec:geodesic});
(iii) two-body relaxation (Sec.~\ref{sec:FP});
(iv) captures, i.e.\ tidal disruptions of stars and plunges of compact objects (Sec.~\ref{sec:losscone});
and (v) GW emission (Sec.~\ref{sec:gw}).
We then define EMRIs and direct plunges and derive the rate at which GW emission carries objects through the separatrix (Sec.~\ref{sec:emri}).
Finally, we define the timescales of relaxation and GW emission, used throughout the discussion (Sec.~\ref{sec:validity}); the range of validity of the model is discussed in Sec.~\ref{sec:caveats}.
Derivations and numerical details are given in the appendices.

\subsection{Phase space and distribution function}
\label{sec:phasespace}

\paragraph{Potential.} We model the galactic nucleus as a spherical system with a central Schwarzschild MBH of mass $M_\bullet$ and several species of objects (stars, stellar remnants), labelled by $i$, with masses $m_i \ll M_\bullet$ and total numbers $N_i$.
The potential as a function of the radius $r$ from the central MBH is $\phi(r) = G M_\bullet/r + \phi_s(r)$, where $G$ is the gravitational constant and $\phi_s$ is the potential of the stellar cluster.
Potentials are taken positive, and $\phi$ is kept fixed at its initial value.
We define the influence radius of the MBH as $r_h = G M_\bullet/\sigma_h^2$, with $\sigma_h$ the velocity dispersion given by the $M_\bullet$--$\sigma$ relation of \citet{gultekinTHEM$upsigma$ANDMLRELATIONSGALACTIC2009};
for $M_\bullet = 4\times10^6\,M_\odot$, $\sigma_h = 88\,\mathrm{km\,s^{-1}}$ and $r_h = 2.2\,\mathrm{pc}$.
The initial density of the cluster follows a Dehnen profile \citep{dehnenFamilyPotentialdensityPairs1993,richstoneFamilyModelsSpherical1994},
\begin{equation}\label{eq:dehnen}
  \rho_s(r) = \frac{(3 - \gamma)}{4\pi}\, \frac{r_a}{r^\gamma\, (r + r_a)^{4-\gamma}} \sum m_i N_i ,
\end{equation}
with the same inner slope $\gamma=1.5$ and scale radius $r_a = 4\, r_h$ for all species.
For our Milky Way model, the stellar mass within $r_h$ is $2\,M_\bullet$.

\paragraph{Orbits.} An orbit is characterised by its binding energy $E$ and angular momentum $J$ per unit mass,
\begin{equation}
  E = \phi(r) - \frac{v^2}{2}, \qquad v^2 = v_r^2 + \frac{J^2}{r^2} ,
\end{equation}
so that bound orbits have $E > 0$.
In the equation above, $v$ is the velocity of the orbiting object, and $v_r$ its radial component.
The circular orbit of energy $E$ has radius $r_c(E)$ and angular momentum $J_c(E)$, given by
\begin{align}
  \label{eq:Ec}E &= \phi(r_c) + \frac{r_c\,\partial_r\phi(r_c)}{2},\\
  J^2_c &= -r_c^3\,\partial_r \phi(r_c) .
\end{align}
We also label each energy by the semi-major axis of the Keplerian circular orbit with the same angular momentum, $a_E = J_c^2(E)/(G M_\bullet) = r_c\,[1 + M_\star(<r_c)/M_\bullet]$, where $M_\star(<r_c)$ is the stellar mass enclosed within $r_c$.
The main variable we use for angular momentum is the normalised squared angular momentum $\R = J^2/J_c^2(E) \in [0, 1]$.
Close to the MBH, $J_c$ is replaced by its relativistic counterpart (Sec.~\ref{sec:geodesic}), so that $\R = 1$ remains the circular orbit.
The Newtonian pericentre $r_-$ and apocentre $r_+$ are the roots of $v_r = 0$, and the radial period is $P(E,\R) = 2\int_{r_-}^{r_+} \dd r/v_r$.

\paragraph{Distribution function.} Since relaxation is slow compared with the orbital motion, the distribution function of each species depends on the integrals of motion only, $f_i(E, \R)$ \citep{binneyGalacticDynamicsSecond2008}.
The number of objects per unit $E$ and $\R$ is
\begin{equation}
\begin{split}
    n_i(E,\R) &= g(E,\R)\, f_i(E,\R), \\
    g(E,\R) &= 4 \pi^2\, J_c^2(E)\, P(E,\R) ,
\end{split}
\end{equation}
where $g$ is the density of states \citep{cohnStellarDistributionBlack1978, merrittDynamicsEvolutionGalactic2013}.
The radial profiles follow from the time that each orbit spends at each radius (Eq.~\eqref{eq:nr} in Appendix~\ref{app:numerics}).

\subsection{Matching to Schwarzschild geodesics}
\label{sec:geodesic}

Relaxation is set far from the MBH, where orbits are Newtonian in the combined potential of the MBH and the cluster; captures and GW emission instead are set close to the MBH, where orbits are Schwarzschild geodesics.
We therefore associate with each point $(E, \R)$ two orbits:
the Newtonian orbit in the full potential, used for relaxation, and a Schwarzschild geodesic, used for captures and GW emission.
The two are matched in the intermediate region where both descriptions hold (Appendix~\ref{app:geodesic}).

\paragraph{Energy.} Well inside $r_h$ the stellar potential is nearly constant, $\phi_s(r) \simeq \phi_{s,0} \equiv \phi_s(0)$, and the orbit is Keplerian with binding energy $E_K \equiv E - \phi_{s,0}$ relative to the MBH alone.
We associate with it the geodesic of energy per unit rest mass
\begin{equation}\label{eq:Egd}
    E_\mathrm{gd} = c^2 - E_K = c^2 - (E - \phi_{s,0}) ,
\end{equation}
which reduces to the Keplerian orbit for $r \gg r_g = G M_\bullet/c^2$, where $c$ is the speed of light in vacuum \citep[][Box~25.6]{misnerGravitation1973}.

\paragraph{Circular orbits.} We compare the circular geodesic of energy $E_\mathrm{gd}$ (with radius $r_{c,\mathrm{gd}}$ and angular momentum $J_{c,\mathrm{gd}}$) with the Keplerian circular orbit of the same $E_K$ (with radius $r_{c,K}$ and angular momentum $J_{c,K}$) through the ratios
\begin{align}
  \xi_r(E_K) &= \frac{r_{c,\mathrm{gd}}}{r_{c,K}} \simeq 1 - \frac{3}{2}\,\frac{E_K}{c^2} ,\label{eq:rho}\\
  \xi_J(E_K) &= \frac{J^2_{c,\mathrm{gd}}}{J^2_{c,K}} \simeq 1 + \frac{9}{2}\,\frac{E_K}{c^2} ,\label{eq:rhoJ}
\end{align}
whose closed forms are given in Appendix~\ref{app:geodesic} (Fig.~\ref{fig:rho_rj}, left).
Both tend to unity far from the MBH ($E_K \to 0$), and depart from it only close to the innermost stable circular orbit (ISCO).
Since the potential is still dominated by the MBH where the two descriptions start to differ, we apply the correction as a factor to the Newtonian values, which include the stellar potential far from the MBH, defining
\begin{equation}
    J_{c,\GR}^2(E) = \begin{cases}
        J^2_{c}(E) & E \le \phi_{s,0},\\
        \xi_J(E-\phi_{s,0})\, J^2_{c}(E) & E > \phi_{s,0},
    \end{cases}
\end{equation}
and analogously $r_{c,\GR} = \xi_r\,r_c(E)$ for $E>\phi_{s,0}$.
From here on $\R = J^2/J^2_{c,\GR}(E)$.
The density of states and the diffusion coefficients are still computed over the Newtonian orbit with $J^2 = \R\, J^2_c$, so the number of objects in each cell is that of the Newtonian problem; we discuss this choice in Sec.~\ref{sec:caveats}.

\paragraph{Separatrix.} Compact objects merge with the MBH when their orbits cross the Schwarzschild separatrix, $p = (6 + 2e) \, r_g$, with $p$ the semi-latus rectum
\citep{Cutler1994, Stein2020}.
The corresponding angular momentum ranges from $J_\mathrm{sep} = \sqrt{12}\, G M_\bullet/c$ at the ISCO to $4\, G M_\bullet/c$ for the parabolic separatrix, and has a closed form in $E_\mathrm{gd}$ (Eq.~\eqref{eq:Jsep} in Appendix~\ref{app:geodesic}).
Orbits with $E \le \phi_{s,0}$ are bound only by the stellar potential and are parabolic near the MBH, to $\mathcal O(\phi_{s,0}/c^2)$.
Hence
\begin{equation}
  J_\mathrm{sep,\GR}(E) = \begin{cases}
        4\, G M_\bullet / c & E \le \phi_{s,0},\\
        J_\mathrm{sep}(E_\mathrm{gd}) & E > \phi_{s,0},
    \end{cases}
\end{equation}
with $E_\mathrm{gd}$ from Eq.~\eqref{eq:Egd}, and
\begin{equation}
  \R_\mathrm{sep} = \min\left(J^2_\mathrm{sep,\GR}/J^2_{c,\GR},\, 1\right) ,
\end{equation}
which reaches unity at the ISCO, the inner edge of the energy grid.

\paragraph{Orbital elements.} The GW rates (Sec.~\ref{sec:gw}) are written in terms of a semi-major axis and an eccentricity.
To each $(E, \R)$ we associate the geodesic with $E_\mathrm{gd}$ of Eq.~\eqref{eq:Egd} and $J^2_\mathrm{gd} = \R\, J^2_{c,\GR}(E)$, so that $\R = \R_\mathrm{sep}$ is exactly the separatrix and $\R = 1$ the circular orbit.
Its pericentre $r_p$ and apocentre $r_\mathrm{apo}$\footnote{We remark that these quantities differ from the Newtonian extrema $(r_-, r_+)$, defined at the beginning of this section.
These are used to compute the GW emission and the eccentricity of EMRIs; $r_p$ is also used to compute the pericentre of TDEs, as they can be relativistic.}
are roots of a cubic polynomial (Appendix~\ref{app:geodesic}), and we define
\begin{equation}\label{eq:elements}
  e = \frac{r_\mathrm{apo} - r_p}{r_\mathrm{apo} + r_p}, \qquad a = \frac{r_p + r_\mathrm{apo}}{2} ,
\end{equation}
so that $a(1-e^2) = p$.
Since geodesics do not close, these are not geometrical elements of the orbit.
They are a map of $(E, \R)$ that reduces to the Keplerian elements far from the MBH.
For orbits with $E \le \phi_{s,0}$ we take the parabolic geodesic, $e = 1$ and $p = 2 r_p$.

\subsection{Two-body relaxation}
\label{sec:FP}

Two-body relaxation drives a random walk in $E$ and $\R$.
Averaging the collisional Boltzmann equation over the orbit gives the orbit-averaged Fokker--Planck equation \citep{cohnStellarDistributionBlack1978, merrittDynamicsEvolutionGalactic2013, broggiBreakingBoundaries2025}
\begin{equation}\label{eq:OAFPE}
\begin{split}
      \frac{\partial n_i}{\partial t} = &- \frac{\partial}{\partial E}\left(\mathcal{F}_{E,i} + \mathcal{F}^\mathrm{GW}_{E,i}\right)
      - \frac{\partial}{\partial \R}\left(\mathcal{F}_{\R,i} + \mathcal{F}^\mathrm{GW}_{\R,i}\right) \\
      &+ \mathcal{S}_{\LC,i} ,
\end{split}
\end{equation}
where $\mathcal{F}_{E,i}$ and $\mathcal{F}_{\R,i}$ are the fluxes due to relaxation, $\mathcal{F}^\mathrm{GW}_{E,i}$ and $\mathcal{F}^\mathrm{GW}_{\R,i}$ those due to GW emission (Sec.~\ref{sec:gw}), and $\mathcal{S}_{\LC,i}$ is the sink term that describes the captures (Sec.~\ref{sec:losscone}).
The relaxation fluxes are
\begin{align}
    \mathcal{F}_{E,i} &= - \mathcal{D}^{(i)}_E f_i - \mathcal{D}^{(i)}_{EE}\, \partial_E f_i
    - \mathcal{D}^{(i)}_{E\R}\, \partial_\R f_i ,\\
    \mathcal{F}_{\R,i} &= - \mathcal{D}^{(i)}_\R f_i - \mathcal{D}^{(i)}_{E\R}\, \partial_E f_i
    - \mathcal{D}^{(i)}_{\R\R}\, \partial_\R f_i .
\end{align}
The coefficients are orbit averages of the local ones for an isotropic field population \citep{cohnStellarDistributionBlack1978, merrittDynamicsEvolutionGalactic2013, broggiExtremeMassRatio2022}, given in Appendix~\ref{app:coeffs}.
For a test species $i$ scattered by field objects of mass $m_j$, the drift coefficients $\mathcal{D}_E$ and $\mathcal{D}_\R$ scale as $m_i m_j$ and describe dynamical friction, which drives mass segregation.
The other coefficients scale as $m_j^2$ and describe diffusion.
For nearly radial orbits, relaxation is dominated by diffusion in $\R$, with $\mathcal{D}^{(i)}_{\R\R} \simeq 4\pi^2 J_c^2\, P\, \mathcal{D}_i(E)\, \R$, where $\mathcal{D}_i(E) = \lim_{\R\to0} \langle(\Delta \R)^2\rangle / (2\R)$ \citep{cohnStellarDistributionBlack1978}.

\subsection{Captures: the loss cone}
\label{sec:losscone}

\paragraph{Definition.} Objects passing too close to the MBH are captured: stars are tidally disrupted within the tidal radius $r_t = R_\star (M_\bullet/m_\star)^{1/3}$ \citep{hillsPossiblePowerSource1975}, with $R_\star$ and $m_\star$ the stellar radius and mass; compact objects merge with the MBH when they cross the separatrix.
Captures occur at the first pericentre passage of an orbit with $\R < \R_{\LC,i}(E)$, the loss cone of species $i$ \citep{merrittDynamicsEvolutionGalactic2013}.
For compact objects $\R_{\LC} = \R_\mathrm{sep}$.
For stars, we use the Newtonian criterion on nearly parabolic orbits: a star is disrupted if its pericentre is within $r_t$, i.e.\ if its angular momentum is below $J^2 \simeq 2\, G M_\bullet\, r_t$.
The parabolic Schwarzschild geodesic with this angular momentum (Sec.~\ref{sec:geodesic}) has the pericentre
\begin{equation}\label{eq:rpLC}
r_{p,\LC} = \frac{r_t}{2}\left(1 + \sqrt{1 - \frac{8\, r_g}{r_t}}\right) \, ,
\end{equation} 
and we define the tidal loss cone as the geodesics whose pericentre is below $r_{p,\LC}$ at every energy.
For $r_t < 8\, r_g$ the corresponding geodesic plunges:
all stars are swallowed whole, and we treat them as compact objects.
The edge of the loss cone is the geodesic with a turning point at $r_{p,\LC}$, whose angular momentum depends on energy only close to the MBH (Appendix~\ref{app:geodesic}).
The loss cone is a tiny region of phase space except at the highest binding energies:
$\R_{\LC,\star} \sim 10^{-6}$ at the influence radius of a Milky Way-like nucleus (Appendix~\ref{app:geodesic}).

\paragraph{Sink term and flux.} Loss-cone orbits are emptied within one period, and relaxation refills them from outside.
Following \citet{broggiBreakingBoundaries2025}, this process enters Eq.~\eqref{eq:OAFPE} as the sink term
\begin{equation}
    \mathcal{S}_{\LC,i} = - \frac{\Theta(\R_{\LC,i} - \R)}{P}\, n_i ,
\end{equation}
with $\Theta$ the Heaviside function.
The competition between refilling and emptying is measured by the filling factor
\begin{equation}\label{eq:q}
    q_i(E) = \frac{P(E, \R_{\LC,i})\, \mathcal{D}_i(E)}{\R_{\LC,i}} ,
\end{equation}
which is the change of $\R$ over one period relative to the size of the loss cone.
Tightly bound orbits have $q \ll 1$ (empty loss cone): objects are destroyed as soon as they diffuse in, and the flux is limited by diffusion.
Weakly bound orbits have $q \gg 1$ (full loss cone): the flux is limited by the rate at which objects reach pericentre.
Most tidal disruptions originate near $q = 1$ \citep{merrittDynamicsEvolutionGalactic2013}.
In steady state the flux into the loss cone is \citep{cohnStellarDistributionBlack1978, broggiBreakingBoundaries2025}
\begin{align}
    \mathcal{F}^\LC_i(E) &= \frac{4 \pi^2 J_c^2\, q_i\, \R_{\LC,i}}{\eta(q_i)}\,
    f_i(E,\R_{\LC,i}), \label{eq:FLC}\\
    \eta(q) &= \frac{\sqrt{q}\; I_0\!\left(2/\sqrt{q}\right)}{I_1\!\left(2/\sqrt{q}\right)} ,
    \label{eq:eta}
\end{align}
where $I_0$ and $I_1$ are modified Bessel functions of the first kind, with $\eta \simeq \sqrt q$ and $\eta \simeq q$ respectively in the empty and full regimes.
$\mathcal{F}^\LC_i$ is the contribution of relaxation to the differential capture rate $\dd \Gamma_i / \dd E$, where $\Gamma_i$ is the number of objects of species $i$ captured by the MBH per unit time.
We use Eq.~\eqref{eq:FLC} to compute $\mathcal{F}^\LC_i$ from the value of $f_i$ just outside the loss cone (Appendix~\ref{app:numerics}), replacing the classical Robin boundary condition \citep{cohnStellarDistributionBlack1978}.

\paragraph{Plunged stars.} For stars, the loss cone also contains orbits inside the separatrix, $\R < \R_\mathrm{sep}$.
Stars on these orbits cross the separatrix before their debris can escape: they are swallowed whole and produce no flare.
We call them plunged stars (PSs) and count them neither as TDEs nor as direct plunges, a term we reserve for compact objects.\footnote{However, plunged stars still emit the GW signal of a direct plunge.
In \citet{Arda2026} they are counted together with direct plunges.}
From the steady-state distribution inside the loss cone (Appendix~\ref{app:geodesic}), their fraction among stellar captures is
\begin{equation}\label{eq:wPS}
\begin{split}
    w_\mathrm{PS} = &\sqrt{\frac{\R_\mathrm{sep}}{\R_{\LC,\star}}}\times \frac{I_1\!\left(2\sqrt{\R_\mathrm{sep}/(q_\star\, \R_{\LC,\star})}\right)}{I_1\!\left(2/\sqrt{q_\star}\right)} ,
\end{split}
\end{equation}
which tends to $\R_\mathrm{sep}/\R_{\LC,\star}$ for a full loss cone.
All other stellar captures are TDEs.

\subsection{Gravitational wave emission}
\label{sec:gw}

Compact objects on eccentric orbits close to the MBH lose energy and angular momentum to GW emission.
We include it as a deterministic drift, with fluxes
\begin{equation}
      \mathcal{F}^\mathrm{GW}_{E,i} = \dot E_\mathrm{GW}\, n_i , \qquad
      \mathcal{F}^\mathrm{GW}_{\R,i} = \dot \R_\mathrm{GW}\, n_i ,
\end{equation}
which conserve the number of objects.
Since emission is concentrated at pericentre, the orbit-averaged rates are the losses of one pericentre passage \citep{Peters1964} divided by the radial period, $\dot E_\mathrm{GW} = \Delta E_\mathrm{GW}/P$ and $\dot J_\mathrm{GW} = -\Delta J_\mathrm{GW}/P$, with
\begin{align}
    \Delta E_\mathrm{GW} &= \frac{64\pi}{5}\, \frac{G^{7/2} M_\bullet^{5/2} m_i}
    {c^5\, a^{7/2} (1-e^2)^{7/2}}\, \mathcal{E}(e) , \label{eq:DEGW}\\
    \Delta J_\mathrm{GW} &= \frac{64\pi}{5}\, \frac{G^{3} M_\bullet^{2} m_i}
    {c^5\, a^{2} (1-e^2)^{2}} \left(1 + \frac{7}{8}e^2\right) , \label{eq:DJGW}\\
    \mathcal{E}(e) &= 1 + \frac{73}{24}e^2 + \frac{37}{96}e^4 , \label{eq:Ecal}
\end{align}
where $a$ and $e$ are the elements of Eq.~\eqref{eq:elements}.
The rate of change of $\R$ follows from its definition,
\begin{equation}\label{eq:Rdot}
    \dot \R_\mathrm{GW} = \frac{2\, J\, \dot J_\mathrm{GW}}{J_{c,\GR}^2}
    - \R\, \frac{\dd \ln J_{c,\GR}^2}{\dd E}\, \dot E_\mathrm{GW} .
\end{equation}
This prescription has three useful properties.
First, circular orbits stay circular, $\dot \R_\mathrm{GW} = 0$ at $\R = 1$ (Appendix~\ref{app:geodesic}).
Second, the flux through the separatrix is finite, so objects cross it in a finite time, as in a real inspiral.
Third, the losses depend only on $p=a(1-e^2)$
and $e$, so they remain finite and continuous for orbits bound only by the stellar potential ($a \to \infty$, $e \to 1$, $p = 2r_p$).

\subsection{Extreme mass ratio inspirals and direct plunges}
\label{sec:emri}

\paragraph{Definition.} A compact object can reach the separatrix in two ways.
Relaxation can place it directly on a plunging orbit, with negligible GW emission beforehand: a direct plunge (DP).
Alternatively, GW emission can shrink its orbit over many pericentre passages until it crosses the separatrix: an EMRI.
Rather than separating the two by comparing timescales \citep[e.g.\ at a critical energy;][]{broggiExtremeMassRatio2022}, we define EMRIs by their observable outcome: objects driven into the LISA band and then through the separatrix by GW emission.
We set the edge of the band at the semi-major axis of the circular orbit\footnote{For a circular orbit at $P_\mathrm{LISA}$ the dominant GW harmonic is at $2\times10^{-4}\,\mathrm{Hz}$, at the lower edge of the LISA band. Most of our objects are still eccentric there (Fig.~\ref{fig:6pop_ecc}), so their emission peaks at higher harmonics and they enter the band earlier than this threshold implies. Highly eccentric objects well outside $a_\mathrm{LISA}$ can also be detected as repeated bursts at each pericentre passage \citep{BerryGair2013}; \citet{Arda2026} study their detectability in the Milky Way. We adopt this simple threshold, shared with other works, to allow a direct comparison.} with period $P_\mathrm{LISA} = 10^4\,\mathrm{s}$,
\begin{equation}\label{eq:aLISA}
\begin{split}
    a_\mathrm{LISA} &= \left( \frac{G M_\bullet\, P_\mathrm{LISA}^2}{4\pi^2} \right)^{1/3} \\
    &= 18.7\, r_g \left(\frac{M_\bullet}{4\times10^6\,M_\odot}\right)^{-2/3} .
\end{split}
\end{equation}
Inside $a_\mathrm{LISA}$, GW emission dominates relaxation by orders of magnitude, so every compact object there eventually crosses the separatrix.
EMRIs are therefore all captures of compact objects at $a_E < a_\mathrm{LISA}$, and the EMRI rate equals the flux of compact objects through $a_\mathrm{LISA}$.
All other captures of compact objects are direct plunges, some of which follow an eccentric inspiral that crosses the separatrix before reaching $a_\mathrm{LISA}$; in the six-population model of Sec.~\ref{sec:6pop}, all the captures of compact objects with $a_\mathrm{LISA} <  a_E < 10\,a_\mathrm{LISA}$ ($100\,a_\mathrm{LISA}$) amount to $3\%$ ($7\%$) of the EMRIs, and to less than $10^{-4}$ of the direct plunges.

Stars with $r_t > 8\, r_g$ are never EMRIs: GW emission brings their pericentre to $r_{p,\LC}$, where they are disrupted well before    crossing the separatrix.

\paragraph{GW flux through the separatrix.} Inside $a_\mathrm{LISA}$ the final crossing of the separatrix can be driven either by GW emission or by relaxation; the latter enters through the sink term (Appendix~\ref{app:laststep}).
The GW contribution is the analogue of $\mathcal{F}^\LC_i$: the number of objects on the separatrix times the change of their angular momentum relative to it per pericentre passage.
Since an orbit crosses the separatrix when $J^2 - J^2_\mathrm{sep}$ changes sign, and $n = gf$, the period cancels and
\begin{equation}\label{eq:FGW}
\begin{split}
    \frac{\dd \Gamma_{\mathrm{GW},i}}{\dd E} = \frac{4\pi^2}{\xi_J}\, & f_i(E, \R_\mathrm{sep}) \\
    & \times \left( 2 J_\mathrm{sep}\, \Delta J_\mathrm{GW}
    + \frac{\dd J^2_\mathrm{sep}}{\dd E}\, \Delta E_\mathrm{GW} \right)\!\bigg|_\mathrm{sep} ,
\end{split}
\end{equation}
where $\xi_J = J^2_{c,\GR}/J^2_c$ converts the normalisation of $\R$ to that of $g$. In terms of the eccentricity of the separatrix orbit, $e = e_\mathrm{sep}(E)$ (Appendix~\ref{app:geodesic}),
\begin{align}
    \frac{\dd \Gamma_{\mathrm{GW},i}}{\dd E} &= \frac{256\pi^3}{5}\, \frac{m_i}{M_\bullet}
    \left(\frac{G M_\bullet}{c}\right)^2 \frac{h_\mathrm{sep}(e)}{\xi_J}\,
    f_i(E, \R_\mathrm{sep}) , \label{eq:FGWexplicit}\\
    h_\mathrm{sep}(e) &= \frac{\left(1 + 7e^2/8\right)(1+e)^{3/2} - \mathcal{E}(e)}
    {(3+e)\,(3-e)^{1/2}\,(1+e)^2} . \label{eq:hsep}
\end{align}
The two terms in Eq.~\eqref{eq:FGW} have opposite signs, since $\dd J^2_\mathrm{sep}/\dd E < 0$, and nearly cancel: angular momentum loss pushes the orbit through the separatrix, while energy loss moves the separatrix to lower angular momentum, away from the orbit (Appendix~\ref{app:geodesic}).
Unlike $\mathcal{F}^\LC_i$, this rate does not depend on the diffusion coefficients, but only on the population of orbits on the separatrix.

\subsection{Timescales}
\label{sec:validity}

To compare relaxation and GW emission throughout the discussion, we define the timescale of a process as the time in which it changes the energy or the angular momentum of an orbit by order of itself.
For the energy, $E$ includes the offset of the stellar potential $\phi_{s,0}$, so we adopt the following quantity to compute timescales:
\begin{equation}\label{eq:Eorb}
    E_\mathrm{orb} = \left|\frac{\dd E}{\dd \ln a_E}\right| = \frac{J_c^2}{2\, r_c^2} ,
\end{equation}
the kinetic energy of the circular orbit of energy $E$.

The relaxation time is defined in terms of the Fokker--Planck coefficients,
\begin{equation}\label{eq:trlx} 
  t_\mathrm{rlx} = g\, \min\left(\frac{E_\mathrm{orb}^2}{|\mathcal{D}_{EE}|},\,
  \frac{\R^2}{|\mathcal{D}_{\R\R}|},\, \frac{E_\mathrm{orb}}{|\mathcal{D}^{(i)}_{E}|},\,
  \frac{\R}{|\mathcal{D}^{(i)}_{\R}|}\right) ,
\end{equation}
and the GW time is\footnote{This is shorter than the time GW emission needs to change $\R$ by order of itself, $\R/|\dot\R_\mathrm{GW}|$.
In the Keplerian limit the ratio of the two is $(6/19)\,\mathcal{E}(e)/[e^2 (1 + 121 e^2/304)] \geq 1$, which tends to $1$ for $e \to 1$.
We verified that $t_\mathrm{GW} \leq \R/|\dot\R_\mathrm{GW}|$ also with the relativistic rates of Eq.~\eqref{eq:Rdot}.},
\begin{equation}\label{eq:tgw} 
  t_\mathrm{GW} = \frac{a_E}{|\dot a_{E,\mathrm{GW}}|} = \frac{E_\mathrm{orb}}{|\dot E_\mathrm{GW}|} .
\end{equation}
GW emission dominates where $t_\mathrm{GW} < t_\mathrm{rlx}$ (Fig.~\ref{fig:zeta}). On generic orbits, both these timescales depend on the mass of the species considered; however, at low $\R$ the relaxation time reduces to $t^\R_\mathrm{rlx} = g\, \R^2/|\mathcal{D}_{\R\R}|$ for all species.

The regions of Fig.~\ref{fig:zeta} where relaxation or GW emission changes the orbit by order of itself within one period, $t^\R_\mathrm{rlx} < P$ or $t_\mathrm{GW} < P$, mark the limits of the orbit average; we discuss them in Sec.~\ref{sec:caveats}.

\section{Simulations}
\label{sec:simulations}
In this second part of the paper we apply the model of Sec.~\ref{sec:model} to the nucleus of the Milky Way.
We first describe the numerical setup.
We then compare our results with those of \citet{broggiExtremeMassRatio2022} (Sec.~\ref{sec:b22}), and evolve a nucleus with six populations of stars and compact objects (Sec.~\ref{sec:6pop}).

\subsection{Numerical setup}
\label{sec:numerics}
We evolve Eq.~\eqref{eq:OAFPE} on a grid in two coordinates, $(s, z)$, with $N_s$ columns in energy and $N_\R$ rows in angular momentum.
Appendix~\ref{app:numerics} gives the details.
The energy coordinate $s$ covers both the cluster and the region around the MBH, down to the ISCO.
The second coordinate, $z$, replaces $\R$ and follows the GW evolution.
GW emission conserves a combination of the semi-major axis and the eccentricity, the Peters label $\zeta_P = \ln(a/r_g) - \ln h(e)$, with $h(e)$ given in Appendix~\ref{app:numerics} \citep{Peters1964}.
At each energy, $z$ measures how far an orbit is from the separatrix, in units of this label: $z = 0$ is exactly the separatrix, and $z = 1$ is a nearly circular orbit.
A row at fixed $z$ is therefore a fixed fraction of the way, in Peters label, between the separatrix and the circular orbit.
Close to the MBH the rows follow the tracks along which GW emission moves the orbits, so that the GW flux runs nearly parallel to them (Fig.~\ref{fig:zeta}).
Near the loss cone the rows are logarithmic in $\R$, so that the boundary layer at its edge is resolved at every energy.

The rates are converged in the resolution of the grid, the orbit averages and the time step to a few per cent (Appendix~\ref{app:convergence}).

\newcommand{\citeBtwentytwo}{\citet{broggiExtremeMassRatio2022}}
\subsection{Comparison with \texorpdfstring{\citeBtwentytwo}{Broggi et al. (2022)}}
\label{sec:b22}

\begin{figure*}
    \centering
    \includegraphics[width=\linewidth]{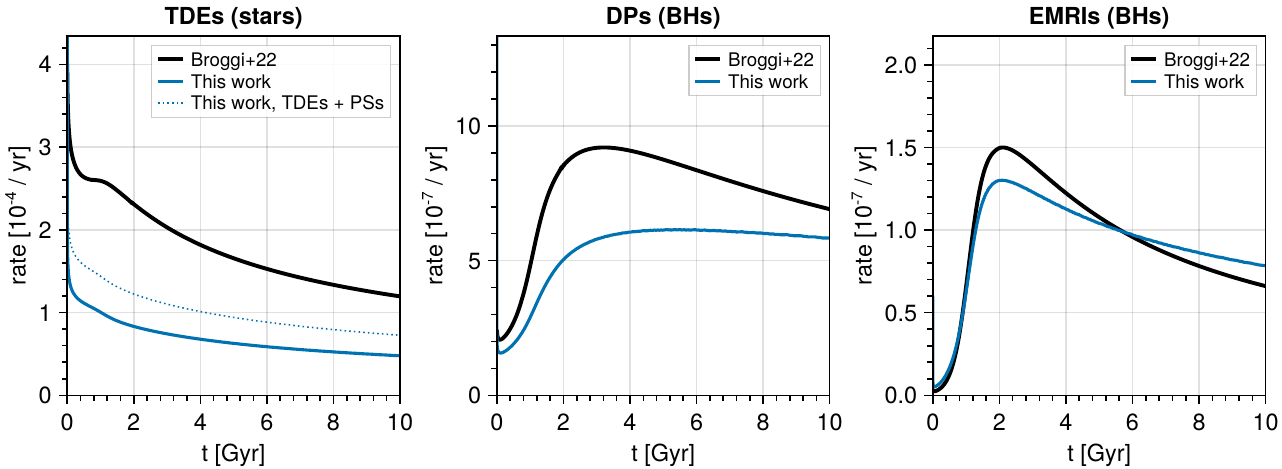}
    \caption{Rates of TDEs (left), direct plunges of BHs (centre) and EMRIs (right) in the two-population Milky Way model, as a function of time.
    Black: \citet{broggiExtremeMassRatio2022}.
    These curves are their self-similar rates, rescaled with the peak values and times of the model.
    Blue: this work.
    In the left panel, the dotted blue line adds the plunged stars (PSs) to the TDEs.
    These stars are swallowed entirely by the MBH without emitting light, and \citet{broggiExtremeMassRatio2022} counted them as TDEs.
    }
    \label{fig:b22_rates}
\end{figure*}

\begin{figure}
    \centering
    \includegraphics[width=\linewidth]{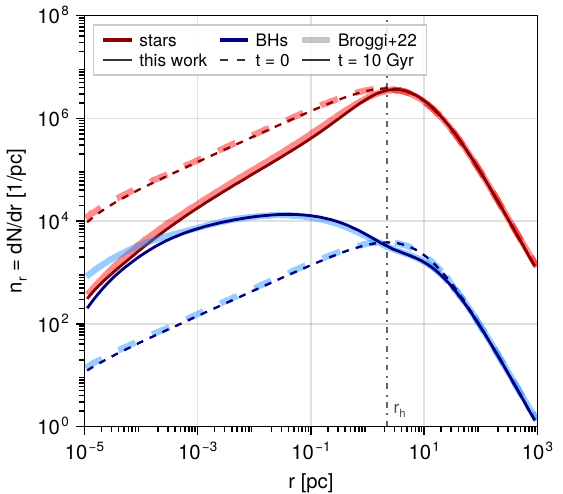}
    \caption{Radial distribution $n_r = \dd N/\dd r$ of stars (red) and BHs (blue) in the two-population Milky Way model, at $t = 0$ (dashed) and $t = 10\,\mathrm{Gyr}$ (solid).
    Thick, light lines: \citet{broggiExtremeMassRatio2022}, renormalised (see text).
    Thin, dark lines: this work.
    The vertical line marks the influence radius $r_h$.}
    \label{fig:b22_density}
\end{figure}

We evolve the Milky Way model of \citet{broggiExtremeMassRatio2022} from the same initial conditions. The model has stars of $1\,M_\odot$ with tidal radius $19 \,r_g$ and stellar BHs of $10\,M_\odot$, with a BH number fraction of $10^{-3}$, in an isotropic Dehnen profile with $\gamma = 1.5$, $r_a = 4\,r_h$ and total mass $20.2\,M_\bullet$.
We compare the rates in Fig.~\ref{fig:b22_rates} and the radial distributions in Fig.~\ref{fig:b22_density}.
We recover the EMRI rate: it peaks at $t \simeq 2\,\mathrm{Gyr}$ as in the original model, with a peak $13\%$ lower and a slower decline.
As a result, the number of EMRIs formed in $10\,\mathrm{Gyr}$ agrees within $2\%$.
In contrast, the rates of TDEs and of direct plunges of BHs are lower at all times, by factors of $2.6$ and $1.4$ on average.
Part of the difference in TDEs is a matter of definition:
\citet{broggiExtremeMassRatio2022} counted all the stars that reach the tidal radius, including the plunged stars, which emit no light; including them, the ratio becomes $1.7$.

The difference does not come from the evolution of the distribution function.
Outside the influence radius, the radial profiles agree to a few per cent at all times;
inside it, the evolution over $10\,\mathrm{Gyr}$ is similar. 
The largest difference is the depletion of BHs within $\sim 10^{-4}\,\mathrm{pc}$, where GW emission drives them to the separatrix, while the grid of \citet{broggiExtremeMassRatio2022} did not include GW emission, and BHs could leave it only through the loss cone\footnote{The profiles in Fig.~4 of \citet{broggiExtremeMassRatio2022} are missing a multiplicative factor of $\pi$.
  In Fig.~\ref{fig:b22_density} we rescale them so that their initial profiles match ours outside the influence radius, where both follow the same initial model.}.
This depletion, however, is far inside the influence radius, where the density that feeds TDEs and plunges is set, and differences this small cannot account for a factor of two in the rates.

The discrepancy is instead in the flux into the loss cone at low energies, i.e.\ at large semi-major axes, around and beyond the influence radius.
There, where most TDEs and plunges originate, the loss cone is partially or fully refilled within an orbital period ($q \gtrsim 1$).
In this regime the two calculations differ in two respects.
The first is the treatment of the loss cone: we describe it as a sink, Eq.~\eqref{eq:FLC};
\citet{broggiExtremeMassRatio2022}, instead, imposed a boundary condition at the first cell of the grid above $\R_\LC$.
The second is the resolution of the distribution close to the loss cone.
On a uniform grid with $N_\R = 200$, the first cell, $\Delta\R = 5\times10^{-3}$, is three orders of magnitude wider than the loss cone at the influence radius, $\R_\LC \sim 10^{-6}$.
Therefore, the boundary layer at its edge, where the flux into the loss cone is set, is not resolved.
Our grid, in contrast, resolves it logarithmically in $\R$ down to the loss cone at every energy, and the flux coefficients are fully resolved.
Neither difference matters at the high energies where EMRIs form, as they are in the empty loss cone regime ($q \ll 1$), where the flux is set by diffusion in $\R$ well outside the loss cone.

\subsection{A Milky Way nucleus with six populations}
\label{sec:6pop}

\paragraph{Model.}
We split the nuclear cluster of the Milky Way model of Sec.~\ref{sec:b22} into six populations: brown dwarfs (BDs), low-mass main-sequence stars, compact enough to be swallowed whole (MS-compact), higher-mass and less compact main-sequence stars that can be tidally disrupted (MS-TDE), white dwarfs (WDs), neutron stars (NSs) and stellar BHs.
Their masses and number fractions are given in Table~\ref{tab:6pop} (see the next paragraph for details).
We keep the MBH mass, $M_\bullet = 4\times10^6\,M_\odot$, and the total mass of the cluster, $20.2\, M_\bullet$, of \citet{broggiExtremeMassRatio2022}.
We also keep their initial profile: an isotropic Dehnen model with $\gamma = 1.5$ and $r_a = 4\, r_h$ for all populations.
Since all the populations start from the same profile, mass segregation develops during the evolution.
The tidal radius of MS-TDE stars is $r_t = 12.4\, r_g$, and they are disrupted at geodesic pericentres $r_p < r_{p,\LC} = 9.9\, r_g$ (Eq.~\ref{eq:rpLC}).
All the other populations are treated as compact, and are captured at the separatrix: the tidal radii of the BDs ($5.6\, r_g$) and of the lighter main-sequence stars ($7.9\, r_g$) are below $8\, r_g$, and we therefore neglect their disruption (Sec.~\ref{sec:losscone}).
We evolve the system for $10\,\mathrm{Gyr}$ with GW emission, on a grid with $N_\R \times N_s = 400 \times 800$.
This is twice the resolution of the reference run in the convergence tests of Appendix~\ref{app:convergence}.

\begin{table}[!htbp]
    \centering
    \caption{Populations of the six-population model}
    \label{tab:6pop}
    \renewcommand{\arraystretch}{1.25}
    \begin{tabular}{lccl}
        \hline
        Population & $m\ [M_\odot]$ & number fraction & capture \\
        \hline
        BD         & $0.0370$ & $0.205$  & separatrix \\
        MS-compact & $0.159$  & $0.329$  & separatrix \\
        MS-TDE     & $0.543$  & $0.404$  & $r_t=12.4\,r_g$ \\
        WD         & $0.741$  & $0.0552$ & separatrix \\
        NS         & $1.38$   & $3.90\times10^{-3}$ & separatrix \\
        BH         & $11.6$   & $2.47\times10^{-3}$ & separatrix \\
        \hline
    \end{tabular}
    \par\smallskip
    {\footnotesize\raggedright \textit{Notes.} Mass of the objects, fraction of the total number of objects, and the radius at which the MBH captures them:
    the separatrix for the populations treated as compact, the edge of the tidal loss cone (Eq.~\ref{eq:rpLC}) for the MS-TDE stars.\par}
\end{table}

\paragraph{Choice of the masses.} 
Here we motivate the choices of the masses and number fractions of Table \ref{tab:6pop}; Appendix \ref{app:5pop} gives more details.

Our initial conditions represent the nucleus right after the last major merger of the Milky Way, 8--11\,Gyr ago \citep{Helmi2018, Belokurov2018}, and the run evolves it for $10\,\mathrm{Gyr}$, up to the present day.
Observations indicate that the nuclear cluster is dominated by old stars, with most of its mass formed more than 10\,Gyr ago \citep{Pfuhl2011, 2020A&A...641A.102S}, like most stars in the Milky Way \citep{vanDokkum2013, Snaith2014, Ratcliffe2026}.
We therefore assume that at the time of the merger stars were about 3\,Gyr old, and model the populations as the stars and remnants 3\,Gyr after a single burst of star formation.
Since Caronte does not include stellar evolution, the populations then stay fixed during the run.
The BHs and NSs form within $\sim 50\,\mathrm{Myr}$ of the burst, and their number does not depend on this choice; an older population would instead have turned part of the MS-TDE stars into WDs.

The stars are born with the initial mass function (IMF) of \citet{2024ApJS..271...55K}, which is measured from the census of about 3600 stars and BDs within 20 pc of the Sun, down to $0.01 \, M_\odot$. The census includes the BDs, so their number relative to main-sequence stars, which sets one of our populations, comes from observations. The IMF agrees with previous estimates at most masses \citep{2001MNRAS.322..231K,2026enap....2..173K}. Going to low masses it is flatter between $0.05$ and $0.22 \, M_\odot$ and rises below $0.05 \, M_\odot$. At high masses, we extend the slope to $150 \, M_\odot$, close to the most massive stars observed \citep{2022ApJ...935..162K}. We adopt a metallicity $Z=0.02$, since the stars of the Milky Way NSC are mostly metal-rich \citep{2020A&A...641A.102S,2026A&A...708A..77G}.

The initial mass of a star sets the mass of the corresponding object after 3 Gyr. Stars lighter than $0.075 \, M_\odot$, the minimum mass for stable hydrogen burning \citep{2000ARA&A..38..337C}, never reach the main sequence and we count them as BDs. We consider stars up to $1.45 \, M_\odot$ to still be on the main sequence after 3 Gyr following the main-sequence lifetimes of \citet{2000MNRAS.315..543H}, and heavier stars to have exhausted the hydrogen in their core, leaving a remnant. To estimate the masses of the remnants, we use prescriptions based on the same stellar models: the PARSEC tracks \citep{2012MNRAS.427..127B,2014MNRAS.445.4287T,2014MNRAS.444.2525C,2015MNRAS.452.1068C,2017ApJ...835...77M,2019MNRAS.485.5666P,2020MNRAS.498.3283P}. For stars up to $8.2 \, M_\odot$, close to the lowest mass of the progenitors of core-collapse supernovae \citep{2009ARA&A..47...63S}, we assume they form WDs, following the initial--final mass relation of \citet{2018ApJ...866...21C}. We consider heavier stars to result in NSs or stellar BHs, with a remnant mass from the data in \citet{2017MNRAS.470.4739S}. We call NSs the remnants lighter than $2.3 \, M_\odot$, the maximum mass of a NS allowed by current equations of state \citep{2025PhRvX..15b1014K}, and stellar BHs the heavier ones. The precise adopted threshold has little effect: moving it between $2.1$ and $2.5 \, M_\odot$ changes the mass of the BHs in the model by $2 \%$.

We split the main-sequence stars by their fate when approaching the MBH, since they can either be disrupted or swallowed whole depending on their tidal radii (Sec.~\ref{sec:losscone}). We compute those from a PARSEC isochrone at the same age and metallicity as those assumed above. Along the main sequence, the tidal radius grows with the mass of the star and crosses $8 \, r_g$ at $m_\star = 0.254 \, M_\odot$; lighter stars form the MS-compact population, heavier stars the MS-TDE one. The latter contains $55 \%$ of the main-sequence stars and $81 \%$ of their mass, and we compute $r_t$ as their average tidal radius.

\begin{figure}[!htbp]
      \centering
      \includegraphics[width=\linewidth]{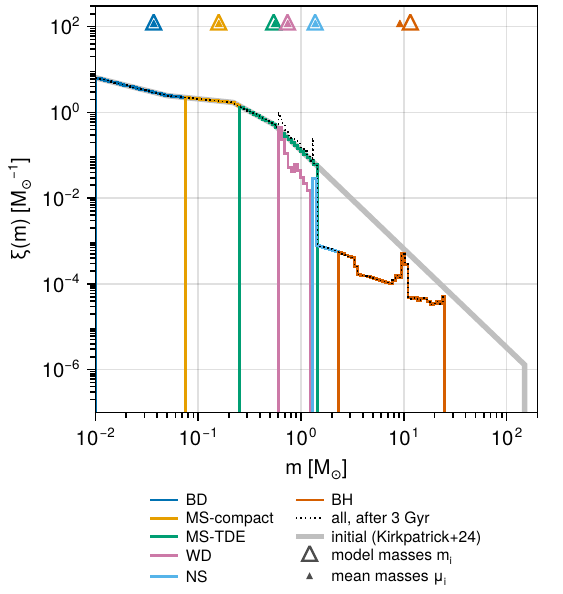}
      \caption{Mass function of the stars and remnants of the six-population model, $3\,\mathrm{Gyr}$ after a single burst of star formation, per unit mass and normalised to one object.
      Grey: the initial mass function of \citet{2024ApJS..271...55K}.
      Coloured: the present masses of the objects of each population; dotted black: their sum.
      Stars lighter than the turn-off mass, $1.45\,M_\odot$, keep their initial mass, while the heavier ones have become WDs, NSs and BHs.
      Triangles at the top: the mass of each population in the model, $m_i$ (large, empty; Table~\ref{tab:6pop}), and the mean mass of its objects, $\mu_i$ (small, filled).
      The two nearly coincide for all populations but the BHs, whose model mass is raised to conserve $\langle m^2\rangle$ (Eq.~\ref{eq:moments}).}
      \label{fig:massfunction}
\end{figure}

In Caronte, each population is then represented by objects of a single mass $m_i$, with a population number fraction $n_i$. We choose the six masses so that the model has the same mean mass and the same mean squared mass of the whole evolved mass function:
\begin{equation}\label{eq:moments}
\begin{aligned}
\sum_i n_i\, m_i   &= \langle m\rangle   = 0.354\,M_\odot,\\
\sum_i n_i\, m_i^2 &= \langle m^2\rangle = 0.498\,M_\odot^2 \, ,
\end{aligned}
\end{equation}
since these moments determine the number of objects and the Fokker--Planck coefficients in the model (see Sec.~\ref{sec:FP}). We impose the two conditions of Eq.~\eqref{eq:moments} and take the masses closest to the means, measuring the distance of each population in units of the spread of its masses. In this way, populations with a wide range of masses can move further from their means than narrow ones. The BHs, whose masses range from $2.3$ to $25 \, M_\odot$ and which carry $60 \%$ of $\langle m^2\rangle$, absorb most of the difference: the final representative mass of their population is $11.6 \, M_\odot$, against a mean of $9.2 \, M_\odot$, while the masses of the other populations stay within $3 \%$ of their means. The BHs are then $8 \%$ of the mass of the model, against $6.4 \%$ of the evolved mass function. See Fig.~\ref{fig:massfunction} for a visual representation.

We caution that, although the model is designed to represent a realistic nucleus, the rates of each population depend on how the mass function is split into populations.
We test this with a five-population model in Appendix~\ref{app:5pop}: the EMRI rates change by a factor $\lesssim2.5$, well below an order of magnitude, while other rates change proportionally to the number of objects of each species.

\paragraph{Final state.}
\begin{figure*}
    \centering
    \includegraphics[width=\linewidth]{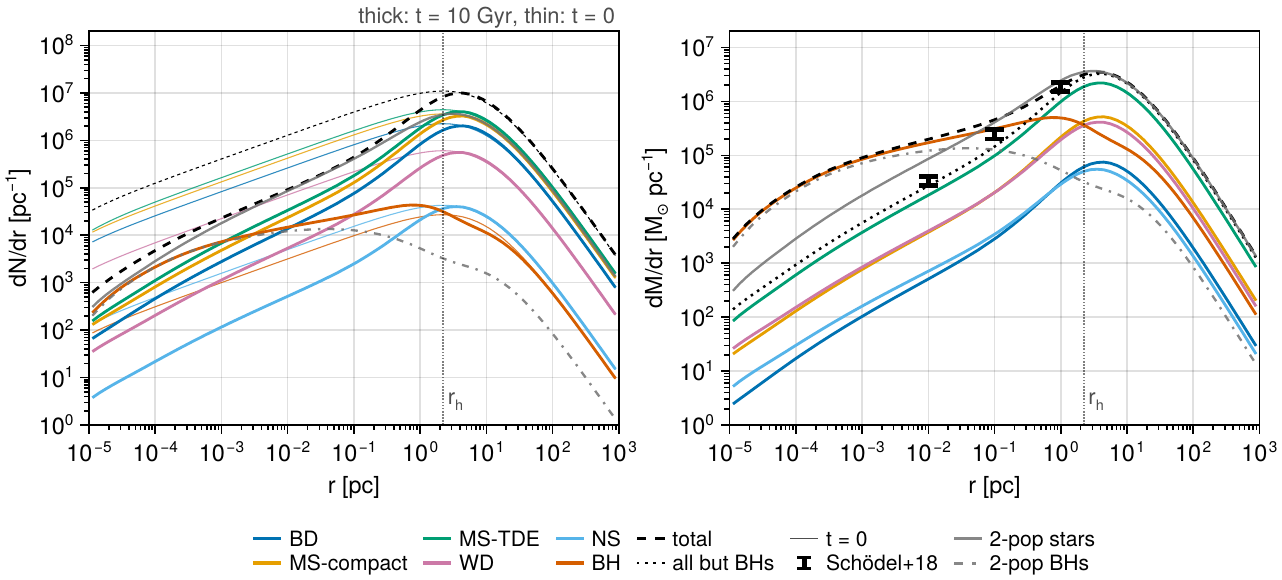}
    \caption{Radial distribution of the six populations at $t = 10\,\mathrm{Gyr}$ (thick lines), computed from the distribution function with Eq.~\eqref{eq:nr}.
    Left: number of objects per unit radius, $\dd N/\dd r$.
    Right: mass per unit radius, $\dd M/\dd r = m\, \dd N/\dd r$.
    Each population has the same colour in both panels.
    The dashed black lines are the totals.
    The dotted black line (right) is the total of all the populations but the BHs.
    Thin lines (left): the same at $t = 0$.
    Grey: the two-population model of Sec.~\ref{sec:b22} at $t = 10\,\mathrm{Gyr}$ (stars solid, BHs dash-dotted).
    Black error bars: the density derived by \citet{Schodel2018}, as $4\pi r^2 \rho$.
    The grey vertical line marks the influence radius $r_h$.}
    \label{fig:6pop_density}
\end{figure*}
Fig.~\ref{fig:6pop_density} shows the radial distribution of the six populations after $10\,\mathrm{Gyr}$, computed from the distribution function with Eq.~\eqref{eq:nr}.
Far outside the influence radius the profiles hardly change;
just outside it, the BHs are depleted as they sink towards the centre, while the lighter populations gain slightly;
inside the influence radius, the BHs segregate.
Their density profile steepens from the initial $\rho \propto r^{-1.5}$ to $\rho \propto r^{-\gamma}$ with $\gamma \simeq 1.7$ between $10^{-3}$ and $10^{-1}\,\mathrm{pc}$ -- close to the $\gamma = 7/4$ of a single-mass population around an MBH \citep{bahcallStarDistributionBlack1976}; their number within $0.1\,\mathrm{pc}$ increases by a factor of about $3$ during the evolution.
The lighter populations are, instead, displaced: their profiles flatten to $\gamma \simeq 1.3$, nearly independently of their mass, and their number within $0.1\,\mathrm{pc}$ drops by a factor of about $10$.
Over $10\,\mathrm{Gyr}$ the MBH captures $6.4\%$ of the BHs and $1\%$ of each of the other populations.

Since we model the Milky Way, the final state can be compared with the observational constraints on the Galactic Centre.
The redistribution of the different populations changes the mass enclosed within the orbit of the star S2, between its pericentre and apocentre ($0.6$--$9.4\,\mathrm{mpc}$).
It decreases from $2700\,M_\odot$ in the initial conditions to $1350\,M_\odot$ at the end of the evolution; of this, $1200\,M_\odot$ are in about one hundred segregated BHs.
This mass can be compared with direct dynamical constraints:
the orbits of S2 and of other S-stars give no detection of an extended mass around SgrA$^*$, with a $1\sigma$ upper limit of $\approx 1000$--$1200\,M_\odot$ for power-law profiles comparable to ours, and $\approx 4000\,M_\odot$ at $3\sigma$ \citep{GRAVITY2024}.
Our final value is slightly above the $1\sigma$ limit, and comparable to the mass-segregated cusp used as a theoretical benchmark by \citet{GRAVITY2024}: a five-component Fokker--Planck model by \citet{ZhangAmaroSeoane2024}, with populations close to those of Appendix~\ref{app:5pop}.
Modelling the BHs as discrete perturbers of the orbit of S2, \citet{CaputoDomcke2026} derive a $1\sigma$ upper limit of $(1.3$--$1.7)\times10^3\,M_\odot$ on the mass of BHs between its pericentre and apocentre, above the $\simeq 1200\,M_\odot$ of our BHs.

The evolution also brings the inner profile closer to the observed one.
\citet{Schodel2018} derive the density of the old, light-emitting stars of the nuclear cluster from the diffuse light, assuming a constant mass-to-light ratio.
Inside a break at $\simeq 3\,\mathrm{pc}$, close to the influence radius, this density follows a cusp with $\gamma = 1.1$--$1.4$.
Our initial profile matches this density at $r_h$, $6\times10^4\,M_\odot\,\mathrm{pc}^{-3}$, but exceeds it by a factor of $\gtrsim 5$ inside.
Mass segregation then flattens the inner profile, and by the end of the evolution the density of the light-emitting populations (BHs excluded) is within a factor of $\lesssim 2$ of the observed one (Fig.~\ref{fig:6pop_density}). 
The total density close to the MBH is higher, since it includes the segregated BHs, which do not emit light.

\paragraph{Rates.}
\begin{figure*}
    \centering
    \includegraphics[width=\linewidth]{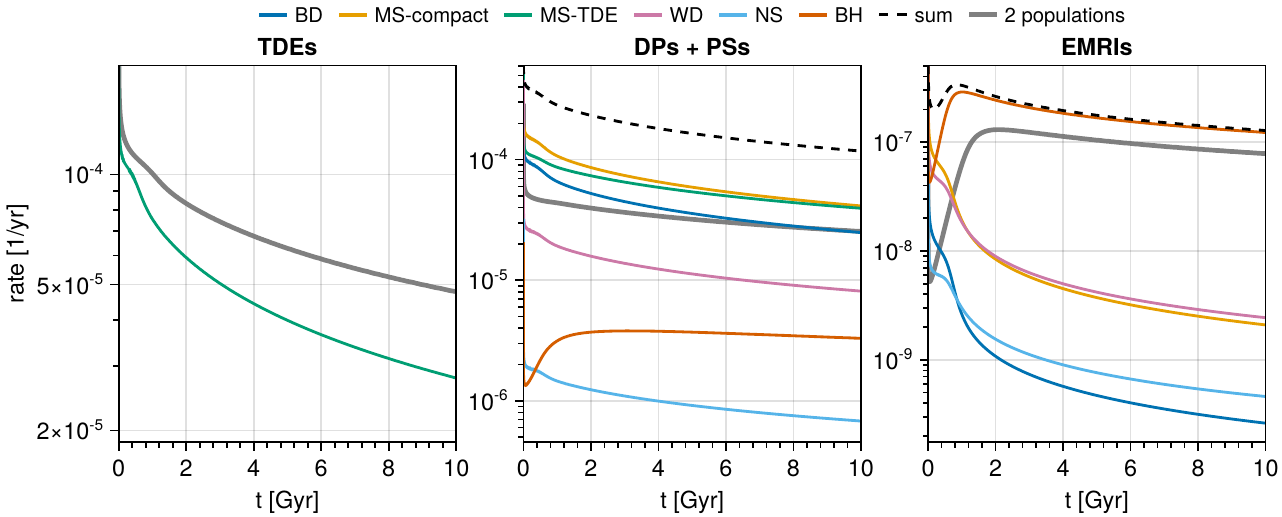}
    \caption{Rates of TDEs (left), direct plunges of compact objects and plunged stars (DPs + PSs, centre) and EMRIs (right) of each population of the six-population model, as a function of time.
    The dashed black lines are the sums over the populations.
    Grey: the two-population model of Sec.~\ref{sec:b22}.
    It shows the TDEs of its stars, and the DPs + PSs and EMRIs of all its objects (plunged stars and BHs), to be compared with the dashed sums.
    The mean rates are listed in Table~\ref{tab:rates}.}
    \label{fig:6pop_rates}
\end{figure*}
Fig.~\ref{fig:6pop_rates} shows the loss-cone rates of the six populations.
TDEs are produced only by the MS-TDE stars, at a mean rate of $4.7\times10^{-5}\,\mathrm{yr}^{-1}$ over $10\,\mathrm{Gyr}$.
This is $0.68$ times that of the two-population model on average.
Since the number of stars in the initial profile is similar, the difference comes mostly from the smaller tidal radius of the MS-TDE stars, which also sends a larger fraction of them inside the separatrix as plunged stars.

Direct plunges and plunged stars are dominated by the light populations, which are the most numerous (Table~\ref{tab:rates}). Over $10\,\mathrm{Gyr}$ the MBH swallows objects at a total rate of $1.9\times10^{-4}\,\mathrm{yr}^{-1}$: about four times the TDE rate and $5.6$ times the rate in the two-population model, as the stellar mass is split among the light, compact constituents.
The BHs contribute only $2\%$ of the DPs + PSs, $3.4\times10^{-6}\,\mathrm{yr}^{-1}$;
this is $6.4$ times the rate of the BHs of the two-population model, roughly in proportion to their initial number.
The detectability of all these plunges with LISA is studied in \citet{Arda2026}.

EMRIs are mostly BHs: $1.7\times10^3$ of the $1.9\times10^3$ EMRIs in $10\,\mathrm{Gyr}$ ($89\%$), at a mean rate of $1.7\times10^{-7}\,\mathrm{yr}^{-1}$.
The other EMRIs are $100$ MS-compact stars, $85$ WDs, $15$ BDs, and $14$ NSs.
The MS-TDE stars do not produce EMRIs: those driven by GW emission into the LISA band reach the edge of their loss cone, $r_{p,\LC}$, before the separatrix, and are disrupted (see below).
Despite the larger number of BHs, the BH EMRI rate of the six-population model is only $1.9$ times that of the two-population model on average, and $1.6$ times at the end of the evolution.
The reason is that within $\sim 0.5\,\mathrm{pc}$ the BHs dominate the mass density (Fig.~\ref{fig:6pop_density}), so that their relaxation near the MBH is driven mostly by the BHs themselves:
the density they reach, and hence the EMRI rate, depends only weakly on their total number.
Mass segregation is, however, stronger in the six-population model, and the rate peaks earlier ($1\,\mathrm{Gyr}$ against $2\,\mathrm{Gyr}$).
The EMRI rates of the other compact populations, in contrast, decline with time: they start at a high value given by the isotropic initial conditions and drop by about an order of magnitude within $1$--$2\,\mathrm{Gyr}$ as the nucleus relaxes.

Over $10\,\mathrm{Gyr}$ the MBH swallows a total mass of $1.1\times10^6\,M_\odot$ (Table~\ref{tab:rates}), $28\%$ of its mass, compared to $19\%$ in the two-population model.
We account for half of the mass of each disrupted star, and the whole mass of the other captures.
The MS-TDE stars contribute $4.5\times10^5\,M_\odot$, of which $3.3\times10^5\,M_\odot$ as plunged stars; the BHs contribute $4.2\times10^5\,M_\odot$, almost all in direct plunges; the other populations $2.3\times10^5\,M_\odot$.
The growth of the MBH is therefore significant, while our runs keep $M_\bullet$ fixed;
following it would require updating the potential, the loss cones and the GW rates, which we leave to future work.

\paragraph{Energy of the captures.}

\begin{figure*}
    \centering
    \includegraphics[width=\linewidth]{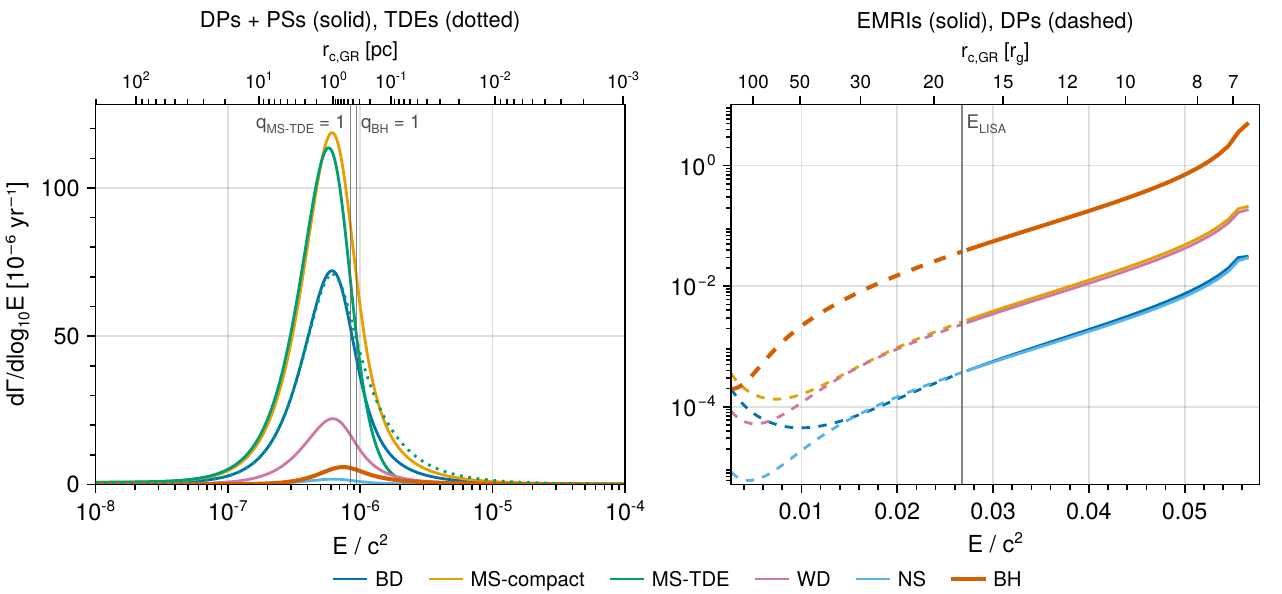}
      \caption{Captures per decade of energy, $\dd\Gamma/\dd\log_{10}E$, for each object family of the six-population model, averaged over the evolution, as a function of the energy of the captured orbit (in units of $c^2$).
  Colours as in Fig.~\ref{fig:6pop_rates}.
  Upper axes: the radius of the circular orbit of the same energy, $r_{c,\GR}$ (Sec.~\ref{sec:geodesic}). Since
  TDEs/DPs/PSs and EMRIs form at distinct energy scales,
  we show separately $E<10^{-4} c^2$ (left) and $E>E_\mathrm{L}\equiv E(a_\mathrm{LISA})$ (right).
  Left: direct plunges and plunged stars (solid) and TDEs (dotted).
  The grey vertical lines mark the energies where $q = 1$ for the BHs (the same for all the compact populations) and for the MS-TDE stars, averaged over the evolution.
  At lower energies the loss cone is full ($q > 1$), at higher energies it is empty.
  Right: EMRIs (solid) and, at lower energies, direct plunges (dashed), on a linear energy axis and a logarithmic rate axis, from the energy of $10\,a_\mathrm{LISA}$ to the ISCO; the grey line marks the energy of $a_\mathrm{LISA}$, which separates EMRIs from direct plunges.
  The fractions of the captures in the two regimes are listed in Table~\ref{tab:rates}.}
    \label{fig:capture_energy}
\end{figure*}

\begin{table*}[!t]
    \centering
    \caption{Capture rates, mass swallowed by the MBH and loss-cone regime}
    \label{tab:rates}
    \renewcommand{\arraystretch}{1.25}
    \begin{tabular}{lccccccc}
\hline
 & \multicolumn{3}{c}{mean rate} & & \multicolumn{3}{c}{from the full loss cone [\%]} \\
\cline{2-4}\cline{6-8}
 & TDE & DP / PS & EMRI & $M_\mathrm{sw}$ & TDE & DP / PS & all \\
 & [$10^{-6}\,\mathrm{yr}^{-1}$] & [$10^{-6}\,\mathrm{yr}^{-1}$] & [$10^{-9}\,\mathrm{yr}^{-1}$] & [$10^3\,M_\odot$] & & & \\
\hline
BD & -- & $41.8$ ($25.6$) & $1.47$ ($0.27$) & $15.5$ & -- & $80$ ($88$) & $80$ ($88$) \\
MS-compact & -- & $68.8$ ($42.6$) & $9.65$ ($2.19$) & $109$ & -- & $80$ ($87$) & $80$ ($87$) \\
MS-TDE & $47.1$ ($28.6$) & $59.8$ ($40.6$) & -- & $453$ & $66$ ($77$) & $86$ ($91$) & $77$ ($85$) \\
WD & -- & $12.8$ ($8.35$) & $8.53$ ($2.54$) & $94.9$ & -- & $79$ ($86$) & $79$ ($86$) \\
NS & -- & $1.01$ ($0.70$) & $1.36$ ($0.48$) & $14.0$ & -- & $78$ ($85$) & $78$ ($85$) \\
BH & -- & $3.45$ ($3.34$) & $174$ ($126$) & $420$ & -- & $60$ ($66$) & $57$ ($63$) \\
sum & $47.1$ ($28.6$) & $188$ ($121$) & $195$ ($131$) & $1107$ & & & \\
\hline
2 pop., stars & $69.3$ ($48.9$) & $33.2$ ($25.3$) & -- & $678$ & $61$ ($68$) & $83$ ($86$) & $68$ ($74$) \\
2 pop., BHs & -- & $0.54$ ($0.59$) & $93.3$ ($80.1$) & $63.1$ & -- & $45$ ($47$) & $38$ ($41$) \\
\hline
\end{tabular}

    \par\smallskip
    {\footnotesize\raggedright \textit{Notes.}
    Mean rates over $10\,\mathrm{Gyr}$, with the mean over the last $\mathrm{Gyr}$ in brackets.
    TDE: tidal disruptions.
    DP / PS: direct plunges of compact objects or, for the MS-TDE stars and the stars of the two-population model, plunged stars, swallowed entirely without emitting light.
    EMRI: the objects that cross $a_\mathrm{LISA}$ and reach the separatrix.
    $M_\mathrm{sw}$: mass swallowed by the MBH in $10\,\mathrm{Gyr}$, counting half of the mass of each disrupted star and the whole mass of DPs, PSs and EMRIs.
    Last three columns: percentage of the captures from the energies where the loss cone is full, $q \ge 1$ (Fig.~\ref{fig:capture_energy}), averaged over the run, with the average over its last $\mathrm{Gyr}$ in brackets;
    the rest come from the empty loss cone;
    all: TDEs, DPs, PSs and EMRIs.
    All the EMRIs come from the empty loss cone.
    Bottom rows: the two-population model of Sec.~\ref{sec:b22}.
    Only the EMRI rates of the BHs have a clear peak, of $2.9\times10^{-7}\,\mathrm{yr}^{-1}$ at $t \simeq 1\,\mathrm{Gyr}$ in the six-population model and $1.3\times10^{-7}\,\mathrm{yr}^{-1}$ at $t \simeq 2\,\mathrm{Gyr}$ in the two-population model;
    the other rates decline after the initial transient.
    \par}
\end{table*}

Fig.~\ref{fig:capture_energy} shows the energies at which the objects are captured, through the sink or through the GW flux at the separatrix (Eq.~\ref{eq:dGdE_emri}).
The direct plunges, plunged stars and TDEs come from a narrow range of energies, about one decade wide, around the energy where the filling factor $q = 1$ (Eq.~\ref{eq:q}).
This is the classical result for the loss cone \citep{merrittDynamicsEvolutionGalactic2013}: at lower energies there is only a limited number of objects, and at higher energies their flux is limited by diffusion.
The energy where $q = 1$ is the same for all the compact populations, $E = 9.4\times10^{-7}\,c^2$, because they share the loss cone and the diffusion coefficients.
It is slightly lower, $E = 8.5\times10^{-7}\,c^2$, for the MS-TDE stars, whose tidal loss cone is larger.
These energies change by less than $10\%$ over the evolution.
The EMRIs, instead, come from energies about four decades higher, between those of $a_\mathrm{LISA}$ and of the ISCO, and mostly close to the ISCO,
where GW emission drives the objects through the separatrix; the two groups are separated by a wide gap with almost no captures.

Table~\ref{tab:rates} lists the fraction of the captures from the full loss cone.
These are the captures from the energies with $q \ge 1$, evaluated at each time.
About $80\%$ of the direct plunges of the light compact populations come from the full loss cone, and $86\%$ of the plunged stars.
A smaller fraction of the TDEs, $66\%$, comes from the full loss cone, as their distribution extends to higher energies than that of the plunged stars (Fig.~\ref{fig:capture_energy}), so that $q$ is smaller and stars are disrupted rather than swallowed.
Because the BHs are segregated towards the MBH, $40\%$ of their direct plunges come from the empty loss cone, as do all the EMRIs.
In the last $\mathrm{Gyr}$ the fraction from the full loss cone grows for all the populations, by $5$--$11$ percentage points.

The two-population model draws more of its captures from the empty loss cone (Table~\ref{tab:rates}).
There, the BHs are $1\%$ of the mass and segregate into a steep cusp \citep{Alexander2017}, with more of them at the high energies where the loss cone is empty; in the six-population model they are $8\%$ of the mass, and their
self-scattering limits their concentration (Fig.~\ref{fig:6pop_density}).
The stronger relaxation of the six-population model also keeps the loss cone full down to more bound orbits.
For the stars, the larger tidal radius of the two-population model has the same effect as the weaker relaxation, as it lowers $q$ at fixed energy.

\paragraph{Pericentre distribution of the TDEs.}
\begin{figure*}[!t]
  \centering
  \includegraphics[width=\linewidth]{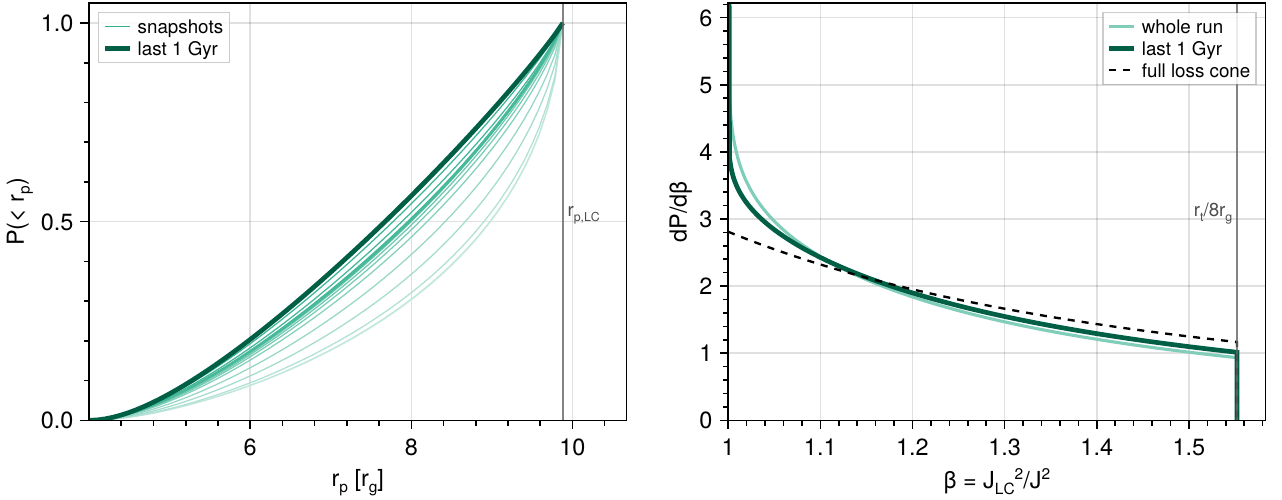}
  \caption{Pericentres of the tidal disruptions of the MS-TDE stars in the six-population model.
    Left: cumulative distribution of the geodesic pericentre $r_p$, from the separatrix to the edge of the loss cone, $r_{p,\LC}$ (grey line), at the times of the snapshots (thin lines, from light, early, to darker, late) and averaged over the last $\mathrm{Gyr}$ (thick dark line).
    Right: distribution of the penetration factor per unit $\beta$, $\beta = J^2_{\LC,\star}/J^2$, averaged over the last $\mathrm{Gyr}$ (thick dark line) and over the whole evolution (light line);
    the narrow peak at $\beta \to 1$, from the stars that diffuse into an empty loss cone, extends beyond the plotted range.
    The distribution of $\beta$ is cut at $\beta \simeq r_t/8\,r_g$ (grey line), set by the angular momentum of the parabolic separatrix;
    stars with lower angular momentum are swallowed whole.}
  \label{fig:pericentre_tde}
\end{figure*}
The distribution inside the tidal loss cone sets how deep the disrupted stars penetrate (see Appendix~\ref{app:geodesic}).
At each energy, the TDEs are distributed in $\R_\mathrm{sep} < \R < \R_{\LC,\star}$ as $\psi_\mathrm{TDE}(E, \R)$, the steady-state distribution inside the loss cone normalised over that range, Eq.~\eqref{eq:psiTDE}.
Each $\R$ is mapped to the pericentre $r_p$ of the Schwarzschild geodesic with $J^2 = \R\, J^2_{c,\GR}(E)$, so that
\begin{equation}\label{eq:TDE_rp} 
  \frac{\dd \Gamma_\mathrm{TDE}}{\dd r_p} = \int \dd E\, \frac{\dd \Gamma_\mathrm{TDE}}{\dd E}\,
  \psi_\mathrm{TDE}(E, \R) \left(\frac{\partial \R}{\partial r_p}\right)_{\!E} ,
\end{equation}
with $\R = \R(E, r_p)$.
We define the penetration factor through the angular momentum, $\beta = J^2_{\LC,\star}/J^2 = \R_{\LC,\star}/\R$, which on nearly parabolic orbits is the Newtonian ratio $r_t/r_-$.
Its distribution follows directly from $\psi_\mathrm{TDE}$, $\dd \Gamma_\mathrm{TDE}/\dd \beta = \int \dd E\, (\dd \Gamma_\mathrm{TDE}/\dd E)\, (\R^2/\R_{\LC,\star})\, \psi_\mathrm{TDE}(E, \R)$.

Fig.~\ref{fig:pericentre_tde} shows the pericentres of the TDEs and their penetration factor $\beta$.
For the Milky Way MBH all TDEs have $4\, r_g < r_p < r_{p,\LC} = 9.9\, r_g$, and thus are relativistic encounters, with $1 \le \beta \le J^2_{\LC,\star}/J^2_\mathrm{sep} \simeq r_t/8\, r_g = 1.55$.
The stars with larger $\beta$ cross the separatrix and are swallowed whole (Sec.~\ref{sec:losscone}).
The two distributions end differently at the separatrix:
the distribution of $\beta$ is cut sharply at its largest value, since $\psi_\mathrm{TDE}$ is finite there; the distribution of $r_p$, instead, vanishes at $r_\mathrm{sep}$ since near the separatrix the pericentre is close to the unstable circular orbit.\footnote{
This is a double root of the radial equation, so that $r_p - r_\mathrm{sep} \propto (\R - \R_\mathrm{sep})^{1/2}$; a distribution that is finite in $\R$ is therefore spread over a growing range of $r_p$, and its density in $r_p$ vanishes linearly at $r_\mathrm{sep}$.
In the Newtonian limit, instead, $r_p \propto \R$ on nearly parabolic orbits, and a full loss cone gives a distribution uniform in $r_p$ down to the edge.}

The shape of the distribution follows the regime of the loss cone:
in a full loss cone the orbits inside it are uniformly populated in $\R$;
in an empty loss cone, instead, the stars diffuse into it slowly and are disrupted at their first pericentre inside $r_{p,\LC}$, so that their pericentres pile up at $\beta \simeq 1$.
Over the last $\mathrm{Gyr}$ the distribution is close to that of a full loss cone, with an excess at $\beta \simeq 1$ from the TDEs formed in the empty loss cone (Table~\ref{tab:rates}).
In the early evolution, instead, the disruptions come mostly from the empty loss cone, and the pericentres concentrate at $r_{p,\LC}$ (Fig.~\ref{fig:pericentre_tde}, left).
The distribution of $\beta$ affects the properties of the flares, which depend on how deep the star penetrates \citep[e.g.][]{Stone2020}.
Our model counts only full disruptions, $\beta \ge 1$; a discussion of partial disruptions at larger pericentres can be found in Sec.~\ref{sec:caveats}.

\paragraph{Eccentricities at $a_\mathrm{LISA}$.}
\begin{figure*}
    \centering
    \includegraphics[width=\linewidth]{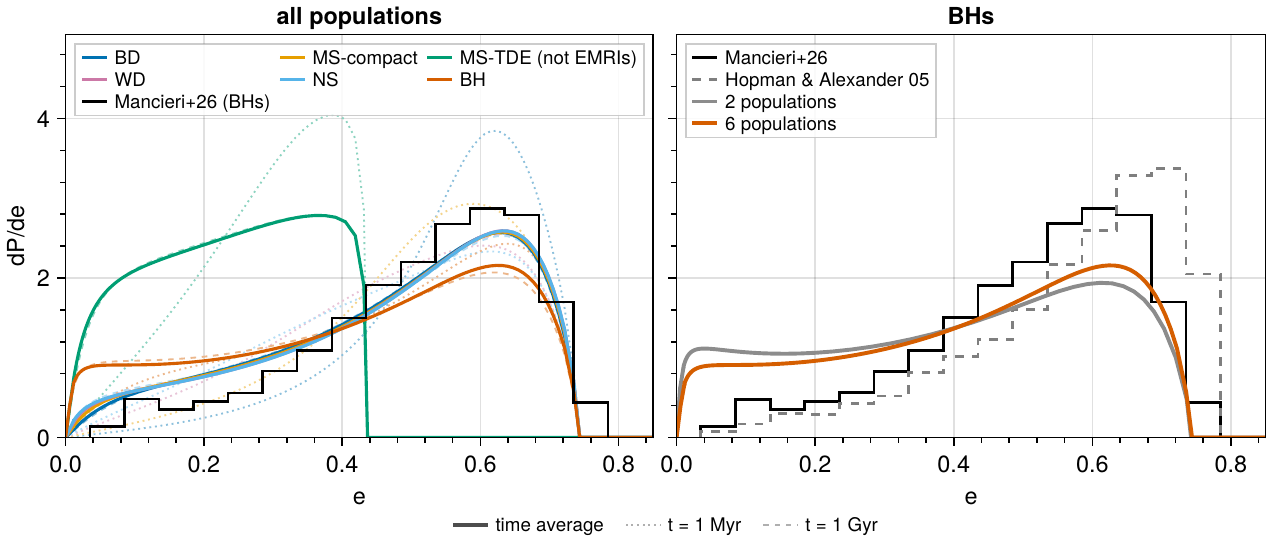}
    \caption{Distribution of the eccentricities at $a = a_\mathrm{LISA}$ of the objects driven into the band of LISA by GW emission,
    averaged over the evolution and weighted with the rate at which the objects cross $a_\mathrm{LISA}$.
    Left: all populations plotted together with the distribution of \citet{Mancieri2026} for BHs (black histogram).
    The compact populations form EMRIs.
    Their distributions are similar and end at the eccentricity of the separatrix at the energy of $a_\mathrm{LISA}$, $e = 0.74$.
    The curves of the BDs, MS-compact stars, WDs and NSs overlap.
    The MS-TDE stars are not EMRIs; their distribution is cut where the pericentre reaches $r_{p,\LC}$, $e = 0.44$, and they are disrupted before reaching the separatrix.
    Thick lines: the time averages over the whole evolution.
    Thin, lighter lines: the distributions at $t = 1\,\mathrm{Myr}$ (dotted), $1\,\mathrm{Gyr}$ (dashed).
    Right: the BH distribution (orange) is compared to \citet{Mancieri2026} at the same $a_\mathrm{LISA}$ ($M_\bullet = 4\times10^6\,M_\odot$, black histogram), to \citet{HopmanAlexander2005} ($M_\bullet = 3\times10^6\,M_\odot$, dashed grey histogram), and to the BHs of the two-population model of Sec.~\ref{sec:b22} (grey line).}
    \label{fig:6pop_ecc}
\end{figure*}
Fig.~\ref{fig:6pop_ecc} shows the distribution of the eccentricities with which the objects of each population enter the band of LISA, i.e.\ cross the energy $E_\mathrm{L}$ where $a_E = a_\mathrm{LISA}$, the boundary of our definition of EMRIs (Eq.~\ref{eq:aLISA}).
At each $\R$ the orbit with this energy has a geodesic eccentricity $e(\R)$ (Sec.~\ref{sec:geodesic}).\footnote{Its geodesic semi-major axis, Eq.~\eqref{eq:elements}, is not constant along $E_\mathrm{L}$: it decreases from $17.7\, r_g$ on circular orbits to $16.8\, r_g$ on the separatrix, $10\%$ below $a_\mathrm{LISA}$.}
The rate at which objects of species $i$ cross $E_\mathrm{L}$ per unit eccentricity is then
\begin{equation}\label{eq:ecc_aLISA}
    \frac{\dd \Gamma_i}{\dd e} = g\, f_i\, \dot E_\mathrm{GW} \left| \frac{\dd \R}{\dd e} \right| ,
\end{equation}
evaluated at $E = E_\mathrm{L}$.
We normalise $\dd\Gamma_i/\dd e$ to unit integral, $\dd P/\dd e$, and average it over the snapshots of the run, weighted with the total rate across $a_\mathrm{LISA}$ and the time between them.
For the compact populations these are the EMRIs, and all have similar distributions.
Orbits at $a_\mathrm{LISA}$ more eccentric than the separatrix, $e = 0.74$, plunge, so the distributions end there;
below this limit, GW emission brings the objects to $a_\mathrm{LISA}$ with a broad distribution that peaks at $e = 0.63$ and extends down to circular orbits.
The distributions of the BDs, MS-compact stars, WDs and NSs are indistinguishable, with a mean eccentricity $\langle e \rangle = 0.47$.
The BHs, instead, have a larger fraction of low-eccentricity EMRIs, and $\langle e\rangle = 0.43$.

The MS-TDE stars have a different distribution, because they are not EMRIs.
Their tidal radius, $12.4\, r_g$, is above $8\, r_g$, and GW emission therefore brings their pericentre to $r_{p,\LC}$ before the separatrix.
At $a_\mathrm{LISA}$ their distribution is cut where the pericentre reaches it, $e = 0.44$, as more eccentric orbits are disrupted before entering the band.
Only stars already circularised by GW emission reach it, and are later disrupted along the inspiral.
Because during the inspiral the pericentre shrinks slowly, these stars approach the edge of their loss cone gradually, over many pericentre passages.
Therefore, rather than the full disruption at $r_p = r_{p,\LC}$ assumed here, they are likely to undergo repeated partial disruptions, losing mass at each passage \citep{Broggi2024}.

The distributions also change with time: they are steeper and more eccentric during the first $\sim 0.1\,\mathrm{Gyr}$, when the EMRIs come from the initial conditions near the loss cone, and settle to the average afterwards\footnote{We ran two resolutions, $N_\R \times N_s = 200 \times 400$ and $400 \times 800$: they give the same eccentricities at $a_\mathrm{LISA}$ within $0.01$, while at plunge the coarser grid gives mean eccentricities larger by $0.02$.}.

The BH distributions are broader than those of the lighter populations (left panel of Fig.~\ref{fig:6pop_ecc}).
They have a larger tail of low-eccentricity EMRIs, slightly larger still in the two-population model. 
The difference arises from the channels that feed the inspirals.
Close to the loss cone, relaxation changes $\R$ by an amount of order $\R_\LC \ll 1$ much faster than it changes the energy; objects therefore reach the loss cone by diffusion in angular momentum at nearly constant energy.
They enter the inspiral on nearly radial orbits, with a pericentre close to the capture radius.
Along a Peters track, the eccentricity at $a_\mathrm{LISA}$ is set by the pericentre at which the inspiral starts, since GW emission conserves $a/h(e)$, and for $e \to 1$ this is proportional to $r_p$.
These orbits, therefore, reach $a_\mathrm{LISA}$ with the high eccentricities where all the distributions of Fig.~\ref{fig:6pop_ecc} peak.
In this regime the evolution is set by the diffusion coefficient $\mathcal{D}_{\R\R}$, which does not depend on the mass of the object:
the EMRIs of all populations then have the same distribution.

Our flux through $a_\mathrm{LISA}$, however, also includes the objects that enter the GW-dominated region away from the loss cone.
Close to the MBH, GW emission dominates relaxation already for orbits with pericentres well above the capture radius.
As a result, they reach $a_\mathrm{LISA}$ on less eccentric orbits, and form the low-eccentricity tail, whose relevance depends on how many objects stay close to the MBH.
While the BHs segregate towards the MBH and keep this region populated, the light populations are displaced from it (Fig.~\ref{fig:6pop_density}), and form their EMRIs mostly at the edge of the loss cone.

The time evolution supports this picture.
In the first snapshots all populations have the same, highly eccentric distribution, fed by the initial conditions near the loss cone.
As the initial cusp relaxes, all populations develop a mild, low-eccentricity tail.
The populations then separate while the BHs segregate: light populations are displaced from the centre and lose part of the tail.
The tail of the BHs, instead, grows, most rapidly around the peak of their EMRI rate (Fig.~\ref{fig:6pop_rates}), and then remains until the end of the evolution.

\begin{figure}
    \centering
    \includegraphics[width=\linewidth]{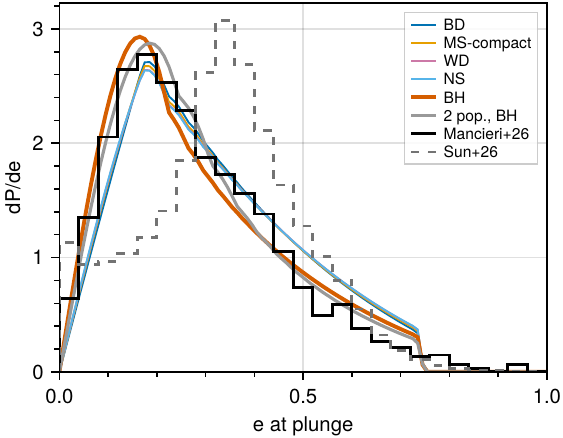}
    \caption{
    Distribution of the eccentricities of the EMRIs at plunge, i.e.\ on the separatrix, averaged over the evolution, for the compact populations of the six-population model (colours as in Fig.~\ref{fig:6pop_ecc}; the curves of the BDs, MS-compact stars, WDs and NSs overlap).
    The distributions vanish for $e \gtrsim 0.74$ in agreement with our definition of EMRIs.
    Grey solid: the BHs of the two-population model of Sec.~\ref{sec:b22}.
    Black: the Monte Carlo simulations of \citet{Mancieri2026}; grey dashed: the Fokker--Planck model of \citet{Sun2026}, both for $M_\bullet = 4\times10^6\,M_\odot$.}
    \label{fig:ecc_plunge}
\end{figure}
\paragraph{Eccentricities at plunge.}
Every capture of a compact object occurs at the separatrix of its energy, either through the GW flux or through the sink, when relaxation gives the last push across it (Appendix~\ref{app:laststep}).
Its eccentricity at plunge is therefore the eccentricity of the separatrix at that energy, $e_\mathrm{sep}(E)$ (Appendix~\ref{app:geodesic}).
The EMRI capture rate per unit energy is then the sum of the GW flux of Eq.~\eqref{eq:FGWexplicit} and of the sink flux of Eq.~\eqref{eq:FLC}, at the energies inside $a_\mathrm{LISA}$ (Eq.~\ref{eq:aLISA}),\footnote{Our definition truncates the highly eccentric tail of sources, which is naturally expected as eccentric EMRIs can emit within the LISA band even if they plunge before reaching $P_\mathrm{LISA}$. We analyse highly eccentric sources in \citet{Arda2026}.}
\begin{equation}\label{eq:dGdE_emri}
\begin{split}
    \frac{\dd \Gamma_{\mathrm{EMRI},i}}{\dd E} = & \left[ \frac{\dd \Gamma_{\mathrm{GW},i}}{\dd E}
    + \mathcal{F}^\LC_i(E)\right] \times \Theta\big(E-E_\mathrm{L}\big) .
\end{split}
\end{equation}
With $E_\mathrm{gd}^2 = 8c^4/(9 - e^2)$ along the separatrix (Appendix~\ref{app:geodesic}) and Eq.~\eqref{eq:Egd}, the rate per unit eccentricity at plunge is
\begin{equation}
    \frac{\dd \Gamma_{\mathrm{EMRI},i}}{\dd e} = \frac{\dd \Gamma_{\mathrm{EMRI},i}}{\dd E}
    \left|\frac{\dd E}{\dd e_\mathrm{sep}}\right| , \label{eq:ecc_plunge}
\end{equation}
with
\begin{equation}
    \left|\frac{\dd E}{\dd e_\mathrm{sep}}\right| = \frac{2\sqrt{2}\, c^2\, e}{(9 - e^2)^{3/2}} , \label{eq:dEde}
\end{equation}
evaluated at $E(e_\mathrm{sep} = e)$.
We integrate it over time and normalise it to unit integral, $\dd P / \dd e$.
In other words, we weight each snapshot with its EMRI rate and duration\footnote{Near the ISCO $e_\mathrm{sep}$ changes rapidly with energy, and the largest energy in our grid spans $e_\mathrm{sep} = 0$--$0.14$.
But the capture rate per unit energy varies smoothly across the columns, and we extrapolate it to the ISCO, where the separatrix ends.
We then map it to eccentricity through the exact $e_\mathrm{sep}(E)$.
Since $|\dd E/\dd e_\mathrm{sep}| \propto e$ in Eq.~\eqref{eq:dEde}, the resulting distribution rises linearly from $e = 0$.}
Fig.~\ref{fig:ecc_plunge} shows the resulting distribution, and Table~\ref{tab:ecc} summarises its properties.
Averaged over the evolution, the BH EMRIs of the six-population model have a mean eccentricity of $0.28$ at plunge, and their distribution peaks at $e = 0.16$.
The BHs of the two-population model have almost the same distribution, with a mean of $0.28$ and a peak at $e = 0.18$.
The other compact populations plunge slightly more eccentric, with a mean of $0.31$.

\begin{table*}
    \centering
    \caption{Eccentricities of the EMRIs at $a_\mathrm{LISA}$ and at plunge}
    \label{tab:ecc}
    \renewcommand{\arraystretch}{1.25}
    \begin{tabular}{lcccccccc}
\hline
 & \multicolumn{3}{c}{at $a_\mathrm{LISA}$} & & \multicolumn{4}{c}{at plunge} \\
\cline{2-4}\cline{6-9}
 & $\langle e \rangle$ & median & $P(e < 0.3)$ & & $\langle e \rangle$ & median & $P(e < 0.1)$ & $P(e < 0.3)$ \\
\hline
\citet{Mancieri2026}, BHs & 0.51 & 0.54 & 0.10 & & 0.28 & 0.25 & 0.12 & 0.61 \\
\citet{HopmanAlexander2005} & 0.57 & 0.61 & 0.06 & & -- & -- & -- & -- \\
\citet{Sun2026}, BHs & -- & -- & -- & & 0.33 & 0.34 & 0.10 & 0.39 \\
2 pop., BHs & 0.41 & 0.44 & 0.30 & & 0.28 & 0.25 & 0.11 & 0.62 \\
\hline
6 pop., BDs & 0.47 & 0.51 & 0.18 & & 0.31 & 0.28 & 0.08 & 0.54 \\
6 pop., MS-compact stars & 0.47 & 0.51 & 0.18 & & 0.31 & 0.28 & 0.08 & 0.54 \\
6 pop., MS-TDE stars (not EMRIs) & 0.24 & 0.25 & 0.60 & & -- & -- & -- & -- \\
6 pop., WDs & 0.47 & 0.51 & 0.18 & & 0.31 & 0.28 & 0.09 & 0.54 \\
6 pop., NSs & 0.47 & 0.51 & 0.18 & & 0.31 & 0.28 & 0.09 & 0.54 \\
6 pop., BHs & 0.43 & 0.47 & 0.26 & & 0.28 & 0.24 & 0.13 & 0.61 \\
\hline
\end{tabular}

    \par\smallskip
    {\footnotesize\raggedright \textit{Notes.}
    Mean, median and fraction with $e < 0.3$ of the distributions at $a_\mathrm{LISA}$ (Fig.~\ref{fig:6pop_ecc}) and at plunge (Fig.~\ref{fig:ecc_plunge}), and, at plunge, also the fraction with $e < 0.1$.
    At $a_\mathrm{LISA}$ the distributions are on bins of $0.05$ in $e$, ours with an additional bin from $e = 0$ to $0.035$, and our values are time averages weighted by the rate across $a_\mathrm{LISA}$.
    At plunge the references are digitised on bins of $0.04$ in $e$, and our values are time averages weighted by the EMRI rate (Eq.~\ref{eq:ecc_plunge}).
    All the references are for $M_\bullet = 4\times10^6\,M_\odot$, except \citet{HopmanAlexander2005} ($3\times10^6\,M_\odot$).
    2 pop.\ and 6 pop.: the two- and six-population models.
    The MS-TDE stars that cross $a_\mathrm{LISA}$ are not EMRIs, as they are disrupted before reaching the separatrix.\par}
\end{table*}

\section{Discussion}
\label{sec:concl}
Our model follows relaxation, the loss cones and GW emission in a single Fokker--Planck equation, and applies it to an evolving, mass-segregated nucleus.
Its results therefore differ from those of other approaches in two ways: in the definition of the captures, since EMRIs follow from the GW flux rather than from a critical energy or timescale, and in the evolution of the nucleus, since the rates are not those of a steady state.
In this section we first compare our rates and eccentricities with analytic estimates and with other models of the Milky Way nucleus (Sec.~\ref{sec:comparison}), and then discuss the approximations of the model and the processes it does not include (Sec.~\ref{sec:caveats}).

\subsection{Comparison with other works}
\label{sec:comparison}

Our results can be compared with analytic estimates and with several models of the Milky Way nucleus, which use different methods and definitions of EMRIs.
Table~\ref{tab:analytic} summarises the comparison with the analytic rates.

\begin{table}[b]
    \centering
    \caption{Analytic and numerical rates}
    \label{tab:analytic}
    \renewcommand{\arraystretch}{1.25}
    \setlength{\tabcolsep}{3.5pt}
    \begin{tabular}{lccc}
        \hline
         & analytic & 2 pop. & 6 pop. \\
        \hline
        TDEs + PSs [$10^{-5}\,\mathrm{yr}^{-1}$], Eq.~\eqref{eq:pfister} & $9.4$ & $10.3$ & $10.7$ \\
        TDEs [$10^{-5}\,\mathrm{yr}^{-1}$], Eq.~\eqref{eq:chang} & $2.3$ & $6.9$ & $4.7$ \\
        BH EMRIs [$\mathrm{Gyr}^{-1}$], Eq.~\eqref{eq:romemri} & $260$ & $93$ & $174$ \\
        BH plunges [$\mathrm{Gyr}^{-1}$], Eq.~\eqref{eq:romplunge} & $840$ / $1700$ & $540$ & $3500$ \\
        plunges per EMRI, Eq.~\eqref{eq:romratio} & $3.2$ / $6.6$ & $5.8$ & $20$ \\
        \hline
    \end{tabular}
    \par\smallskip
    {\footnotesize\raggedright \textit{Notes.} Analytic rates for $M_\bullet = 4\times10^6\,M_\odot$;
    for plunges, we adopt $f_\bullet = 10^{-3}$ / $2.5\times10^{-3}$, the BH number fractions of the two- and six-population models (see main text for more details).
    Our rates are the means over $10\,\mathrm{Gyr}$ (Table~\ref{tab:rates}).
    For the six-population model, the TDEs and PSs are those of the MS-TDE stars.\par}
\end{table}

\paragraph{TDEs.} \citet{Pfister2020} compute, with the Fokker--Planck code of \citet{Vasiliev2017}, the steady-state flux into the loss cone of single-mass stars ($m_\star = M_\odot$, $R_\star = R_\odot$) for deprojected S\'ersic profiles.
They count every loss-cone star as a TDE.
They fit the resulting rate with the density $\rho_\mathrm{inf}$ at the radius $r_\mathrm{inf}$ that encloses a stellar mass equal to $M_\bullet$,
\begin{equation}\label{eq:pfister}
    \Gamma_\mathrm{TDE} = 10^{-7.4\pm0.2}\, \mathrm{yr}^{-1}
    \left(\frac{\rho_\mathrm{inf}}{M_\odot\,\mathrm{pc}^{-3}}\right)^{0.65\pm0.07} ,
\end{equation}
with a scatter of $0.6\,\mathrm{dex}$ (their Eq.~8).
Our initial Dehnen profile has $r_\mathrm{inf} = 1.4\,\mathrm{pc}$ and $\rho_\mathrm{inf} = 1.5\times10^5\,M_\odot\, \mathrm{pc}^{-3}$, and Eq.~\eqref{eq:pfister} gives $9.4\times10^{-5}\,\mathrm{yr}^{-1}$ (their own model of the Milky Way nuclear cluster gives $9.1\times10^{-5}\,\mathrm{yr}^{-1}$). This accounts for both TDEs and PSs and agrees within $15\%$ with our two- and six-population models.
\citet{Chang2025} extend the calculation to a Kroupa mass function and to the distribution of penetration factors, and fit the mean rate of their galaxy sample as a function of the MBH mass.
For $M_\bullet > 10^6\,M_\odot$,
\begin{equation}\label{eq:chang}
    \Gamma_\mathrm{TDE} = 1.2\times10^{-4}\,\mathrm{yr}^{-1}
    \left(\frac{M_\bullet}{10^6\,M_\odot}\right)^{-1.2}
\end{equation}
(their Eq.~18), i.e.\ $2.3\times10^{-5}\,\mathrm{yr}^{-1}$ for Sgr~A$^*$.
This is a galactic population average: for the Milky Way profile of \citet{Pfister2020} they find instead $1.9\times10^{-4}\,\mathrm{yr}^{-1}$. The TDE rates of our models lie between the two.
However, both studies assume a steady state and no mass segregation, so that their rates correspond to our early evolution more than to its end, when the TDE rate has dropped by $30$--$40\%$ (Table~\ref{tab:rates}).
The same applies to the regime of the loss cone:
the fraction of our TDEs from the full loss cone, $66\%$ (Sec.~\ref{sec:6pop}), is close to the pinhole fraction estimated for nucleated galaxies with $M_\bullet \sim 10^{6.5}\,M_\odot$ in the steady-state models of \citet{Hannah2025}, $f_\mathrm{pinhole} \approx 0.5$--$0.75$, but it grows to $77\%$ in the last $\mathrm{Gyr}$ as mass segregation proceeds.

\paragraph{EMRIs and plunges.} \citet{Rom2024} compute the steady-state rates of a two-mass cluster, with stars of $1\,M_\odot$ and BHs of $10\,M_\odot$ (their Eqs.~20, 21 and 23):
\begin{align}
    \Gamma_\mathrm{EMRI} &\approx 260\,\mathrm{Gyr}^{-1}
    \left(\frac{M_\bullet}{4\times10^6\,M_\odot}\right)^{-1/4} , \label{eq:romemri}\\
    \Gamma_\mathrm{plunge} &\approx 2.1\times10^5\,\mathrm{Gyr}^{-1}\, f_\bullet^{4/5}
    \left(\frac{M_\bullet}{4\times10^6\,M_\odot}\right)^{-1/4} , \label{eq:romplunge}\\
    \frac{\Gamma_\mathrm{EMRI}}{\Gamma_\mathrm{plunge}} &\approx 0.05
    \left(\frac{10^{-2}}{f_\bullet}\right)^{4/5} \, ,\label{eq:romratio}
\end{align}
where $f_\bullet$ is the ratio of the number of BHs in the region where they dominate the relaxation over the number of stars within $r_h$.
Because of our initial conditions, we use instead the global number fractions of our two-population and six-population models, $10^{-3}$ and $2.5\times10^{-3}$ respectively.
Our mean BH EMRI rates are lower than Eq.~\eqref{eq:romemri} by factors of $2.8$ and $1.5$ (Table~\ref{tab:rates}).
As in their model, however, they depend weakly on the number of BHs at late times (Sec.~\ref{sec:6pop}).
For the plunges, Eq.~\eqref{eq:romplunge} gives $840$ and $1700\,\mathrm{Gyr}^{-1}$, and Eq.~\eqref{eq:romratio} gives $3.2$ and $6.6$ plunges per EMRI, respectively.\footnote{For $f_\bullet = 10^{-3}$, Table~2 of \citet{Rom2024} gives $600\,\mathrm{Gyr}^{-1}$ plunges.}
Thus, the two-population model agrees within a factor of two in the plunges and in the plunges per EMRI, and within a factor of $3$ in the EMRI rate, while the six-population model has twice the plunges of the analytic estimate.
In the steady state of \citet{Rom2024} the BHs are strongly segregated, with a steep profile, $n_\bullet \propto r^{-4}$, between the inner cusp and the influence radius, which limits the plunges from large radii.
Our nucleus, in contrast, is still evolving at $10\,\mathrm{Gyr}$, and the BH profile outside the inner cusp is much shallower (Fig.~\ref{fig:6pop_density}) with more BHs plunging from large semi-major axes.
Their BH slope, $\gamma = 1.75$, is compatible with ours, while they predict a steeper slope, $\gamma = 1.5$, for the light populations.

Among the numerical models, the number of EMRIs of our two-population model agrees within $2\%$ with that of \citet{broggiExtremeMassRatio2022}, and its peak rate is compatible with that computed by \citet{PanYang2021} for the same system.
Our BH EMRI rates are also consistent with the upper limit that \citet{CaputoDomcke2026} derive from the astrometry of S2, $2.4\times10^2\,\mathrm{Gyr}^{-1}$ for a Bahcall--Wolf cusp of $10\,M_\odot$ BHs: both lie below it, although the six-population rate exceeds it briefly around its peak at $t \simeq 1\,\mathrm{Gyr}$.

\citet{ZhangAmaroSeoane2026} followed the co-evolution of the nuclear cluster and of the MBH, with stellar evolution, using a Monte Carlo solution of the Fokker--Planck equation and an EMRI criterion based on the ratio of the GW and relaxation timescales.
The BH EMRI rate of our six-population model agrees with the rate of their fiducial models of the Milky Way, but those of the lighter populations are lower, by approximately a factor of $2$ for the MS-compact stars, $4$ for the BDs, $8$ for the WDs and $10$ for the NSs.
Their models differ from ours in two respects:
a growing, maximally spinning MBH, which raises the EMRI rates of compact objects by a factor of $3$--$4$ in their tests,
and the inclusion of stellar evolution.
Their simpler test models, with a fixed MBH, either non-spinning or maximally spinning, five populations and no stellar evolution, agree closely with our rates in the last $\mathrm{Gyr}$, e.g.\ $(2$--$8)\times10^{-10}\,\mathrm{yr}^{-1}$ for the BDs, against our $2.7\times10^{-10}\,\mathrm{yr}^{-1}$.

\citet{AmaroSeoane2019} estimated analytically a typical rate of $\sim 10^{-5}\,\mathrm{yr}^{-1}$ for the inspirals of BDs into Sgr~A$^*$ (X-MRIs), for a strongly segregated power-law cusp.
Our BD EMRI rate, $1.5\times10^{-9}\,\mathrm{yr}^{-1}$ on average, is four orders of magnitude lower, as is that of \citet{ZhangAmaroSeoane2026}.\footnote{Part of this discrepancy comes from the original derivation of \citet{AmaroSeoane2019}, which \citet{Arda2026} discuss in detail.}
In our model the BHs dominate the relaxation close to the MBH and displace the light populations from the centre, suppressing their EMRIs.

\paragraph{Eccentricities.} The eccentricities at $a_\mathrm{LISA}$ can be compared with two Monte Carlo studies (right panel of Fig.~\ref{fig:6pop_ecc} and Table~\ref{tab:ecc}): that of \citet{Mancieri2026}, at the same $a_\mathrm{LISA}$ and MBH mass, and that of \citet{HopmanAlexander2005}, for $M_\bullet = 3\times10^6\,M_\odot$.
All distributions have the same shape.
Ours peak at the same eccentricity as that of \citet{Mancieri2026}, while that of \citet{HopmanAlexander2005} peaks at a slightly higher eccentricity.
However, our BH distributions have a substantially larger tail of low-eccentricity EMRIs, while the BDs, WDs and NSs are closer to \citet{Mancieri2026}.
The difference comes from the initial conditions of the inspirals:
both Monte Carlo studies sample only those that start at large eccentricities.
\citet{Mancieri2026} follow single BHs from orbits at the edge of the loss cone, at initial semi-major axes $a_0$ down to $\sim 10^{-3}\, r_h$.
This is the range of the probability $S(a_0)$ that an object starting at $a_0$ completes an inspiral, computed by \citet{Mancieri2025}, which weights the loss-cone flux of a Fokker--Planck model without GW emission \citep{broggiExtremeMassRatio2022}.
\citet{HopmanAlexander2005}, instead, evolve the angular momentum at fixed energy, without energy diffusion or dynamical friction.
Their initial semi-major axes are weighted with a fixed power-law cusp, which does not follow the build-up of the segregated BHs close to the MBH.
Therefore, neither includes the inspirals that start in the GW-dominated region away from the loss cone, which form our low-eccentricity tail (Sec.~\ref{sec:6pop}).

At plunge, the Monte Carlo simulations of \citet{Mancieri2026} give a mean eccentricity of $0.28$ (Fig.~\ref{fig:ecc_plunge}), in close agreement with our BHs.
The Fokker--Planck model of \citet{Sun2026}, instead, finds a more eccentric distribution, with a mean of $0.33$, and \citet{Rom2024} predict a narrower distribution, peaking at $e = 0.08$ when the BHs dominate the relaxation. 

\subsection{Caveats}
\label{sec:caveats}

Our model rests on a set of approximations.
We collect them here, together with the range of validity of the orbit average and the processes that the model does not include.

\paragraph{Orbit average.} The orbit-averaged Fokker--Planck equation assumes that orbits change little within one radial period.
This assumption fails in two regions, both where orbits stop being bound by the MBH alone ($E_K \simeq 0$, Fig.~\ref{fig:zeta}).
The first is where $t^\R_\mathrm{rlx} < P$ (Sec.~\ref{sec:validity}).
There, relaxation randomises the angular momentum within one period, and the orbit average is expected to break \citep{vasilievLossConeProblem2013}.
In the six-population model (Fig.~\ref{fig:zeta}) this occurs only for nearly radial orbits just above the loss cone, at $1 - e \lesssim 5\times10^{-6}$ and $a \gtrsim 2\times10^6\, r_g = 0.4\,\mathrm{pc}$, which are in the full loss cone regime.
There, the distribution is nearly uniform in $\R$ and the capture rate is independent of the diffusion coefficients;
the orbit-averaged equation reproduces this limit, since Eq.~\eqref{eq:FLC} tends to it for $q \gg 1$ in any potential \citep{vasilievLossConeProblem2013}.
The rates are therefore robust, but the distribution of these orbits close to the loss cone is only approximate.
The second region is where $t_\mathrm{GW} < P$.
There, a single pericentre passage changes the semi-major axis by order of itself; GW emission acts as discrete kicks rather than as the continuous drift of our model and might form cliffhanger EMRIs \citep{QunbarStone2024, Mancieri2025,Alush2026}.
For the BHs of the Milky Way model this region is a thin layer just above the separatrix ($a \gtrsim 2\times10^6\, r_g$, $\R$ within $10\%$ of $\R_\mathrm{sep}$).
Since cliffhangers form for $M_\bullet \lesssim 3\times10^5\,M_\odot$ \citep{Mancieri2025}, we do not expect them to contribute significantly in the Milky Way nucleus, but treatment beyond the orbit average is needed for smaller MBHs.

\paragraph{Strong scatterings.} Our diffusion coefficients describe the cumulative effect of many weak encounters.
However, rare strong encounters can change the energy or the angular momentum of an object by order of itself in a single kick, or eject it from the nucleus.
Ejections by the stellar BHs preferentially remove the objects on the most radial orbits, at semi-major axes comparable to the influence radius, and thus deplete the orbits close to the loss cone:
they reduce the TDE rates by $\lesssim 50\%$ for a BH cusp with $\gamma_\bullet = 2$, and by an order of magnitude for steeper cusps \citep{Teboul2024}.
In a strongly segregated BH cusp they reduce the EMRI rates by a factor of $2$--$3$ for $\gamma_\bullet \lesssim 2$, and by more than an order of magnitude only for steeper cusps around MBHs lighter than $\sim 10^6\,M_\odot$ \citep{KaurPerets2024}.
They can also interrupt inspirals that have already started, which in our model feed the low-eccentricity EMRIs \citep{DistlerStone2026}.
We also neglect binaries: in the inner nucleus most stellar binaries are soft and are ionised by encounters \citep{AlexanderPfuhl2014}, while the tidal break-up of binaries by the MBH is an additional EMRI channel (see \textit{Populations and channels} below).

\paragraph{Loss cone.} We evolve each species outside its loss cone, and remove the objects at its edge with the steady-state sink of \citet{broggiBreakingBoundaries2025}.
The steady state is assumed only for the loss-cone orbits, which are emptied within one orbital period.
This is a weaker assumption than imposing the shape of the distribution near the edge, as done in the classical boundary condition.
It could still fail during fast transients, e.g.\ in the first $\sim 0.1\,\mathrm{Gyr}$, while the initial conditions relax at the edge of the loss cone (Fig.~\ref{fig:b22_rates}).
Moreover, we assume that a star is fully disrupted as soon as its geodesic pericentre falls below $r_{p,\LC}$.
However, stars with somewhat larger pericentres are partially disrupted, and partial disruptions can outnumber full ones by a factor of a few to a few tens \citep{Bortolas2023};
moreover, in the empty loss cone a star is more likely to be destroyed by a sequence of weak partial disruptions than by a single full one \citep{Broggi2024}.
Both effects would lower the rate of full disruptions with respect to our estimates.
The capture criterion itself differs between compact objects and stars.
For compact objects, the separatrix of the geodesic sets the capture and
avoids the ambiguity of Newtonian and post-Newtonian treatments, where the pericentre of capture can be chosen in several ways \citep{HopmanAlexander2005, ServinKesden2017, Mancieri2025, Alush2026}.
For stars, in contrast, our criterion is the geodesic pericentre $r_{p,\LC}$ of Eq.~\eqref{eq:rpLC}, which reproduces the Newtonian criterion on nearly parabolic orbits, $J^2 = 2\, G M_\bullet\, r_t$.
It is consistent with the treatment of the compact objects, since $r_{p,\LC}$ equals the pericentre of the parabolic separatrix for $r_t = 8\, r_g$, but it is not unique.
Other choices are possible, e.g.\ criteria based on the relativistic tidal field in the frame of the star \citep{Kesden2012, ServinKesden2017, Mummery2024}; see also \citet{Stone2020}.
To test the sensitivity to this choice, we evolved the six-population model with the loss cone of the MS-TDE stars set by a geodesic pericentre equal to $r_t$, leaving the other populations compact.
On average, over $10\,\mathrm{Gyr}$, the TDE rate is $34\%$ higher and the rate of plunged stars $14\%$ lower, since the loss cone is wider.
The total rate of stellar captures changes by $7\%$, and the rates of the compact populations by less than $1\%$.

\paragraph{Relativistic dynamics.} The diffusion coefficients and the density of states are averages over Newtonian orbits in the full potential.
The geodesic enters only through the loss cones, the circular orbits and the GW rates (Sec.~\ref{sec:geodesic}).
We do not average the coefficients over geodesics, for three reasons.
First, geodesics and Keplerian orbits differ by more than $1\%$ only within $\sim 200\, r_g$ (Appendix~\ref{app:geodesic}), where GW emission is faster than relaxation by orders of magnitude.
Second, the geodesic accounts only for the MBH, while near and beyond $r_h$, where the orbits that set the relaxation lie, the stellar potential dominates.
Third, the density of states and the coefficients must be computed over the same orbit for the equation to conserve the number of objects and to have the correct equilibrium.
Moreover, the coefficients describe non-resonant two-body relaxation only.
Resonant relaxation and relativistic precession, which become important close to the MBH \citep{BarOrAlexander2016, Alexander2017}, are not included.
We also neglect the spin of the MBH, which changes the separatrix and the outcome of the competition between GW emission and relaxation, depending on the inclination of the orbit \citep{Alush2026}.\footnote{In \citet{Arda2026} the populations of this work are analysed in the Kerr spacetime, to include the impact of the spin on the GW signals.}
Finally, the GW losses are those of \citet{Peters1964}, averaged over one orbit; they become inaccurate close to the separatrix.
This affects directly the last stages of the inspiral inside $a_\mathrm{LISA}$, and hence the eccentricities at plunge, but is unlikely to impact significantly the rates, which equal the flux through $a_\mathrm{LISA}$.
The eccentricity at plunge is also limited by the grid: it is resolved only down to the width of the last energy column near the ISCO ($e \lesssim 0.14$), and below it we rely on the extrapolation of the capture rate in energy to the ISCO (Sec.~\ref{sec:6pop}).

\paragraph{Geometry and evolution of the nucleus.} We assume a spherical nucleus, and compute the diffusion coefficients from an isotropic field population, while the evolved distributions are moderately anisotropic, with anisotropy $|1 - \sigma_t^2/(2\sigma_r^2)| \lesssim 0.3$ where the rates are set (Appendix~\ref{app:coeffs}).
In non-spherical nuclei, regular precession also changes the angular momentum \citep{vasilievLossConeProblem2013,Penoyre2025}.
In the full loss cone regime the capture rate is essentially that of the spherical problem, but in the empty loss cone regime, where EMRIs form, it can be enhanced \citep{vasilievLossConeProblem2013}.
Our potential is also fixed in time, and so is the MBH mass.
However, in the six-population model the MBH swallows $28\%$ of its mass in $10\,\mathrm{Gyr}$ (Sec.~\ref{sec:6pop}) and a growing MBH would shift the loss cones, the influence radius and the GW rates.
In contrast, the redistribution of the cluster results only in a minor change of the stellar potential: within the influence radius it is dominated by the MBH, while far outside it the profiles hardly change (Fig.~\ref{fig:6pop_density}).
Furthermore, we do not include stellar evolution, star formation, or the inflow of new stars and remnants: each population is fixed at the start of the integration, and the nuclear cluster only loses objects to the MBH.
Finally, the initial conditions are an isotropic Dehnen model with the same profile for all the populations, and are not in equilibrium with the loss cones. Therefore, they set the early transients of the rates and of the eccentricities.

\paragraph{Populations and channels.} In our tests the species model changes the EMRI rates of the compact populations by up to a factor of $2.5$ (Appendix~\ref{app:5pop}).
For TDEs the mass function matters even more: with a complete, evolving stellar mass function, the TDE rate of a Milky Way-like nucleus shows an early burst followed by a drop of at least an order of magnitude after mass segregation, much steeper than for single-mass stars \citep{Bortolas2022}.
We treat the BDs and the lightest main-sequence stars as compact objects, since their Newtonian tidal radii lie inside the Newtonian capture radius of the MBH; whether they are disrupted before they plunge would require a detailed stellar model and the relativistic tidal field.
Moreover, we follow only the EMRIs formed by two-body relaxation.
EMRIs can also form in the accretion discs of active MBHs \citep{levinStarburstsSupermassiveBlack2007, PanYang2021, 2023MNRAS.521.4522D}, or after the tidal break-up of binaries by the MBH, which leaves one of the companions on a tight orbit around it \citep{millerBinaryEncountersSupermassive2005, 2021MNRAS.501.5012R, Sersante2026};
their rates are still uncertain, but they could leave distinct signatures in the distribution of the eccentricities and of the inclinations with respect to the spin of the MBH \citep{Sun2026, Sersante2026, 2026arXiv261115736G}.

\section{Conclusions}
\label{sec:conclusions}
We have presented Caronte, a Fokker--Planck model of spherical nuclei that follows two-body relaxation, the loss cones and GW emission in the same equation, for several species at once.
From a single evolution it gives the time-dependent rates of TDEs, plunged stars, direct plunges and EMRIs around a Schwarzschild MBH, together with the energies from which they are captured, the pericentres of the disruptions, the eccentricities of the EMRIs in the band of LISA and at plunge, and the evolving density profile of each population.
This is possible because GW emission enters the equation as a drift, so that EMRIs are defined by their outcome rather than by a critical energy or timescale, while the loss cones are treated with the sink term of \citet{broggiBreakingBoundaries2025}, which also gives the distribution of the orbits inside them, and the orbits close to the MBH are matched to Schwarzschild geodesics.

Applied to the Milky Way, the model confirms the classical picture of relaxation-driven captures, recovering the number of EMRIs of \citet{broggiExtremeMassRatio2022} within $2\%$.
The stellar BHs segregate into a cusp with $\gamma \simeq 1.7$, close to the $7/4$ of a mass-segregated cluster \citep{bahcallStarDistributionBlack1976, BahcallWolf1977}, while the lighter populations they displace flatten to $\gamma \simeq 1.3$, shallower than the steady-state $\gamma = 1.5$ \citep{BahcallWolf1977, Rom2024}.
TDEs and plunges come from around the energy where the loss cone turns from empty to full, while EMRIs form deep in the empty loss cone, close to the ISCO.
When the BHs dominate the relaxation close to the MBH, their EMRI rate depends weakly on their number \citep{Rom2024}, and their eccentricities at plunge agree with those of the Monte Carlo simulations of \citet{Mancieri2026}.

Beyond these confirmations, our six-population model of the Milky Way gives the following results.
\begin{itemize}
    \item \textit{Rates.} After $10\,\mathrm{Gyr}$ the Milky Way MBH disrupts stars at $2.9\times10^{-5}\,\mathrm{yr}^{-1}$ ($4.7\times10^{-5}\,\mathrm{yr}^{-1}$ on average over the evolution) and captures BH EMRIs at $1.3\times10^{-7}\,\mathrm{yr}^{-1}$, after a peak of $2.9\times10^{-7}\,\mathrm{yr}^{-1}$ at $t \simeq 1\,\mathrm{Gyr}$.
    The BHs make $89\%$ of the EMRIs.
    The EMRIs of the light populations are strongly suppressed, since the BHs displace them from the centre: the BD rate, $1.5\times10^{-9}\,\mathrm{yr}^{-1}$, is four orders of magnitude below the analytic estimate of \citet{AmaroSeoane2019}, in agreement with the Monte Carlo models of \citet{ZhangAmaroSeoane2026}.
    Our rates therefore imply far fewer X-MRIs in the band of LISA from the Galactic Centre than predicted by \citet{AmaroSeoane2019, AmaroSeoaneLinTzanavaris2024, AmaroSeoaneZhao2025}.
      
    \item \textit{Dark captures.} More than half of the stars that enter the tidal loss cone, $56\%$, cross the separatrix and are swallowed whole without a flare. Rate estimates that count every loss-cone star as a TDE therefore overestimate the flares of a Milky Way-like nucleus by a factor of $\simeq 2$.
    Together with the direct plunges of the light populations, captures without electromagnetic emission are four times more frequent than TDEs.
    
    \item \textit{Depth of the disruptions.} For the Milky Way MBH all TDEs have geodesic pericentres $4\, r_g < r_p < r_{p,\LC} = 9.9\, r_g$, between the parabolic separatrix and the edge of the tidal loss cone, so that every TDE, even with $\beta = 1$, is a relativistic encounter.
      The separatrix caps the penetration factor at $\beta = J^2_{\LC,\star}/J^2_\mathrm{sep} \simeq r_t/8\, r_g = 1.55$, where the distribution of $\beta$ is cut sharply.
      The fraction of TDEs from the full loss cone grows during the evolution, from $66\%$ on average to $77\%$ in the last $\mathrm{Gyr}$, as mass segregation empties the inner, empty-loss-cone region of light stars.

      \item \textit{An evolving nucleus.} After $10\,\mathrm{Gyr}$ the nucleus is not in a steady state.
      Over the evolution, the MBH swallows a total of $28\%$ of its initial mass, and at the end of the simulation the BHs outside the inner cusp keep plunging from large semi-major axes:
      in the last $\mathrm{Gyr}$ there are $27$ direct plunges per BH EMRI, four times the steady-state prediction of \citet{Rom2024}.
      Since steady-state models calibrated on the observed profiles do not include the dark segregated BHs, their rates describe the early evolution of the nucleus rather than its present state.

    \item \textit{Eccentricities in the band of LISA.} The BH EMRIs enter the band of LISA with a mean eccentricity of $0.43$ and a tail of low eccentricities, $26\%$ at $e < 0.3$ against $10\%$ in the Monte Carlo simulations of \citet{Mancieri2026}.
    The tail comes from inspirals that start in the GW-dominated region close to the MBH, away from the loss cone, which the segregated BHs keep populated.
    The EMRIs of the lighter populations have nearly identical distributions among themselves, with a mean eccentricity of $0.47$ and a weaker tail, $18\%$ at $e < 0.3$, as the BHs displace them from this region.

    \item \textit{Observational constraints.} The evolved profiles are consistent with the Galactic Centre: the light populations end within a factor of $2$ of the density of the old stars observed by \citet{Schodel2018}, but the density inside $0.5$ pc is dominated by BHs. The mass enclosed in the orbit of S2, $\simeq 1350\,M_\odot$, is close to the $1\sigma$ upper limit of \citet{GRAVITY2024} on the extended mass, and its $\simeq 1200\,M_\odot$ in BHs lie below the limit of \citet{CaputoDomcke2026}.
\end{itemize}
The rates are converged to a few per cent in the numerical parameters (Appendix~\ref{app:convergence}), and a different population split of the cluster changes the EMRI rates by up to a factor of $\simeq 2.5$ (Appendix~\ref{app:5pop}).
  
Although we applied it to the Milky Way, the model applies to any spherical nucleus.
Future work will follow the growth of the MBH, include its spin, and extend the model to lighter MBHs, where cliffhangers require a treatment beyond the orbit average.
In a companion paper \citep{Arda2026} we use the populations of this work to assess the detectability with LISA of EMRIs, of their early, highly eccentric stages as GW bursts, and of direct plunges, from their signal-to-noise ratios.

\section*{Acknowledgments}
We thank M.~Volonteri for useful comments. LB thanks A.~Franchini, M.~Dotti and M.~Toscani for useful discussions, and K.~L.~Muñoz-Zavala and I.~Qunbar for tests and feedback on early versions of Caronte. LB and AS acknowledge the financial support provided under the European Union Advanced Grant “PINGU” (Grant Agreement: 101142079). DM acknowledges financial support from the Dutch Research Council (NWO) under the funding scheme ``National Roadmap for Large-Scale Research Infrastructure'' (project number 184.036.003). MB acknowledges support from the Italian Ministry for Universities and Research (MUR) program “Dipartimenti di Eccellenza 2023-2027”, within the framework of the activities of the Centro Bicocca di Cosmologia Quantitativa (BiCoQ). LA and SB acknowledge support from  Centre national d’études spatiales (CNES),
France (ROR: \href{https://ror.org/04h1h0y33}{https://ror.org/04h1h0y33}), within the
framework of the LISA space mission.

\paragraph{Software.}
This work made use of the Julia programming language \citep{Julia2017} and of the following packages:
\texttt{SuiteSparseGraphBLAS.jl} and the \texttt{SuiteSparse:GraphBLAS} library \citep{GraphBLAS2019, GraphBLAS_jl2021, GraphBLAS2023}, for the sparse linear algebra of the solver;
\texttt{Roots.jl} \citep{Roots_jl}, \texttt{Interpolations.jl} \citep{Interpolations_jl}, \texttt{FastGaussQuadrature.jl} \citep{FastGaussQuadrature_jl} and \texttt{DoubleExponentialFormulas.jl} \citep{DoubleExponentialFormulas_jl}, for root finding, interpolation and quadrature;
\texttt{SpecialFunctions.jl} \citep{SpecialFunctions_jl} and \texttt{HypergeometricFunctions.jl} \citep{HypergeometricFunctions_jl}, for the special functions;
\texttt{JLD2.jl} \citep{JLD2_jl} and \texttt{FileIO.jl} \citep{FileIO_jl}, for data storage;
and \texttt{Makie.jl} \citep{Makie2021}, for the figures. Fig.~\ref{fig:zeta} uses the colour map \texttt{hell} of \textsc{Agama} \citep{Vasiliev2019}.

\paragraph{Use of generative AI.}
We used Claude (Anthropic; model Claude Opus 5.5, through the Claude Code tool) as an assistant during this work.
It helped to write and debug analysis and plotting scripts, to edit the text for clarity, to check the internal consistency of the numbers quoted in the paper, and to search the literature.
All the scientific choices, the model and the solver are the authors' own.
The scripts written with its help were reviewed and run by the authors.
Their results were validated against independent checks: the analytic limits of Sec.~\ref{sec:model}, the comparison with \citet{broggiExtremeMassRatio2022} (Sec.~\ref{sec:b22}), the analytic rates of Sec.~\ref{sec:comparison}, and the convergence tests of Appendix~\ref{app:convergence}.

\bibliographystyle{apsrev4-1}

\bibliography{bibliography}

\begin{appendix}
\renewcommand{\theHsection}{app.\Alph{section}}
\renewcommand{\theHequation}{app.\Alph{section}.\arabic{equation}}

\section{Orbit-averaged diffusion coefficients}
\label{app:coeffs}
We compute the diffusion coefficients of Eq.~\eqref{eq:OAFPE} in the approximation of an isotropic field population.
In this approximation, each field species $j$ is described by its angular-momentum-averaged distribution, $\bar f_j(E) = \int_0^1 \dd \R\, f_j(E,\R)$.
We first compute from it the moments
\begin{align}
  F^0_j(E) &= \Gamma_j \int_{0}^E \dd \tilde{E} \;  \bar f_j(\tilde{E}) ,\\
  F^1_j(E,r) &= \Gamma_j \int_E^{\phi(r)} \dd \tilde{E} \left(\frac{\phi-\tilde{E}}{\phi-E}\right)^{1/2} \bar f_j(\tilde{E}) ,\\
  F^2_j(E,r) &= \Gamma_j \int_E^{\phi(r)} \dd \tilde{E} \left(\frac{\phi-\tilde{E}}{\phi-E}\right)^{3/2} \bar f_j(\tilde{E}) ,
\end{align}
where $\Gamma_j = (4\pi)^2 G^2\, m_j^2 \ln\Lambda$ and $\ln \Lambda$ is the Coulomb logarithm.
We then average the local coefficients over the orbit \citep{cohnStellarDistributionBlack1978, merrittDynamicsEvolutionGalactic2013, broggiExtremeMassRatio2022}.
This gives
\begin{align}
  \mathcal D_{EE}^{(i)} &= \frac{8\pi^2}{3}J_c^2 \sum_j \int_{r_-}^{r_+} \frac{\dd r}{v_r}\, v^2\,(F^0_j + F^2_j) ,\\
  \mathcal D_{E}^{(i)} &= -8\pi^2 J_c^2 \sum_j \frac{m_i}{m_j} \int_{r_-}^{r_+} \frac{\dd r}{v_r}\, F^1_j ,\\
  \mathcal D_{E\R}^{(i)} &= \frac{16\pi^2}{3}J^2 \sum_j \int_{r_-}^{r_+} \frac{\dd r}{v_r} \, \kappa \, (F^0_j + F^2_j) ,\\
  \mathcal D_{\R\R}^{(i)} &= \frac{16\pi^2}{3}\R \sum_j \int_{r_-}^{r_+} \frac{\dd r}{v_r}\,\frac{r^2}{v^2}
  \Big[ 2 \left(v_t^2 \kappa^2 + v_r^2\right) F^0_j + 3\,v_r^2\,F^1_j
  + \left(2 v_t^2 \kappa^2 - v_r^2 \right) F^2_j \Big] ,\\
  \mathcal D_\R^{(i)} &= -16\pi^2 \R\, r_c^2 \sum_j \frac{m_i}{m_j}
  \int_{r_-}^{r_+}  \frac{\dd r}{v_r}\, \frac{\kappa}{\kappa + 1}\, F^1_j ,
\end{align}
with $v_t = J/r$, $v_c = J_c/r$ and $\kappa = v^2/v_c^2 - 1$.
\begin{figure*}[!t]
      \centering
      \includegraphics[width=\linewidth]{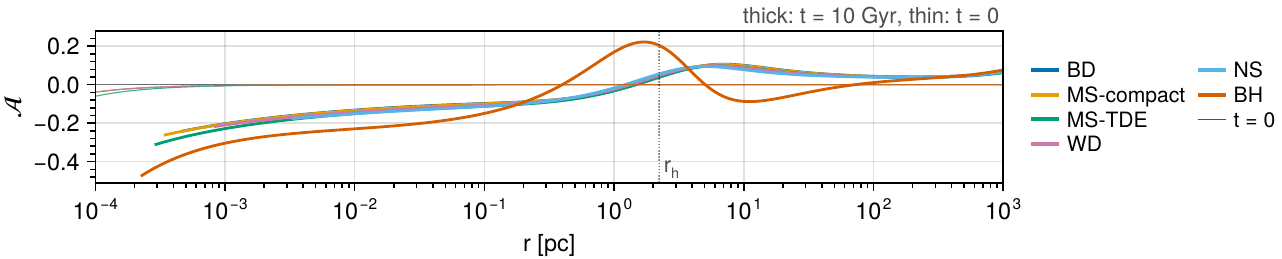}
      \caption{Anisotropy of the six populations, $\mathcal{A} = 1 - \sigma_t^2/(2\sigma_r^2)$, with $\sigma_r$ and $\sigma_t$ the radial and one-dimensional tangential velocity dispersions, at $t = 10\,\mathrm{Gyr}$ (thick lines) and
  in the initial conditions (thin lines).
      The dispersions are computed from the distribution function at each radius, over the Newtonian orbits of the model, where each population has at least one object within a factor of two in radius.
      Colours as in Fig.~\ref{fig:6pop_density}.
      The vertical dotted line marks the influence radius $r_h$.}
      \label{fig:anisotropy}
  \end{figure*}
The field populations enter the coefficients only through their isotropic part, $\bar f_j(E)$, while the distributions $f_i(E,\R)$ that we evolve become anisotropic.
  We measure their anisotropy through $\mathcal{A} = 1 - \sigma_t^2/(2\sigma_r^2)$, where $\sigma_r$ and $\sigma_t$ are the radial and one-dimensional tangential velocity dispersions, usually denoted $\beta$ \citep{binneyGalacticDynamicsSecond2008},
  a symbol that we use for the penetration factor. 
  At radius $r$, with $J^2 = \R\, J_c^2(E)$, the velocity element is $\dd^3 v = 2\pi\, J_c^2\, \dd\R\, \dd E/(r^2 |v_r|)$, and $v_r^2 = 2[\phi(r) - E] - \R\, J_c^2/r^2$ is linear in $\R$;
  the moments of $f_i$ over each cell of the grid are therefore analytic.
  The initial conditions are isotropic, $|\mathcal{A}| < 10^{-3}$ outside $0.01\,\mathrm{pc}$, slightly tangential further in, where the loss cones are excluded from the grid (Fig.~\ref{fig:anisotropy}).
  After $10\,\mathrm{Gyr}$ all the populations are tangentially biased within the influence radius, since the loss cones empty the orbits of low angular momentum:
  $\mathcal{A} = -0.13$ for the light populations and $-0.23$ for the BHs at $0.01\,\mathrm{pc}$, and $-0.2$ and $-0.3$ at $10^{-3}\,\mathrm{pc}$.
  Around $r_h$ the orbits are mildly radial, up to $\mathcal{A} \simeq 0.1$ ($0.2$ for the BHs, whose segregation also leaves a slightly tangential population at $\simeq 10\,\mathrm{pc}$).
  The isotropic approximation of the field is therefore accurate to $|\mathcal{A}| \lesssim 0.3$ where the rates are set.

\section{Geodesic quantities}
\label{app:geodesic}

\paragraph{Energy.} The Dehnen profile of Eq.~\eqref{eq:dehnen} has mass $M_\mathrm{cl} = \sum_i m_i N_i$, scale radius $r_a$ and inner slope $\gamma$.
Near its centre, its potential is
\begin{equation}
    \phi_s(r) = \phi_{s,0}\left[1 - \left(\frac{r}{r_a}\right)^{2-\gamma}\right] + \mathcal{O}\!\left(\left(\frac{r}{r_a}\right)^{3-\gamma} \right),
    \qquad \phi_{s,0} = \frac{G\, M_\star}{(2-\gamma)\, r_a} ,
\end{equation}
where $M_\star$ is the total stellar mass.
Well inside the influence radius, $r \ll r_h = r_a/4$, the stellar potential is therefore nearly constant, $\phi_s(r) \simeq \phi_{s,0}$.
Then
\begin{equation}
    E_K \equiv E - \phi_{s,0} = -\frac{v^2_r}{2} - \frac{J^2}{2 r^2} + \frac{G\,M_\bullet}{r}
    + \mathcal{O}\!\left((r/r_a)^{2-\gamma}\right) .
\end{equation}
This is the Keplerian conservation law, with the binding energy $E_K$ relative to the MBH alone.
In the relativistic description, instead, the energy $E_\mathrm{gd}$ of a Schwarzschild geodesic, per unit rest mass, satisfies \citep[][Box~25.6]{misnerGravitation1973}
\begin{equation}
    E_\mathrm{gd}^2 = c^2 \left(\frac{\dd r}{\dd \tau}\right)^2
    + \left(c^2 - \frac{2\,G\,M_\bullet}{r}\right) \left(c^2 + \frac{J^2}{r^2}\right) .
\end{equation}
Here $\tau$ is the proper time of the orbiting object, $r$ the Schwarzschild radial coordinate and $J$ the angular momentum per unit rest mass.
Equivalently,
\begin{equation}
    \frac{c^4 - E_\mathrm{gd}^2}{2\,c^2} = -\frac{1}{2}\left(\frac{\dd r}{\dd \tau}\right)^2 - \frac{J^2}{2\,r^2}
    + \frac{G\,M_\bullet}{r} + \frac{G\, M_\bullet\, J^2}{c^2\, r^3} .
\end{equation}
The last term is smaller than the centrifugal one by a factor of $2\,r_g/r$.
Therefore, for $r \gg r_g$ it can be neglected, and the geodesic obeys the Keplerian law
\begin{equation}
    \frac{c^4 - E_\mathrm{gd}^2}{2\,c^2} \simeq -\frac{1}{2}\left(\frac{\dd r}{\dd \tau}\right)^2 - \frac{J^2}{2\,r^2}
    + \frac{G\,M_\bullet}{r} .
\end{equation}
Both descriptions hold in the region $r_g \ll r \ll r_a$.
There, the two laws coincide for $(c^4 - E_\mathrm{gd}^2)/(2c^2) = E_K$, i.e.\ $E_\mathrm{gd} = c^2 - E_K$ to first order in $E_K/c^2$.
This is the association of Eq.~\eqref{eq:Egd}.

\begin{figure}[!htbp]
    \centering
    \includegraphics[width=0.49\linewidth]{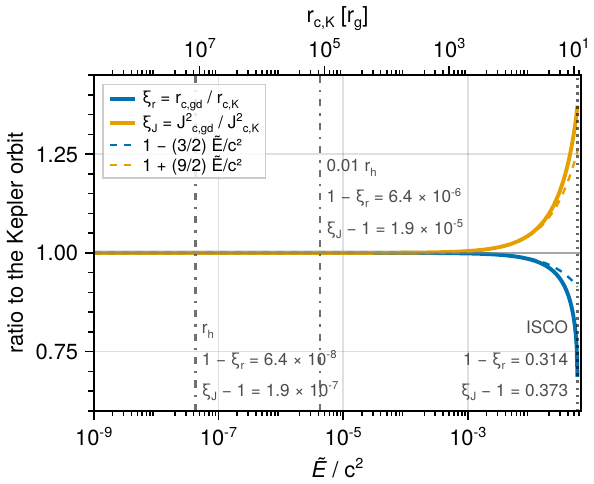}\hfill
    \includegraphics[width=0.49\linewidth]{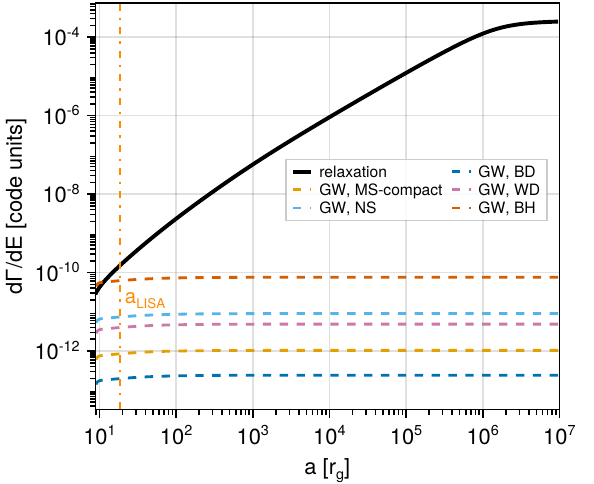}
    \caption{Left: ratios of the radius ($\xi_r$) and of the squared angular momentum
    ($\xi_J$) of circular geodesics to those of the Keplerian circular orbits with the same
    binding energy $E_K = E - \phi_{s,0}$, with their first-order expansions (dashed). Vertical
    lines: the influence radius $r_h$ and $0.01\, r_h$ of the Milky Way model, and the ISCO.
    Right: flux through the separatrix per unit energy, for an occupation $f = 1$ at its edge,
    as a function of $a_E = J_c^2(E)/(G M_\bullet)$ (Appendix~\ref{app:laststep}).
    Solid: relaxation, Eq.~\eqref{eq:FLC}, the same for all compact populations. Dashed: GW
    emission, Eq.~\eqref{eq:FGWexplicit}, for each compact population of the six-population
    model of Sec.~\ref{sec:6pop}. The diffusion coefficients are those of that model at
    $t = 9.4\,\mathrm{Gyr}$. The vertical line marks $a_\mathrm{LISA}$.}
    \label{fig:rho_rj}
    \label{fig:flux_lc_gw}
\end{figure}

\paragraph{Circular orbits.} A circular geodesic of energy $E_\mathrm{gd}$ has \citep{bardeenRotatingBlackHoles1972, chandrasekharMathematicalTheoryBlack1983}
\begin{align}
  \frac{E^2_\mathrm{gd}}{c^4} &= \frac{(r_{c,\mathrm{gd}}-2 r_g)^2}{r_{c,\mathrm{gd}}\,(r_{c,\mathrm{gd}}-3 \, r_g)},\\
  r_{c,\mathrm{gd}} &= \frac{r_g}{2\,(1 - E^2_\mathrm{gd}/c^4)} \left[ 4 - 3\, \frac{E^2_\mathrm{gd}}{c^4}
  + \frac{E_\mathrm{gd}}{c^2} \sqrt{9\, \frac{E^2_\mathrm{gd}}{c^4} - 8}\, \right] ,\\
  J^2_{c,\mathrm{gd}} &= \frac{r_{c,\mathrm{gd}}^2}{r_{c,\mathrm{gd}} - 3\,r_g} \, c^2 \, r_g \, .
\end{align}
Stable circular orbits have $8/9 \le E^2_\mathrm{gd}/c^4 < 1$.
The lower bound is the ISCO ($r_{c,\mathrm{gd}} = 6\, r_g$).
In contrast, the Keplerian circular orbit with the same binding energy has $r_{c,K} = G M_\bullet/(2 E_K)$ and $J^2_{c,K} = G M_\bullet\, r_{c,K}$.
With $E_\mathrm{gd} = c^2 - E_K$, the ratios of Eqs.~\eqref{eq:rho} and \eqref{eq:rhoJ} are then
\begin{align}
  \xi_r(E_K) &= \frac{1}{c^2\,(2c^2 - E_K)} \left[ c^4 + 6\,c^2 E_K - 3\, E_K^2
          + (c^2 - E_K)\sqrt{c^4 - 18\,c^2 E_K + 9\, E_K^2} \,\right] ,\\
  \xi_J(E_K) &= \frac{\xi_r^2}{\xi_r - 6\, E_K/c^2} ,
\end{align}
for $0 < E_K \le \left(1 - \sqrt{8/9}\right) c^2$.
They are shown in Fig.~\ref{fig:rho_rj} (left).
At the ISCO, $E_K = (1-\sqrt{8/9})\,c^2 = 0.057\, c^2$, the circular geodesic has $r_{c,\mathrm{gd}} = 6\, r_g$ and the Keplerian orbit $r_{c,K} = 8.74\, r_g$;
there, $\xi_r = 0.686$ and $\xi_J = 1.373$.
Since $\xi_J - 1 \simeq 2.25\, r_g/r_{c,K}$, the two descriptions differ by more than $1\%$ only within $\sim 200\, r_g$;
in the Milky Way model, they agree to $0.002\%$ at $r_{c,K} = 0.01\, r_h$.

Along the sequence of circular geodesics, the energy and the angular momentum are $E_\mathrm{gd}/c^2 = (1 - 2r_g/r)(1 - 3r_g/r)^{-1/2}$ and $J_{c,\mathrm{gd}} = c\,(r_g r)^{1/2}(1 - 3r_g/r)^{-1/2}$ at $r = r_{c,\mathrm{gd}}$.
They change as
\begin{equation}
  \frac{\dd E_\mathrm{gd}}{\dd r} = \frac{c^2 r_g}{2 r^2}\,
  \frac{1 - 6 r_g/r}{(1 - 3 r_g/r)^{3/2}} , \qquad
  \frac{\dd J_{c,\mathrm{gd}}}{\dd r} = \frac{c}{2}\left(\frac{r_g}{r}\right)^{1/2}
  \frac{1 - 6 r_g/r}{(1 - 3 r_g/r)^{3/2}} .
\end{equation}
Both derivatives vanish at the ISCO, but their ratio is finite at all radii,
\begin{equation}\label{eq:dEdJ}
  \frac{\dd E_\mathrm{gd}}{\dd J_{c,\mathrm{gd}}} = \left(\frac{G M_\bullet}{r^3}\right)^{1/2} = \Omega ,
\end{equation}
the orbital frequency of the circular geodesic in coordinate time.
The same relation, $|\dd E/\dd J_c| = \Omega$, holds along the circular orbits of any spherical Newtonian potential:
from Eq.~\eqref{eq:Ec} and $J_c^2 = -r^3\partial_r\phi$, $\dd E/\dd J_c^2 = -1/(2r^2)$.
For a circular orbit, the losses of Eqs.~\eqref{eq:DEGW} and \eqref{eq:DJGW} have the same ratio, $\Delta E_\mathrm{GW}/\Delta J_\mathrm{GW} = (G M_\bullet/a^3)^{1/2}$, with $a = r_{c,\mathrm{gd}}$.
GW emission therefore moves a circular orbit along the sequence of circular orbits, and $\dot\R_\mathrm{GW} = 0$ in Eq.~\eqref{eq:Rdot}.

\paragraph{Separatrix and tidal loss cone.} Along the separatrix $p = (6 + 2e) \, r_g$, the energy and angular momentum of the geodesic are \citep{Cutler1994}
\begin{equation}
    \frac{E^2_\mathrm{gd,sep}}{c^4} = \frac{8}{9 - e^2}, \qquad
    J^2_\mathrm{sep} = \frac{4\,(3+e)^2}{(3-e)(1+e)} \left(\frac{G M_\bullet}{c}\right)^2 \, .
\end{equation}
They range from the ISCO ($e = 0$: $E^2_\mathrm{gd} = 8c^4/9$, $J^2_\mathrm{sep} = 12\,(GM_\bullet/c)^2$) to the parabolic separatrix ($e = 1$: $E_\mathrm{gd} = c^2$, $J_\mathrm{sep} = 4\,GM_\bullet/c$).
At energy $E_\mathrm{gd}$, the separatrix therefore has eccentricity $e_\mathrm{sep} = (9 - 8c^4/E^2_\mathrm{gd})^{1/2}$ and angular momentum
\begin{equation}\label{eq:Jsep}
    J^2_\mathrm{sep}(E_\mathrm{gd}) = \frac{4\,(3+e_\mathrm{sep})^2}{(3-e_\mathrm{sep})(1+e_\mathrm{sep})}
    \left(\frac{G M_\bullet}{c}\right)^2 .
\end{equation} 
The tidal loss cone, instead, is set by the geodesics with a given pericentre.
A geodesic of energy $E_\mathrm{gd}$ and angular momentum $J$ has its turning points where
\begin{equation}
\frac{E_\mathrm{gd}^2}{c^4} = \left(1 - \frac{2 r_g}{r}\right)\left(1 + \frac{J^2}{c^2 r^2}\right) ,
\end{equation}
so that the edge of the tidal loss cone, the geodesic with a turning point at $r_{p,\LC}$, has
\begin{equation}\label{eq:JLC}
J^2_{\LC,\star}(E) = c^2\, r_{p,\LC}^2 \left[\frac{E_\mathrm{gd}^2/c^4}{1 - 2 r_g/r_{p,\LC}} - 1\right] ,
\end{equation}
with $E_\mathrm{gd}$ of Eq.~\eqref{eq:Egd}, and $\R_{\LC,\star} = J^2_{\LC,\star}/J^2_{c,\GR}$.
On parabolic orbits, $E_\mathrm{gd} = c^2$, Eq.~\eqref{eq:JLC} gives $\ell^2 = 2\, x^2/(x - 2)$, with $\ell = J c/(G M_\bullet)$ and $x = r_{p,\LC}/r_g$.
Requiring the Newtonian value $\ell^2 = 2\, r_t/r_g$ gives $r^2 - r_t\, r + 2\, r_t\, r_g = 0$, whose larger root is $r_{p,\LC}$ of Eq.~\eqref{eq:rpLC};
it exists for $r_t \ge 8\, r_g$.
The separatrix has pericentre $(6 + 2e)/(1 + e)\, r_g$, between $4\, r_g$ (parabolic) and $6\, r_g$ (ISCO).
For $r_{p,\LC} > 6\, r_g$, i.e.\ $r_t > 9\, r_g$, the edge of the tidal loss cone therefore lies above the separatrix at every energy, and stars are always disrupted before they can reach it. For $8 < r_t/r_g \le 9$ the edge can reach the separatrix at the highest binding energies, where we set the loss cone to the separatrix.
At the energies whose circular geodesic has radius $r_{c,\GR} < r_{p,\LC}$, every orbit has its pericentre within $r_{p,\LC}$, and the whole energy column is in the loss cone;
for the MS-TDE stars, $r_{p,\LC} = 9.9\, r_g$, this occurs at $a_E \lesssim 11\, r_g$.
For a Keplerian orbit with $a \gg r_t$, $\R_{\LC,\star} \simeq 2\, r_t/a$, while on nearly parabolic orbits $\R_\mathrm{sep} \simeq 16\, r_g/a$, so that $\R_\mathrm{sep}/\R_{\LC,\star} \simeq 8\, r_g/r_t$.

\paragraph{Distribution inside the loss cone.} Inside the loss cone, objects enter by diffusion from $\R_{\LC,i}$ and are removed once per orbital period, so that $\partial_\R(\R\,\partial_\R f_i) = f_i/(P\,\mathcal{D}_i)$.
The regular solution of this equation is \citep{cohnStellarDistributionBlack1978, broggiBreakingBoundaries2025}
\begin{equation}\label{eq:fLC}
  f_i(E, \R) = f_i(E, \R_{\LC,i})\, \frac{I_0\!\left(2\sqrt{\R/(q_i\, \R_{\LC,i})}\right)}{I_0\!\left(2/\sqrt{q_i}\right)} , \qquad \R < \R_{\LC,i} ,
\end{equation}
which is consistent with the factor $\eta$ of Eq.~\eqref{eq:FLC}.
Since $P$ is nearly constant across the loss cone, the objects removed in one period with $\R < \R'$ are proportional to $\int_0^{\R'} f_i\, \dd \R$. 
With $\int u\, I_0(u)\, \dd u = u\, I_1(u)$, the fraction of the stellar captures with $\R < \R_\mathrm{sep}$ is the fraction of plunged stars, $w_\mathrm{PS}$.
The TDEs are the captures with $\R_\mathrm{sep} < \R < \R_{\LC,\star}$, distributed in $\R$ as
\begin{equation}\label{eq:psiTDE}
  \psi_\mathrm{TDE}(E, \R) = \frac{f_\star(E, \R)}{\int_{\R_\mathrm{sep}}^{\R_{\LC,\star}} f_\star\, \dd \R'}
  = \frac{I_0\!\left(2\sqrt{\R/(q_\star\, \R_{\LC,\star})}\right)}{\sqrt{q_\star}\, \R_{\LC,\star}\, I_1\!\left(2/\sqrt{q_\star}\right) (1 - w_\mathrm{PS})} ,
\end{equation}
normalised to unity over that range.
In the full loss cone, $q \gg 1$, it tends to $1/(\R_{\LC,\star} - \R_\mathrm{sep})$, uniform in $\R$; in the empty loss cone it is concentrated near $\R_{\LC,\star}$.

\paragraph{Turning points.} We define $u = r_g/r$, $\ell = J_\mathrm{gd}/(G M_\bullet/c)$ and $\varepsilon = 1 - E^2_\mathrm{gd}/c^4$.
The turning points of the radial motion, $\dd r/\dd \tau = 0$, are then the roots of the cubic \citep{chandrasekharMathematicalTheoryBlack1983, kosticAnalyticalTimelikeGeodesics2012}
\begin{equation}
  W(u) = 2u^3 - u^2 + \frac{2u}{\ell^2} - \frac{\varepsilon}{\ell^2} \,.
\end{equation}
Its stationary points are $u_\pm = \left(1 \pm \sqrt{1 - 12/\ell^2}\right)/6$.
If $\ell^2 < 12$ or $W(u_+) \ge 0$, there is no centrifugal barrier and the orbit plunges.
If $W(u_-) \le 0$, the angular momentum is at or above that of the circular orbit of energy $E_\mathrm{gd}$.
In this case, we take the stable circular orbit, $r = r_g/u_-$, $e = 0$.
Otherwise, the orbit is bound.
Its pericentre $u_p = r_g/r_p \in (u_-, u_+)$ and apocentre $u_\mathrm{apo} = r_g/r_\mathrm{apo} \in (0, u_-)$ are the two smallest roots of $W$.
They give the elements of Eq.~\eqref{eq:elements}.
For $E \le \phi_{s,0}$ we set $\varepsilon = 0$, so that $u_\mathrm{apo} = 0$.

\paragraph{GW flux through the separatrix.} We first differentiate $J^2_\mathrm{sep}$ along the separatrix, with $E_\mathrm{gd} = c^2 - E_K$.
This gives
\begin{equation}
    \frac{\dd J^2_\mathrm{sep}}{\dd E} = - 8\sqrt{2}\, \frac{(3+e)^{5/2}}{(3-e)^{1/2}\,(1+e)^2}\, r_g^2 .
\end{equation}
Then, we use the fact that $a(1-e^2) = (6 + 2e)\, r_g$ on the separatrix.
As a result, the losses of Eqs.~\eqref{eq:DEGW} and~\eqref{eq:DJGW} depend only on its eccentricity:
\begin{equation}
    \Delta E_\mathrm{GW}\big|_\mathrm{sep} = \frac{64\pi}{5}\, \frac{m_i}{M_\bullet}\, c^2\,
        \frac{\mathcal{E}(e)}{(6 + 2e)^{7/2}} , \qquad
    \Delta J_\mathrm{GW}\big|_\mathrm{sep} = \frac{64\pi}{5}\, \frac{m_i}{M_\bullet}\, \frac{G M_\bullet}{c}\,
        \frac{1 + 7e^2/8}{(6 + 2e)^2} \,.
\end{equation}
Finally, $J_\mathrm{sep} = 2\,(3+e)\left[(3-e)(1+e)\right]^{-1/2} G M_\bullet/c$.
Substituting these expressions in Eq.~\eqref{eq:FGW} gives Eq.~\eqref{eq:FGWexplicit}.
There, the two terms nearly cancel, leaving $h_\mathrm{sep} \simeq 0.035$--$0.039$ for $e \gtrsim 0.3$ ($0.0387$ for the parabolic separatrix) and $h_\mathrm{sep} \simeq e/(2\sqrt{3})$ towards the ISCO.

\section{The last step across the separatrix}
\label{app:laststep}
Inside $a_\mathrm{LISA}$, GW emission is faster than relaxation by orders of magnitude.
It shapes the distribution at fixed energy and drifts the objects towards the separatrix.
However, the last step across the separatrix can still come from relaxation.
This is because, right at its edge, an orbit needs only a tiny change of angular momentum to plunge, and a small relaxation kick can provide it before GW emission does.
These objects leave the grid through the sink term of Sec.~\ref{sec:losscone}, rather than through the GW flux of Eq.~\eqref{eq:FGW}.
We count them as EMRIs as well.
Their inspiral is complete, and relaxation only acts at the very last moment before the merger.

Fig.~\ref{fig:flux_lc_gw} (right) compares the two fluxes per unit occupation at the edge of the separatrix.
Relaxation is faster at carrying objects across the separatrix at almost all energies.
Only next to the ISCO, at $a \lesssim 11\, r_g$ for the BHs, GW emission is faster.
Thus, on the separatrix, an object is usually pushed across by relaxation before its GW losses carry it across.
The role of GW emission is different:
it brings the objects to the edge and sets their occupation there.
The two fluxes also depend differently on energy and mass.
The relaxation flux grows outwards as $\sqrt{q}$ and becomes independent of the diffusion coefficients in the full loss cone regime, at $a \gtrsim 10^6\, r_g$.
The GW flux, instead, is nearly constant, since $h_\mathrm{sep}$ varies little, and scales with the mass of the object.

\section{Numerical implementation}
\label{app:numerics}
\paragraph{Energy grid.} We evolve Eq.~\eqref{eq:OAFPE} on a grid in two coordinates: $(s, z)$.
The energy coordinate is
\begin{equation}
    s = \ln\left(1 + \frac{E}{E_0}\right), \qquad E_0 = \frac{G\, M_\bullet}{5\, r_h},
\end{equation}
with $N_s$ columns uniform in $s$, from $E = 0$ ($s = 0$) to the energy of the circular geodesic at the ISCO.
The columns are nearly uniform in $E$ for $E \ll E_0$ and in $\ln E$ for $E \gg E_0$.
Thus, a single uniform spacing covers both the cluster and the region around the MBH, down to a few $r_g$.

\paragraph{Angular momentum grid.} The second coordinate follows the GW evolution.
The equations of \citet{Peters1964} conserve $c_0 = a / h(e)$, with
\begin{equation}
    h(e) = \frac{e^{12/19}}{1 - e^2} \left(1 + \frac{121}{304}\, e^2\right)^{870/2299},
\end{equation}
so GW emission moves orbits along lines of constant Peters label
\begin{equation}
    \zeta_P(E, \R) = \ln\frac{a}{r_g} - \ln h(e) ,
\end{equation}
where $a$ and $e$ are the geodesic elements of Sec.~\ref{sec:geodesic}.
The label is defined for every non-plunging orbit, $\R > \R_\mathrm{sep}(E)$.
At each energy, we normalise it between the separatrix and nearly circular orbits,
\begin{equation}
    z(E, \R) = \frac{\zeta_P(E, \R) - \zeta_P(E, \R_\mathrm{sep})}{\Delta\zeta_P(E)} ,\qquad
    \Delta\zeta_P(E) = \zeta_P(E, \R_{e_\mathrm{min}}) - \zeta_P(E, \R_\mathrm{sep}) ,
\end{equation}
where $\R_{e_\mathrm{min}} = \min\left[\R(e_\mathrm{min}),\, 1 - e_\mathrm{min}^2\right]$, and $\R(e_\mathrm{min})$ is the angular momentum of the geodesic with eccentricity $e_\mathrm{min} = 0.01$.
Thus, $z = 0$ is exactly the separatrix, i.e.\ the loss cone of the compact objects, at every energy, and $z = 1$ is an orbit with $e = e_\mathrm{min}$, or with $\R = 1 - e_\mathrm{min}^2$ where the geodesic does not reach $e_\mathrm{min}$ (see below).
Through the cluster potential, however, $J_{c,\GR}$ differs from the angular momentum of the circular geodesic by $\sim 10^{-4}$.
Therefore, over most energies the geodesic reaches $e_\mathrm{min}$ only within $e_\mathrm{min}^2$ of $\R = 1$, or not at all.
There, the second term applies, and the minimum keeps the rows continuous across the energies.
The tidal loss cones of stars lie above the separatrix, inside the grid, except at the energies where $r_{c,\GR} < r_{p,\LC}$ (Appendix~\ref{app:geodesic}), whose columns are entirely in the loss cone.

The grid has $N_\R$ rows.
We divide $z \in [0, 1]$ into $N_\R - 1$ cells:
a first cell $[0, z_\mathrm{min}]$, a last cell $[1 - z_\mathrm{top}, 1]$, and $N_\R - 3$ cells uniform in $\ln[z/(1-z)]$ in between.
We use $z_\mathrm{min} = 10^{-3}$ and $z_\mathrm{top} = 10^{-5}$.
A last row holds the nearly circular orbits, $\R \in [\R_{e_\mathrm{min}}, 1]$, linear in $z$.
For $e \to 1$, $\zeta_P \simeq \ln r_p + \mathrm{const} \simeq \ln \R + \mathrm{const}$.
Therefore, the rows near the loss cone are logarithmic in $\R$ and resolve the boundary layer at its edge.
For $e \to 0$, instead, $\zeta_P \simeq -(12/19) \ln e + \mathrm{const}$, so low eccentricities are resolved logarithmically down to $e_\mathrm{min}$.

However, the rows follow the Peters label only where the geodesic describes the orbit and the band between the separatrix and $e_\mathrm{min}$ is not degenerate.
This is the case at the energies with Keplerian semi-major axis around the MBH alone $G M_\bullet/(2 E_K) < 0.1\, r_h$, excluding the few energies next to the ISCO where the separatrix eccentricity is below $e_\mathrm{min}$.
Further out, the geodesic of the MBH alone does not describe the orbits, which feel the stellar potential.
GW emission is also negligible there, so there is no reason to follow the Peters tracks.
Instead, at these energies each row keeps the ratio $\ln \R / \ln \R_\LC$ that it has at the nearest aligned energy, $E_\mathrm{ref}$:
\begin{equation}\label{eq:zrows}
  \frac{\ln \R(E, z)}{\ln \R_\LC(E)} = \frac{\ln \R(E_\mathrm{ref}, z)}{\ln \R_\LC(E_\mathrm{ref})} .
\end{equation}
Thus, $z = 0$ is the loss cone and $\R = 1$ the circular orbit at every energy, and the rows are continuous across $E_\mathrm{ref}$.
Fig.~\ref{fig:zeta} shows the resulting grid in the plane of $\R$ and of the radius of the circular orbit, $r_{c,\GR}$.
At the aligned energies, a row at fixed $z$ is a fixed fraction of the way, in Peters label, between the separatrix and the nearly circular orbits.
Its eccentricity grows with $a$ along the Peters tracks.
Further out, instead, a row is a fixed fraction of the way in $\ln \R$ between the loss cone, which shrinks as $\R_\LC \propto 1/a$, and $\R = 1$.
The two rules give rows that are continuous but have different slopes, so the rows bend where one replaces the other.
This is the knee in Fig.~\ref{fig:zeta}, most visible for the nearly circular rows, at $r_{c,\GR} \simeq 0.1\, r_h$.

\begin{figure*}
      \centering
      \includegraphics[width=\linewidth]{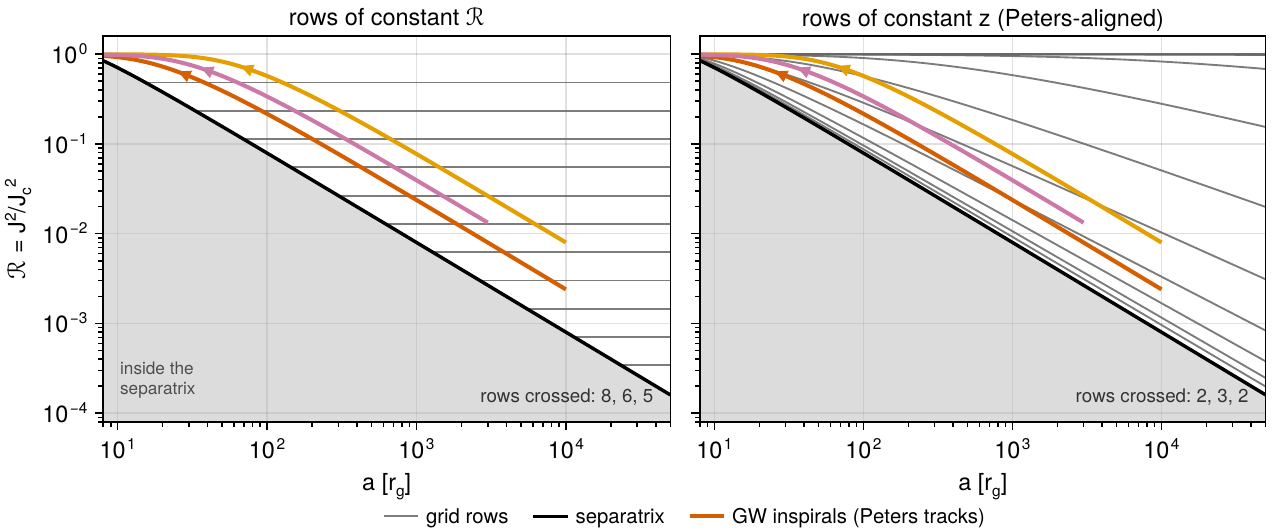}
      \caption{
      Rows of a grid uniform in $\ln \R$ (left) and of the Peters-aligned grid in $z$ (right), in the plane of the semi-major axis and of $\R$, with the same GW inspirals along Peters tracks (coloured, arrows in the direction of the inspiral).
      Grey: inside the separatrix.
      On the grid in $\R$ an inspiral at nearly constant pericentre crosses many rows, since $\R \simeq 2 r_p/a$ grows as $a$ shrinks, and the upwind discretisation diffuses it across them; on the grid in $z$ it runs nearly parallel to the rows.
      The numbers give the rows crossed by each track.
      Illustrative Keplerian sketch, with $a$ in place of the energy.}
      \label{fig:grid_sketch}
\end{figure*} 
  
\paragraph{The equation on the grid.} With $\R(s, z)$, $E' = \dd E/\dd s = E_0\, e^s$ and the Jacobian $\mathcal{J} = (\partial \R/\partial z)_s$, the cell measure is $\dd E\, \dd \R = E' \mathcal{J}\, \dd s\, \dd z$, and Eq.~\eqref{eq:OAFPE} becomes
\begin{equation}
\begin{split}
      \frac{\partial}{\partial t}\left[ E' \mathcal{J}\, n_i \right] = &- \frac{\partial}{\partial s}\left(\mathcal{F}_{s,i} + \mathcal{F}^\mathrm{GW}_{s,i}\right) - \frac{\partial}{\partial z}\left(\mathcal{F}_{z,i} +
  \mathcal{F}^\mathrm{GW}_{z,i}\right) \\
      &+ E' \mathcal{J}\, \mathcal{S}_{\LC,i} ,
\end{split}
\end{equation}
where the fluxes in $(s, z)$ follow from those in $(E, \R)$ as
\begin{equation}
      \mathcal{F}_{s} = \mathcal{J}\, \mathcal{F}_E, \qquad
      \mathcal{F}_{z} = E'\, \mathcal{F}_\R - \left(\frac{\partial \R}{\partial s}\right)_{\!z} \mathcal{F}_E ,
\end{equation}
for both relaxation and GW emission.
In particular, $\mathcal{F}^\mathrm{GW}_{s,i} = \mathcal{J}\, \dot E_\mathrm{GW}\, n_i$ and $\mathcal{F}^\mathrm{GW}_{z,i} = [E'\, \dot\R_\mathrm{GW} - (\partial \R/\partial s)_z\, \dot E_\mathrm{GW}]\, n_i$.
We discretise the equation in flux-conservative form.
The GW fluxes are upwinded, and their rates are evaluated at the cell faces.
As a result, the number of objects changes only through the loss cones and the boundaries of the solution domain.
Moreover, the GW flux is nearly parallel to the rows.
This is because lines of constant $z$ differ from lines of constant $\zeta_P$ only through the slow change of the normalisation with energy.
Thus, the component of the flux across the rows is reduced, most strongly close to the separatrix, where the rows are densest.
On a grid in $\R$, instead, an inspiral at nearly constant pericentre crosses rows continuously, since $\R \simeq 2 r_p/a$ grows by orders of magnitude as $a$ shrinks (Fig.~\ref{fig:grid_sketch}).
The upwind discretisation of the GW flux then diffuses the objects across the rows.
On the $(s, z)$ grid, in contrast, this numerical diffusion is lower (Fig.~\ref{fig:grid_sketch}), especially at large $a$, and the full resolution is kept at any energy.

\paragraph{The separatrix on the grid.} The first row, $z \in [0, z_\mathrm{min}]$, lies on the separatrix.
We locate the separatrix at each energy in two steps.
First, $J^2_\mathrm{sep}(E)$ is tabulated along $p = (6 + 2e) \,r_g$ for $e \in [0, 1]$ and interpolated in $(\ln E, \ln J^2)$.
It is held at its parabolic value for $E \le \phi_{s,0}$.
Second, in the aligned columns, the edge is refined by bisection to the smallest $\R$ for which the geodesic of Sec.~\ref{sec:geodesic} has a pericentre.
The refinement moves the edge by at most $0.3\%$, at $e \to 1$, where the tabulated separatrix is least accurate.

Objects leave the grid through the separatrix in two ways.
Relaxation pushes them across it through the sink term.
This term is applied to the first row as the flux of Eq.~\eqref{eq:FLC}, evaluated with the value of $f$ at the centre of the row, $\R_c$, i.e.\ with $\ln(\R_c/\R_\LC) + \eta(q)$ in place of $\eta(q)$.
This form converges to Eq.~\eqref{eq:FLC} as the row shrinks.
GW emission, instead, carries objects across the separatrix with the upwinded GW flux through the face $z = 0$.
These objects have completed their inspiral.
For stars, the sink is applied in the same way to the first row above the tidal loss cone.
The captures are then divided into tidal disruptions and plunged stars with $w_\mathrm{PS}$ of Eq.~\eqref{eq:wPS}.

\paragraph{EMRIs and direct plunges.} On the grid, the captures of compact objects occur in the first row, through the sink, and across the face $z = 0$, by GW emission.
We assign them to the energy of their column, with the Keplerian semi-major axis $a_E$.
In our runs, the EMRI rate obtained in this way agrees within $1\%$ with the flux of compact objects through the energy of $a_\mathrm{LISA}$.

\paragraph{Density profiles.} The radial profile follows from the fraction of time, $2\,\dd r/(P\,|v_r|)$, that each orbit spends between $r$ and $r + \dd r$:
\begin{equation}\label{eq:nr}
    \frac{\dd N_i}{\dd r} = \int \dd E\, \dd \R \; n_i(E, \R)\, \frac{2}{P(E,\R)\, |v_r(r; E, \R)|} ,
\end{equation}
integrated over the orbits with $r_- < r < r_+$, where $|v_r| = [2(\phi(r) - E) - J^2/r^2]^{1/2}$.
The mass density is $\rho_i(r) = m_i (4\pi r^2)^{-1}\, \dd N_i/\dd r$.
In practice, we compute it from the cells of the grid.
The objects in each cell, $f\, g\, \dd \R\, E'\, \dd s$, are distributed between the turning points of the Newtonian orbit with $J^2 = \R\, J^2_c(E)$ in the potential of the model.
We first find the turning points by bisection in $\ln r$.
Then, we distribute the objects in proportion to the time spent at each radius.
With $r = r_- + (r_+ - r_-) \sin^2(\theta/2)$, the weight $\dd r/|v_r| = (r_+ - r_-)\sin\theta\, \dd\theta / (2|v_r|)$ is regular at the turning points.
Finally, we sample $\theta \in (0, \pi)$ at $48$ points and bin the samples in $\ln r$.
For the initial conditions of the Milky Way model, the result agrees with the analytic Dehnen profile, $\dd N_i/\dd r = 4\pi r^2 \rho_i/m_i$, within $1\%$ for $4\times10^{-4}\,\mathrm{pc} < r < 10^3\,\mathrm{pc}$.
The deviations at smaller radii are the orbits removed by the loss cone.

\paragraph{Diffusion coefficients and time integration.} The moments $F^k_j$ are computed from the $\R$-averaged distributions on the energy grid.
The orbit averages use a Gauss--Chebyshev quadrature with $N_\mathrm{c}$ nodes in $w = \ln(1 + \phi/E_0)$, between the turning points of the Newtonian orbit.
The same quadrature gives $P$ and $g$.
The coefficients are recomputed when the moments of the distribution change by more than $1\%$.
We integrate in time with the TR-BDF2 scheme, a trapezoidal-rule step followed by a second-order backward differentiation formula (BDF2) step (\citealt{bankTransientSimulation1985}; \citealt{hoseaTRBDF21996}; see also \citealt[Sec.~8.5]{leveque2007}).
The scheme is second order and L-stable.
Adaptive steps keep the estimated relative truncation error below $\epsilon = 0.03$.
Steps that make $f$ negative are rejected and repeated with a smaller time step.

\section{Choice of the populations}
\label{app:5pop}
The populations of the six-population model follow from an IMF evolved for 3 Gyr with $Z = 0.02$, as explained in Sec.\ \ref{sec:6pop}. In this appendix, we give the relations that map each initial mass to a population and a present mass, the stellar radii that divide the main-sequence stars, and the computation of the masses of the model. Finally, we test how the EMRI rates depend on this choice with a five-population model.

\subsection{Details on the six-population model}
\begin{figure*}
      \centering
      \includegraphics[width=0.49\linewidth]{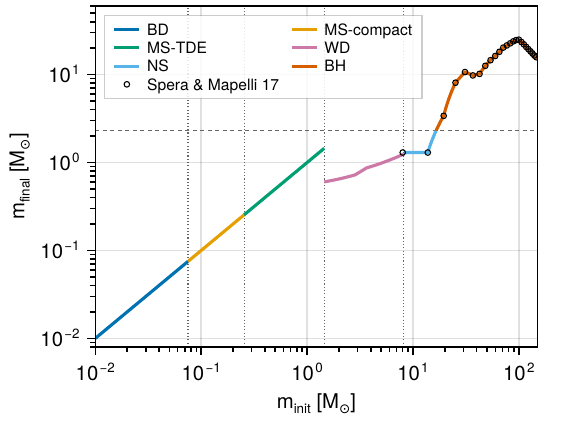}\hfill
      \includegraphics[width=0.49\linewidth]{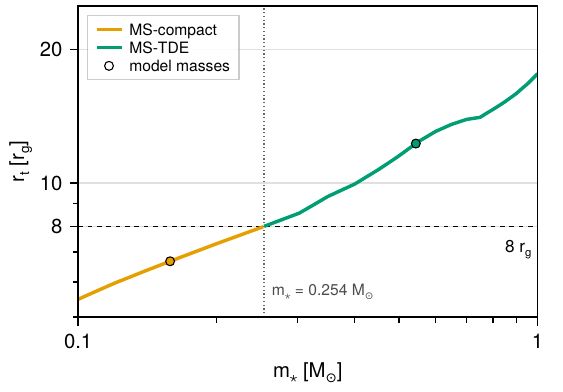}
      \caption{Construction of the populations of the six-population model, $3\,\mathrm{Gyr}$ after a single burst of star formation with $Z = 0.02$.
      Left: present mass as a function of the initial mass, coloured by population.
      Dotted vertical lines, from the left: the hydrogen-burning limit ($0.075\,M_\odot$), the mass where the tidal radius of a main-sequence star equals $8\,r_g$ ($0.254\,M_\odot$, right panel), the turn-off mass ($1.45\,M_\odot$) and
  the lowest initial mass of a NS progenitor ($8.2\,M_\odot$).
      Dashed horizontal line: the maximum NS mass, $2.3\,M_\odot$, above which the remnants are BHs.
      Circles: the remnant masses of \citet{2017MNRAS.470.4739S} for $Z = 0.02$, which we interpolate linearly.
      Right: Newtonian tidal radius of the main-sequence stars around the MBH of the Milky Way, in units of $r_g$, with the radii of the PARSEC isochrone (Eq.~\ref{eq:radius}).
      Stars lighter than $m_\star = 0.254\,M_\odot$ (dotted line) have $r_t < 8\,r_g$ (dashed line) and are swallowed whole (MS-compact); the heavier ones can be disrupted (MS-TDE).
      Circles: the masses of the two populations in the model, $0.159$ and $0.543\,M_\odot$ (Table~\ref{tab:6pop}).}
      \label{fig:pop_construction}
  \end{figure*}

The IMF we employ, from \citet{2024ApJS..271...55K}, is the continuous broken power law
\begin{equation}\label{eq:imf}
\xi(m) \equiv \frac{\mathrm{d}N}{\mathrm{d}m} \propto
\begin{cases}
m^{-0.6}  & 0.01 \le m/M_\odot < 0.05,\\
m^{-0.25} & 0.05 \le m/M_\odot < 0.22,\\
m^{-1.3}  & 0.22 \le m/M_\odot < 0.55,\\
m^{-2.3}  & 0.55 \le m/M_\odot \le 150.
\end{cases}
\end{equation}
Its normalisation cancels in all of our results. Each star of initial mass $m_\mathrm{init}$ ends up, after 3 Gyr, in a population with a present mass $m_\mathrm{final}(m_\mathrm{init})$, shown in the left panel of Fig.~\ref{fig:pop_construction}:
\begin{itemize}
    \item $m_\mathrm{init} < 0.075 \, M_\odot$: BDs, with $m_\mathrm{final}=m_\mathrm{init}$.
    \item $0.075 \, M_\odot <m_\mathrm{init} < 1.45 \, M_\odot$: main-sequence stars, with $m_\mathrm{final}=m_\mathrm{init}$.
    \item $1.45 \, M_\odot <m_\mathrm{init} < 8.2 \, M_\odot$: WDs, with \citet{2018ApJ...866...21C}
      \begin{equation}\label{eq:wd}
  \frac{m_\mathrm{final}}{M_\odot} =
  \begin{cases}
  0.0873\, m_\mathrm{init}/M_\odot + 0.476 & m_\mathrm{init} < 2.84\,M_\odot,\\
  0.181\, m_\mathrm{init}/M_\odot + 0.21   & 2.84\,M_\odot \le m_\mathrm{init} < 3.64\,M_\odot,\\
  0.0835\, m_\mathrm{init}/M_\odot + 0.565 & 3.64\,M_\odot \le m_\mathrm{init} \le 8.2\,M_\odot.
  \end{cases}
  \end{equation}
  \item $m_\mathrm{init} > 8.2 \, M_\odot$: NSs or BHs. \citet[][their Appendix D]{2017MNRAS.470.4739S} tabulate the remnant mass for 60 initial masses between $8$ and $350 \, M_\odot$, spaced by $\simeq 5.7 \, M_\odot$. We use their table for $Z = 0.02$ and interpolate $m_\mathrm{final}$ linearly in $m_\mathrm{init}$ between consecutive rows. Remnants with $m_\mathrm{final} < 2.3 \, M_\odot$ are NSs, while the heavier ones BHs. At $Z = 0.02$, all stars between $8$ and $13.8 \, M_\odot$ leave a NS of $1.3 \, M_\odot$. The interpolated remnant mass reaches $2.3 \, M_\odot$ at $m_\mathrm{init} = 16.5\, M_\odot$, peaks at $25 \, M_\odot$ for $m_\mathrm{init} = 100 \, M_\odot$, and decreases for heavier stars because of their winds. At this metallicity no star is destroyed by a pair-instability supernova.
\end{itemize}

We further split main-sequence stars into MS-compact and MS-TDE depending on their fate. To do so, we first compute the radii of main-sequence stars from a PARSEC isochrone generated with the CMD 3.9 web interface\footnote{\href{https://stev.oapd.inaf.it/cgi-bin/cmd}{https://stev.oapd.inaf.it/cgi-bin/cmd}} for the PARSEC v1.2S tracks\footnote{We do not use the PARSEC v2.0 tracks for consistency with \citet{2017MNRAS.470.4739S} and \citet{2018ApJ...866...21C}.}, and age of 3 Gyr and $Z = 0.02$, with the default options for everything else. The isochrone lists, for a grid of initial masses, the luminosity $L$, the effective temperature $T_\mathrm{eff}$ and the evolutionary stage of the stars. We keep the points labelled as main-sequence or pre-main-sequence, between $0.09$ and $1.48 \, M_\odot$; at 3 Gyr, those labelled as pre-main-sequence are in the low-mass end of the main-sequence. For each point, the Stefan-Boltzmann law $L \propto R_\star^2 T_\mathrm{eff}^4$, normalised to the Sun, gives the radius,
\begin{equation}\label{eq:radius}
\frac{R_\star}{R_\odot} = \left(\frac{L}{L_\odot}\right)^{1/2}
\left(\frac{T_\mathrm{eff}}{T_{\mathrm{eff},\odot}}\right)^{-2}.
\end{equation}
We obtain the radius at any mass by interpolating $\log R_\star$ linearly in $\log m_\star$ between the points (see the right panel of Fig.\ \ref{fig:pop_construction}). With these radii we compute the Newtonian tidal radius $r_t = R_\star (M_\bullet/m_\star)^{1/3}$ of every main-sequence star. A star whose tidal radius is below $8 \, r_g$ is swallowed whole. Since $R_\star$ grows faster than $m_\star^{1/3}$ along the main sequence, $r_t$ grows with the mass of the star, and crosses $8 \, r_g$ at some mass. We find the crossing at $m_\star = 0.254 \, M_\odot$ and use this value to split between MS-compact and MS-TDE populations.

At this point, we want to compute the six discrete masses that will represent the whole evolved mass function in our runs. Let $\mathcal{I}_i$ be the range of initial masses whose stars end up in population $i$ (e.g.\ $8.2 \, M_\odot < m_\mathrm{init} < 16.5 \, M_\odot$ for the NSs). Integrating the IMF over these ranges gives the number of objects of each population, and their evolved total present mass and squared mass,
\begin{equation}\label{eq:integrals}
N_i = \int_{\mathcal{I}_i} \xi(m_\mathrm{init})\, \mathrm{d}m_\mathrm{init}, \qquad
S_i = \int_{\mathcal{I}_i} m_\mathrm{final}\, \xi(m_\mathrm{init})\, \mathrm{d}m_\mathrm{init}, \qquad
Q_i = \int_{\mathcal{I}_i} m_\mathrm{final}^2\, \xi(m_\mathrm{init})\, \mathrm{d}m_\mathrm{init},
\end{equation}
where the integrals over the IMF in $\mathrm{d}m_\mathrm{init}$ are equivalent to those over the evolved mass function in $\mathrm{d}m_\mathrm{final}$. From these,
\begin{equation}\label{eq:stats}
n_i = \frac{N_i}{\sum_j N_j}, \qquad
\mu_i = \frac{S_i}{N_i}, \qquad
\sigma_i^2 = \frac{Q_i}{N_i} - \mu_i^2,
\end{equation}
are the number fraction of population $i$, and the mean and the variance of the evolved masses of its objects. For the whole evolved mass function, $\langle m\rangle = \sum_j S_j/\sum_j N_j$ and $\langle m^2\rangle = \sum_j Q_j/\sum_j N_j$.

Each population is represented by objects of a single mass $m_i$, with the number fraction $n_i$, and the six masses must satisfy the two conditions of Eq.\ \eqref{eq:moments}. Taking the mean masses, $m_i = \mu_i$ satisfies the first condition but not the second, as it neglects the spread of the masses within each population. The two conditions leave four of the six masses free. To set those, we choose the solution that minimises
\begin{equation}\label{eq:distance}
D = \sum_i n_i \left(\frac{m_i - \mu_i}{\sigma_i}\right)^2 ,
\end{equation}
i.e.\ the masses closest to the means, where the shift of each population is measured in units of its spread and weighted with its number fraction. Measuring the shifts in units of $\sigma_i$ means that a population with a wide mass distribution can move further from its mean than a narrow one. The missing $\langle m^2\rangle$ then goes to the populations with the largest spread, in practice the BHs. Their mass rises from $\mu_\mathrm{BH}=9.2 \, M_\odot$ to $m_\mathrm{BH} = 11.6 \, M_\odot$ (a displacement of $0.41 \sigma_\mathrm{BH}$), while all the other populations stay within $0.05 \,\sigma_i$ of their mean.

\subsection{Five-population model}
\begin{table}
  \centering
  \caption{Populations of the five-population model}
  \label{tab:5pop}
  \renewcommand{\arraystretch}{1.25}
  \begin{tabular}{lccl}
      \hline
      Population & $m\ [M_\odot]$ & number fraction & capture \\
      \hline
      MS  & $1$      & $0.726$  & $r_t = 19\,r_g$ \\
      BD  & $0.0373$ & $0.193$  & separatrix \\
      WD  & $0.6$    & $0.0726$ & separatrix \\
      NS  & $1.4$    & $7.26\times10^{-3}$ & separatrix \\
      BH  & $10$     & $7.26\times10^{-4}$ & separatrix \\
      \hline
  \end{tabular}
  \par\smallskip
  {\footnotesize\raggedright \textit{Notes.} Columns as in Table~\ref{tab:6pop}.
  The main-sequence stars (MS) form a single population with $R_\star = R_\odot$, with $r_t = 19\, r_g$, and are disrupted at geodesic pericentres $r_p < r_{p,\LC} = 16\, r_g$.
  The BDs follow the mass function and number fraction of \citet{AmaroSeoane2019}: $\mathrm{d}N/\mathrm{d}m \propto m^{-0.3}$ on $0.01$--$0.07\,M_\odot$, with $21\%$ of the light objects (MS and BDs).
  Per main-sequence star there are $0.1$ WDs, $0.01$ NSs and $0.001$ BHs.
  The total mass of the cluster is $20.2\,M_\bullet$, as in the other models.\par}
\end{table}
The EMRI rates of each population depend on how the cluster is split into populations, through their masses and number fractions.
To test this, we evolved a second model of the Milky Way nucleus, close to the classical model of \citet{HopmanAlexander2006} but with the addition of brown dwarfs.
\citet{HopmanAlexander2006} considered main-sequence stars of $1\,M_\odot$, WDs of $0.6\,M_\odot$, NSs of $1.4\,M_\odot$ and stellar BHs of $10\,M_\odot$, with number ratios $1 : 0.1 : 0.01 : 10^{-3}$.
We adopt the same populations and ratios, and add BDs with the mass function and number fraction of \citet{AmaroSeoane2019} (Table~\ref{tab:5pop}).
The resulting mix is very similar to the five-component model of \citet{ZhangAmaroSeoane2024} that \citet{GRAVITY2024} compare with the mass enclosed in the orbit of S2.
In this model all the main-sequence stars form a single population, the WDs are lighter than in the six-population model, and the BHs have $10\,M_\odot$.
As a result, the mean mass of the objects is higher, $0.8\,M_\odot$ against $0.35\,M_\odot$.
Thus, for the same mass the cluster has fewer objects.
The BHs are $3.4$ times rarer in number fraction than in the six-population model, and $7.6$ times fewer in total.

\begin{figure*}
    \centering
    \includegraphics[width=\linewidth]{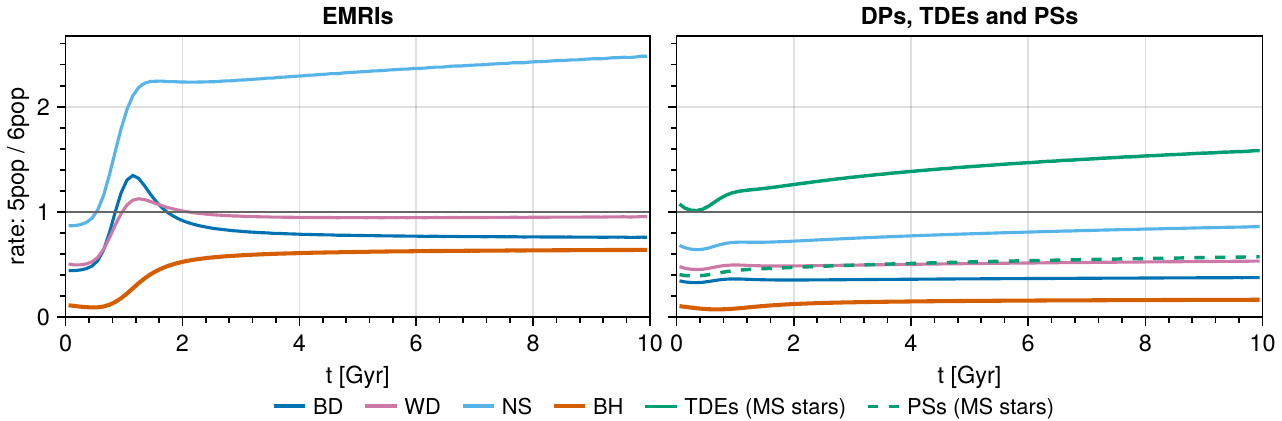}
    \caption{Ratio of the rates of the five-population model of Appendix~\ref{app:5pop} to those of the six-population model of Sec.~\ref{sec:6pop}, averaged over bins of $0.1\,\mathrm{Gyr}$.}
    \label{fig:5pop_emri}
\end{figure*}

Fig.~\ref{fig:5pop_emri} compares the rates of the populations of the two models.
The rates have a similar evolution in both.
Over $10\,\mathrm{Gyr}$, the mean BH EMRI rate of the five-population model is $0.53$ times that of the six-population model ($0.64$ in the last $\mathrm{Gyr}$).
Those of the BDs and WDs are $0.67$ and $0.80$ times those of the six-population model.
That of the NSs, in contrast, is $1.8$ times higher ($2.5$ in the last $\mathrm{Gyr}$).
Although the five-population model has $7.6$ times fewer BHs, its BH EMRI rate is only about two times lower: each BH is four times as likely to become an EMRI.
This is because, as in the six-population model (Sec.~\ref{sec:6pop}), the BHs dominate the relaxation close to the MBH, and their EMRI rate depends weakly on their number.
Moreover, with fewer BHs the lighter populations are less displaced from the centre, which raises the EMRI rate of the NSs.
The other rates, instead, follow the number of objects (Fig.~\ref{fig:5pop_emri}, right).
The direct plunges are $0.36$, $0.50$, $0.76$ and $0.15$ times those of the six-population model for the BDs, WDs, NSs and BHs, within $15\%$ of the ratio of their initial numbers.
The main-sequence stars of the five-population model are $20\%$ fewer than the MS-TDE stars, but they produce $1.3$ times more TDEs ($1.6$ in the last $\mathrm{Gyr}$) and half the plunged stars: their larger tidal radius, $19\, r_g$ against $12.4\, r_g$, makes more of the stars that enter the loss cone disrupted rather than swallowed. 
Their total capture rate changes as their number, by a factor of $0.86$. 
Overall, the EMRI rates of the two models differ by at most a factor of $2.5$, well below an order of magnitude.

\section{Convergence}
\label{app:convergence}
\begin{figure*}
    \centering
    \includegraphics[width=\linewidth]{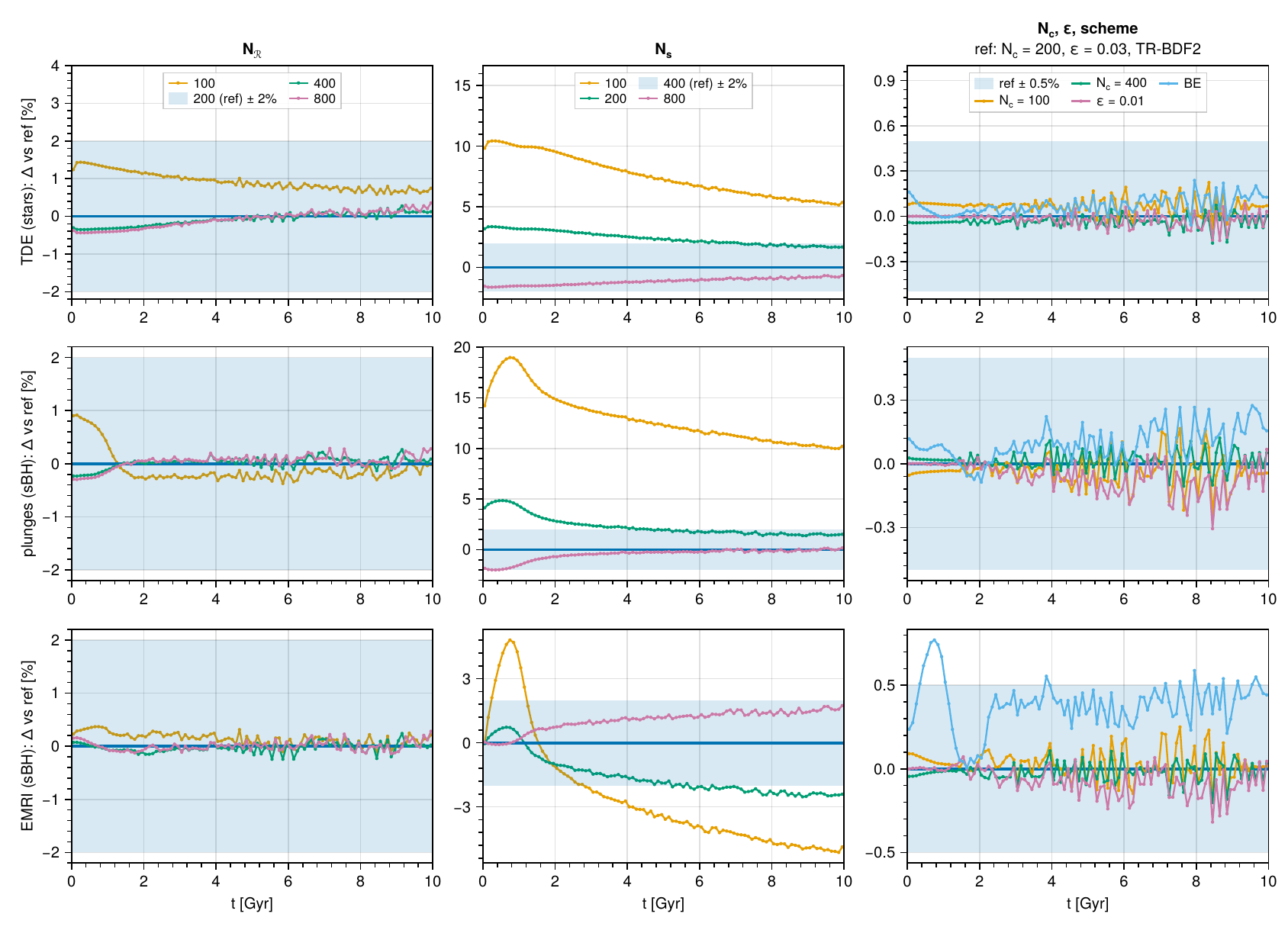}
    \caption{Convergence of the rates of the two-population model.
    Rows: TDEs of the stars, direct plunges and EMRIs of the BHs.
    Columns: runs that change $N_\R$, $N_s$, and $N_\mathrm{c}$, $\epsilon$ or the integration scheme.
    Each panel shows the deviation from the reference run, in per cent, of the rates averaged over bins of $0.1\,\mathrm{Gyr}$;
    the shaded bands mark $\pm 2\%$ ($\pm 0.5\%$ in the last column).
    }
    \label{fig:b22_convergence}
\end{figure*}

We tested the convergence of the results on the two-population model of Sec.~\ref{sec:b22}, with GW emission.
The reference run uses $N_\R \times N_s = 200 \times 400$, $N_\mathrm{c} = 200$ nodes for the orbit averages, a tolerance $\epsilon = 0.03$ on the time step, and the TR-BDF2 scheme.
We varied one parameter at a time:
$N_\R = 100$, $400$ and $800$;
$N_s = 100$, $200$ and $800$;
$N_\mathrm{c} = 100$ and $400$;
$\epsilon = 0.01$;
and the backward Euler scheme in place of TR-BDF2.
Fig.~\ref{fig:b22_convergence} shows the deviation of the rates of TDEs, direct plunges and EMRIs of all the runs from the reference.

The rates are converged in all the parameters.
The mean rates over $10\,\mathrm{Gyr}$ change by less than $0.4\%$ with $N_\mathrm{c}$, $\epsilon$ and the integration scheme.
They change by $\lesssim 1\%$ with $N_\R = 100$, and by less than $0.2\%$ when $N_\R$ grows from $200$ to $800$.
The energy grid, in contrast, matters most.
With $N_s = 100$ the mean rates of TDEs and direct plunges differ from the reference by $8$--$12\%$, with $N_s = 200$ by $2$--$3\%$, and with $N_s = 800$ by $\lesssim 1.3\%$.
The EMRI rate changes by $\lesssim 2\%$ in all the runs but $N_s = 100$, where it is $3\%$ lower.
The TDE rate converges at first order in $N_s$:
a Richardson extrapolation places the reference $2.5\%$ and the run with $N_s = 800$ $1\%$ above the converged value.
The resolution of the six-population model, $400 \times 800$, therefore gives rates accurate to $1$--$2\%$.
Moreover, its eccentricity distributions at $a_\mathrm{LISA}$ agree with those at $200 \times 400$ within $0.01$ in the mean, while at plunge the means differ by $0.02$ (Sec.~\ref{sec:6pop}).

\end{appendix}

\end{document}